\documentclass[11pt]{article}
\usepackage[T1]{fontenc}
\usepackage{lmodern}
\usepackage{microtype}
\usepackage[a4paper,margin=1in]{geometry}
\usepackage{amsmath,amssymb,amsfonts,mathtools}
\usepackage{physics}
\usepackage{hyperref}
\usepackage{xcolor}
\usepackage[
  backend=biber,
  style=numeric-comp,
  sorting=none,
  sortcites=true
]{biblatex}
\usepackage{enumitem}
\usepackage{tikz}
\usetikzlibrary{calc,arrows.meta,decorations.markings,decorations.pathmorphing,patterns}
\usepackage{graphicx}
\graphicspath{{figures/}}
\usepackage[strings]{underscore}

\numberwithin{equation}{section}

\hypersetup{colorlinks=true,linkcolor=blue,citecolor=blue,urlcolor=blue}

\newcommand{\disc}{\mathrm{Disc}}
\newcommand{\im}{\operatorname{Im}}
\newcommand{\re}{\operatorname{Re}}

\usepackage[most]{tcolorbox}

\newtcbtheorem[auto counter,number within=section]{exercise}{Exercise}{
enhanced,
breakable,
colback=teal!5,
colframe=teal!65!black,
coltitle=black,
fonttitle=\bfseries,
boxrule=0.8pt,
arc=2mm,
left=2mm,
right=2mm,
top=4mm,
bottom=2mm,
attach boxed title to top left={
xshift=4mm,
yshift=-2mm
},
boxed title style={
colback=teal!18,
colframe=teal!65!black,
boxrule=0.8pt,
arc=1mm,
left=1mm,
right=1mm,
top=0.5mm,
bottom=0.5mm
}
}{ex}

\newtcolorbox{keyresult}{
  enhanced,
  colback=blue!6,
  colframe=blue!6,
  boxrule=0pt,
  arc=1mm,
  left=2mm,
  right=2mm,
  top=0mm,
  bottom=2mm,
  before skip=8pt,
  after skip=8pt
}

\newtcolorbox{furtherreading}[1]{
  enhanced,
  breakable,
  colback=red!2,
  colframe=red!25!black,
  coltitle=black,
  fonttitle=\bfseries,
  title={#1},
  boxrule=0.5pt,
  arc=1mm,
  left=2mm,
  right=2mm,
  top=1.5mm,
  bottom=1.5mm,
  colbacktitle=red!7
}

\title{TASI Lectures on the S-Matrix Bootstrap\\ and Applications to QCD\thanks{Based on
lectures given at the Theoretical Advanced Study Institute (TASI), Boulder,
Colorado, summer 2026.}}
\author{Andrea L. Guerrieri\\[1.5ex]
\normalsize\itshape Department of Mathematics, City St.~George's, University of London,\\
\normalsize\itshape Northampton Square, EC1V 0HB, London, UK\\[1ex]
\normalsize\href{mailto:andrea.leonardo.guerrieri@gmail.com}{\texttt{andrea.leonardo.guerrieri@gmail.com}}}
\date{}

\begin{document}
\maketitle

\begin{abstract}
These lectures introduce the nonperturbative S-matrix bootstrap in four
dimensions. Starting from causality, crossing symmetry and unitarity, we show
how these principles bound the low-energy interactions of a massive scalar
particle, and we construct numerically the amplitudes at the boundary of the
allowed region. We then read their physics: bound states, virtual states,
resonances and Regge trajectories. Two applications to the strong interactions
follow: $\pi\pi$ scattering, where the bootstrap is combined with chiral symmetry
and experimental data, and the growth of the total cross-section at high energy,
where it leads to the Froissart bound and beyond. The notes include exercises
with sketched solutions, and a short public code to reproduce the first
numerical results.
\end{abstract}

\setcounter{tocdepth}{2}
\tableofcontents
\clearpage

\section*{Introduction}
\addcontentsline{toc}{section}{Introduction}

Quantum field theory makes its sharpest predictions through perturbation
theory: we write a Lagrangian, find a small coupling, and expand in it. Much
of particle physics does not offer that luxury. Below about a GeV, QCD is
strongly coupled, and the particles we actually scatter, pions, kaons and
nucleons, are not the quarks and gluons of its Lagrangian. Lattice QCD
computes the spectrum and, with growing effort, low-energy scattering, but
amplitudes at energies where many particles can be produced remain out of
reach. The S-matrix bootstrap asks a different question, which needs no
Lagrangian at all: what are the scattering amplitudes that \emph{any}
consistent relativistic quantum theory can produce? Since particle-physics
experiments are scattering experiments in flat space, this is the natural
place to ask it.

\begin{figure}[htb]
\centering
\begin{tikzpicture}[scale=1.05, every node/.style={font=\small}]
  \coordinate (H) at (0,3.3);
  \coordinate (R) at (-3.3,0);
  \coordinate (L) at (3.3,0);
  \draw[thick, black!70] (H)--(R)--(L)--cycle;
  \fill[green!55!black] (L) circle (3.2pt);
  \fill[orange!85!black] (H) circle (3.2pt);
  \fill[red!75!black] (R) circle (3.2pt);
  \node[above=3pt, align=center] at (H)
    {\textbf{Fixed angle}: \(s,|t|\gg1\)\\[1pt]
     \textcolor{orange!70!black}{perturbative QCD}};
  \node[below=4pt, align=center] at (L)
    {\textbf{Low energy}: \(s,|t|\sim1\)\\[1pt]
     \textcolor{green!40!black}{EFT (unitarized \(\chi\)PT)}\\
     \textcolor{green!40!black}{lattice QCD}\\
     \textcolor{green!40!black}{dispersive methods}\\
     \textcolor{green!40!black}{S-matrix bootstrap}};
  \node[below=4pt, align=center] at (R)
    {\textbf{Regge}: \(s\gg1,\ |t|\sim1\)\\[1pt]
     \textcolor{red!60!black}{Regge theory}\\
     \textcolor{red!60!black}{S-matrix bootstrap?}\\
     \textcolor{red!60!black}{\emph{the hardest}}};
  \node[align=center, black!60, font=\footnotesize] at (0,1.05)
    {one amplitude\\\(T(s,t)\)};
\end{tikzpicture}
\caption{The three corners of a \(2\to2\) amplitude in QCD, with \(s\) the
  centre-of-mass energy squared and \(t\) the momentum transfer, in units of
  the pion mass.}
\label{fig:qcd-triangle}
\end{figure}
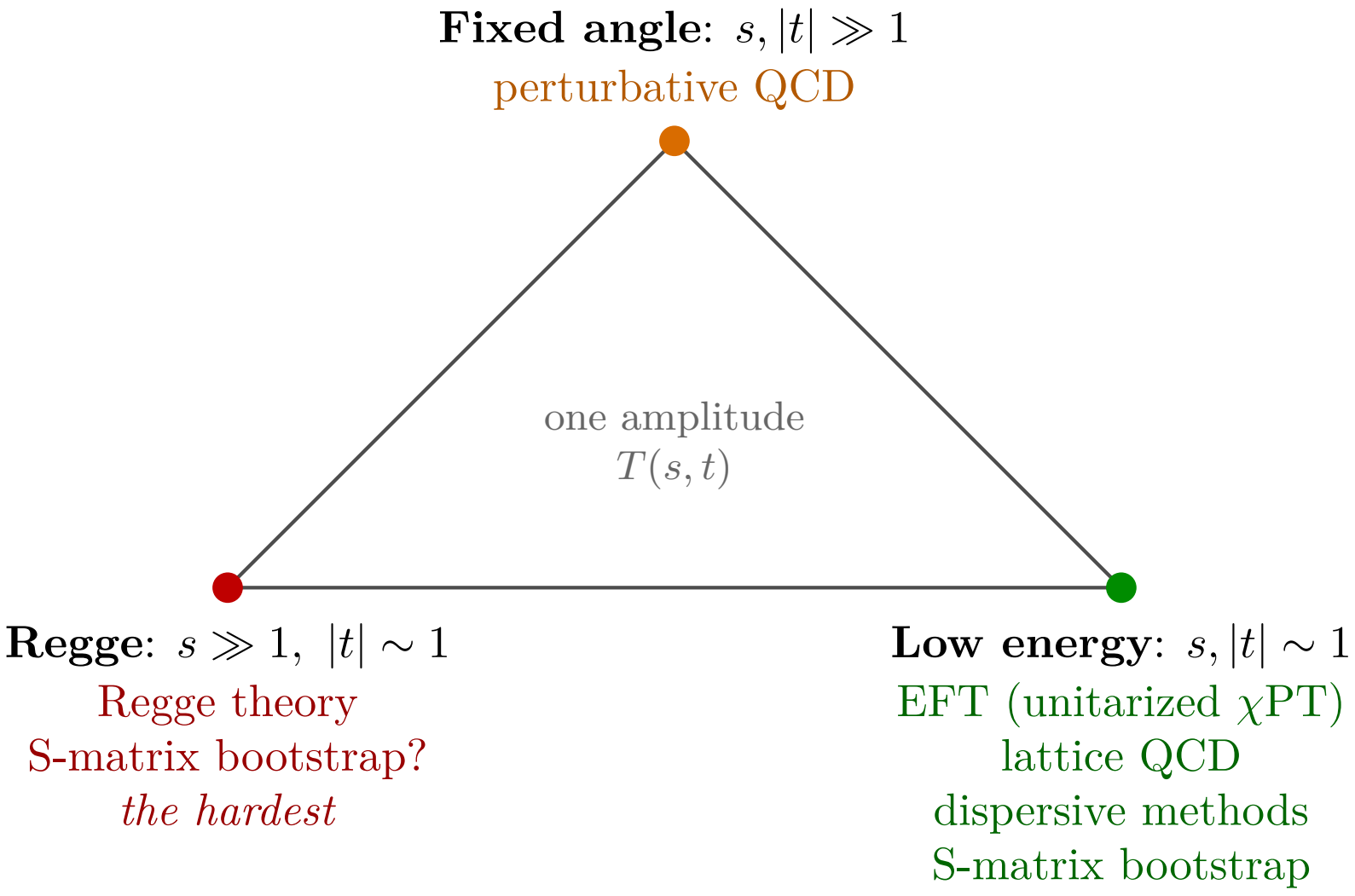

Figure~\ref{fig:qcd-triangle} draws the regimes of a \(2\to2\) amplitude as
the corners of a triangle. At low energy, with the energy
and the momentum transfer of the order of the pion mass, QCD is strongly
coupled, and this is where most tools apply: effective field theory,
lattice QCD, dispersive methods and the S-matrix bootstrap. The bootstrap
is at its strongest here, because a few numbers describe the amplitude and
the constraints tie them together. At high energy and fixed scattering
angle, asymptotic freedom makes QCD perturbative again. The hardest corner
is the Regge regime, high energy at fixed momentum transfer. Neither
perturbation theory nor the lattice reaches it, Regge theory describes it
phenomenologically, and how much the bootstrap can say about it is an
open question. We meet it in the last lecture, where the bootstrap bounds
the total cross-section.

The input is the list of stable particles, the asymptotic states that
reach the detector, with their masses, spins and internal quantum numbers.
Three principles then constrain the S-matrix. \emph{Causality}: no signal
travels faster than light. Together with locality (interactions act at
points, so measurements at spacelike separation cannot disturb each
other), it makes the amplitude an analytic function of the energy and
the momentum transfer. \emph{Crossing}: one analytic
function describes a process and the processes obtained by turning incoming
particles into outgoing antiparticles. \emph{Unitarity}: probabilities add
up to one, so no amplitude can be arbitrarily large. The simplest problem
of this kind, and the one we study in most of these lectures, has a single
stable scalar particle of mass \(m=1\), and nothing else below the
two-particle threshold.

The idea is old. In the 1960s Chew's bootstrap programme hoped that these
three principles, together with the hypothesis that no hadron is more
elementary than any other, would single out the S-matrix of the strong
interactions \cite{Chew:1961ev,Chew:1962eu}.\footnote{QCD turned out to be less egalitarian. The modern
bootstrap keeps the equations and drops the ideology.} The hope of
uniqueness did not survive, and nobody knew how to solve the constraints
without truncating them by hand. Why come back to it now? Two things have
changed. We have changed the question: instead of a unique S-matrix, we
map the whole space of allowed ones and ask where known theories sit in
it. And we have the tools: convex optimization, run on modern computers,
solves the constraints numerically with no truncation by hand. The same
tools turned the conformal bootstrap into a precision method
\cite{Poland:2018epd}. We attack the problem from two sides. The
\emph{primal} bootstrap constructs consistent amplitudes, and so rules
points in; the \emph{dual} bootstrap constructs proofs of inconsistency,
and so rules points out. The primal problem of these lectures is convex,
and large convex problems have been routinely solvable since the
interior-point methods that followed Karmarkar's algorithm of 1984.

\paragraph{Outline.}
Section~\ref{sec:definition} defines the S-matrix and its constraints, for a
single scalar particle. Section~\ref{sec:island} poses the problem that we
follow through the lectures: below the two-particle threshold the amplitude has a
Taylor expansion, and the values of its first two coefficients allowed by
causality, crossing and unitarity form a bounded region, the scalar S-matrix
island. Section~\ref{sec:constraints} turns the constraints into equations, and
Section~\ref{sec:primal} solves them numerically, with the code available at
\begin{center}
\url{https://github.com/andreaguerr/s-matrix-bootstrap-school}.
\end{center}
Section~\ref{sec:extremal} reads the physics of the solutions: bound states,
resonances and virtual states. Section~\ref{chap:pion-scattering} applies the
method to \(\pi\pi\) scattering, Section~\ref{sec:cross-section-bootstrap} to the
total cross-section at high energy, and Section~\ref{sec:open} says where the subject
could go next.

\paragraph{What we assume, and what we leave out.}
We assume a first course in quantum field theory, including the LSZ
reduction formula, and some comfort with complex analysis. The dual bootstrap
enters only through its results. We do not cover primal problems that are not
convex, which neural networks have begun to attack
\cite{Dersy:2023,Gumus:2024nwy,Gumus:2026}, nor spinning and massless particles
\cite{Guerrieri:2020bto,Hebbar:2020ukp,Haring:2022photon}. For the analytic theory of the S-matrix
see \cite{Correia:2020xtr} and the lecture notes of Zhiboedov
\cite{ZhiboedovNotes}, for earlier courses on the S-matrix bootstrap the TASI
lectures of Vieira \cite{Vieira:TASI2019} and Zhiboedov
\cite{Zhiboedov:TASI2025}, for the modern methods for perturbative amplitudes those of
Cheung \cite{Cheung:2017pzi}, and for the conformal bootstrap
\cite{Poland:2018epd}. Solutions to the exercises are sketched in the
appendix, and a star marks the harder ones. If you have time for only a few, do
Exercises~\ref{ex:unitarity_cut_spin_basis}, \ref{ex:one-loop},
\ref{ex:first_primal_solution} and~\ref{ex:black_disk}: the bootstrap is best
learned by bootstrapping.
\section{Definition of the S-matrix problem}
\label{sec:definition}

An S-matrix problem has three ingredients: the particles that can be
scattered, the observables we want to bound, and the principles that
constrain them. This section fixes each ingredient in turn.

\subsection{Asymptotic states}

In a scattering experiment we prepare particles far apart, let them
collide, and detect what flies out. Only particles that live long enough to
reach the detector can appear in this description; they are the
\emph{asymptotic states}.\footnote{That these states exist, and with them the S-matrix, is
a theorem in any quantum field theory where the particle is isolated in the spectrum: the
Haag--Ruelle theory, reviewed in \cite{Hebbar:2026ktn}.} In most of these notes we study the simplest case,
a theory with a single stable particle, a scalar of mass \(m\), which we set to
\(m=1\). A one-particle state is then labelled by its momentum alone, \(\ket{p}\), and the momentum
lies on the positive-energy mass shell,\footnote{We use mostly-minus
signature.}
\begin{equation}
  p^2=m^2,\qquad p^0>0\,.
\end{equation}
Unstable particles, such as resonances, are not in this list. They will
reappear as features of the amplitude, in Section~\ref{sec:extremal}. We
may also assume a \(\mathbb Z_2\) symmetry \(\phi\to-\phi\), which forbids
a cubic coupling. Only towards the end of the lectures do we turn to
pions. There a one-particle state also carries an isospin index,
\(\ket{p,a}\) with \(a=1,2,3\), for the three pions \(\pi^\pm\) and
\(\pi^0\).

For a scalar the momentum is enough. A general one-particle state is
labelled as \(\ket{p,\lambda,a}\), where \(a\) stands for the internal
quantum numbers, such as isospin, and \(\lambda\) is a new label, the spin
or helicity. It is there because of relativistic invariance: the Poincaré
group acts on the Hilbert space, and a one-particle state is, by
definition, an irreducible unitary representation of it, or more precisely
of its covering group \cite{Wigner:1939cj,Weinberg:1995mt}. The
spin labels come from the \emph{little group}, the Lorentz transformations
that leave the momentum unchanged. For a massive particle in \(d\)
spacetime dimensions we can go to the rest frame, \(p=(m,0,\dots,0)\), and
the little group is the group of spatial rotations, \(SO(d-1)\), or its
double cover \(\mathrm{Spin}(d-1)\). In \(d=4\),
\(\mathrm{Spin}(3)\simeq\mathrm{SU}(2)\): this is ordinary spin,
\(J=0,\tfrac12,1,\dots\), with \(2J+1\) polarizations. Our scalar is the
case \(J=0\).

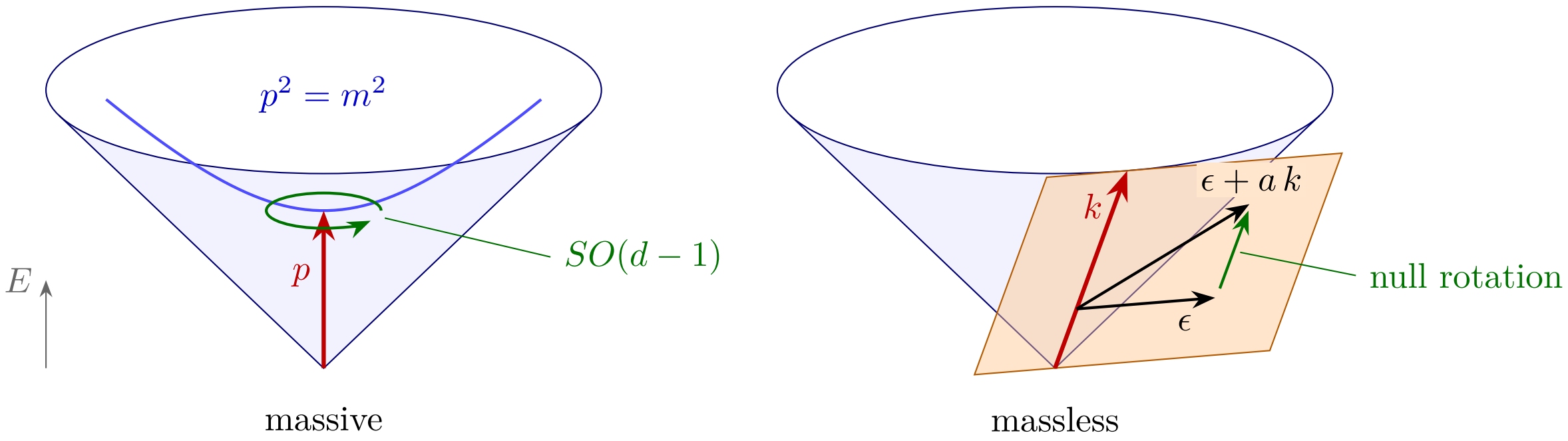
\begin{figure}[t]
\centering
\begin{tikzpicture}[>=Stealth, scale=0.92, font=\small]
  \begin{scope}
    \fill[blue!5] (0,0)--(-2.862,2.73) arc[start angle=197.5,end angle=342.5,x radius=3,y radius=0.9]--cycle;
    \draw[blue!45!black,thin] (0,3) ellipse[x radius=3,y radius=0.9];
    \draw[blue!45!black,thin] (-2.862,2.73)--(0,0)--(2.862,2.73);
    \draw[blue!70,thick,domain=-2.35:2.35,samples=60] plot (\x,{sqrt(1.7*1.7+\x*\x)});
    \draw[red!75!black,very thick,->] (0,0)--(0,1.7);
    \node[red!75!black,left] at (0,1.0) {\(p\)};
    \draw[green!45!black,thick,->] (0.62,1.70) arc[start angle=0,end angle=325,x radius=0.62,y radius=0.19];
    \node[green!45!black,right] at (2.45,1.2) {\(SO(d-1)\)};
    \draw[green!45!black,thin] (2.45,1.2)--(0.66,1.62);
    \node[blue!80!black] at (0,2.95) {\(p^2=m^2\)};
    \draw[->,black!60] (-3.0,0)--(-3.0,0.95) node[left] {\(E\)};
    \node at (0,-0.55) {massive};
  \end{scope}
  \begin{scope}[xshift=7.9cm]
    \fill[blue!5] (0,0)--(-2.862,2.73) arc[start angle=197.5,end angle=342.5,x radius=3,y radius=0.9]--cycle;
    \draw[blue!45!black,thin] (0,3) ellipse[x radius=3,y radius=0.9];
    \draw[blue!45!black,thin] (-2.862,2.73)--(0,0)--(2.862,2.73);
    \fill[orange!45,opacity=0.45] (-0.87,-0.07)--(2.32,0.19)--(3.10,2.32)--(-0.09,2.06)--cycle;
    \draw[orange!70!black,thin] (-0.87,-0.07)--(2.32,0.19)--(3.10,2.32)--(-0.09,2.06)--cycle;
    \draw[red!75!black,very thick,->] (0,0)--(0.78,2.13);
    \node[red!75!black,left] at (0.66,1.75) {\(k\)};
    \draw[thick,->] (0.233,0.639)--(1.73,0.76);
    \node[below] at (1.40,0.72) {\(\epsilon\)};
    \draw[thick,->] (0.233,0.639)--(2.10,1.77);
    \node[above,fill=orange!20,inner sep=1pt] at (2.12,1.84) {\(\epsilon+a\,k\)};
    \draw[green!45!black,thick,->] (1.78,0.86)--(2.09,1.70);
    \node[green!45!black,right] at (3.25,1.0) {null rotation};
    \draw[green!45!black,thin] (3.25,1.0)--(2.0,1.25);
    \node at (0,-0.55) {massless};
  \end{scope}
\end{tikzpicture}
\caption{The little group. Left: a massive momentum \(p\), at rest, is left
unchanged by all rotations of space. Right: a massless momentum \(k\) lies on the
light cone. Null rotations slide a transverse polarization \(\epsilon\) along
\(k\), within the plane tangent to the cone (orange). Only one transverse
direction is drawn, so the rotations \(SO(d-2)\) are not visible.}
\label{fig:little-group}
\end{figure}

A massless particle has no rest frame, and this is where the
classification becomes subtle. Take the momentum along the last axis,
\(k=(E,0,\dots,0,E)\), on the light cone of Figure~\ref{fig:little-group}. The
transformations that leave it unchanged are the
rotations of the \(d-2\) transverse directions, and in addition a set of
\emph{null rotations} that act on the transverse plane like translations:
the little group is \(ISO(d-2)=SO(d-2)\ltimes\mathbb R^{d-2}\), again up
to the covering group. In terms of a basis of transverse polarization
vectors \(\epsilon_i^\mu\), \(i=1,\dots,d-2\), the two kinds of
transformations act as
\begin{equation}
  \epsilon_i^\mu \to R_i{}^j \epsilon_j^\mu\,,
  \qquad
  \epsilon_i^\mu \to \epsilon_i^\mu+a_i k^\mu\,.
\end{equation}
The first rotates the polarizations. The second shifts them by the
momentum, and for ordinary particles it must act trivially on physical
states.\footnote{The representations on which the null rotations act
non-trivially are Wigner's continuous-spin particles; see
\cite{Bellazzini:2024dco} for a modern on-shell discussion.} For a spin-one
particle this is the familiar gauge redundancy
\(\epsilon^\mu\sim\epsilon^\mu+\alpha k^\mu\): the would-be longitudinal
polarization is not physical, which is why a photon has two polarizations
and not three. The graviton has the analogous redundancy: linearized
diffeomorphisms. The physical polarizations then transform only under
the rotations of the \(d-2\) transverse directions, \(SO(d-2)\), or its
double cover \(\mathrm{Spin}(d-2)\) when fermions are included. In
\(d=4\) the transverse plane is two-dimensional, so these are the
rotations about the direction of motion, \(SO(2)\simeq U(1)\); its double
cover \(\mathrm{Spin}(2)\) is again a \(U(1)\). Its label is the helicity,
an integer for bosons and a half-integer for fermions,
\(h\in\tfrac12\mathbb Z\).

\begin{exercise}{One particle states in $d=5$}{one-particle-5}
Classify the ordinary one-particle representations in $d=5$ spacetime
dimensions.
\begin{enumerate}[leftmargin=2em]
\item For a massive particle with $p^2=m^2>0$, identify the little group and
the corresponding spin labels.
\item For a massless particle with $p^2=0$ and $p^0>0$, identify the little
group. Then restrict to ordinary finite-spin particles, for which the
translational part of the little group acts trivially, and determine the
remaining polarization labels.
\item Compare the answer with the familiar $d=4$ case.
\end{enumerate}
\end{exercise}

\subsection{Observables}

The observable is the overlap between what we prepare and what we detect.
Prepare \(n\) particles with momenta \(q_1,\dots,q_n\) far apart in the
past, and ask for the amplitude to find \(m\) particles with momenta
\(p_1,\dots,p_m\) far apart in the future. This is the S-matrix
element~\footnote{We suppress spin, helicity and internal indices. For the
identical scalars of our problem these labels are absent.}
\begin{equation}
  \mathbb{S}_{n\to m}=\braket{p_1,\ldots,p_m;\mathrm{out}}{q_1,\ldots,q_n;\mathrm{in}}\,.
\end{equation}
It is convenient to identify the in- and out-spaces with one Fock space of
free particles and to regard the S-matrix as an operator \(\mathcal S\) on
it, \(\mathbb S_{n\to m}=\bra{p_1,\ldots,p_m}\mathcal S\ket{q_1,\ldots,q_n}\).

The process we study is two scalars scattering into two. Most of the time
the particles simply miss each other, and the S-matrix separates this from
the scattering that does happen:
\begin{equation}
  \bra{p_3,p_4}\mathcal S\ket{p_1,p_2}
  =
  \braket{p_3,p_4}{p_1,p_2}
  +
  i\bra{p_3,p_4}\mathcal T\ket{p_1,p_2}\,,
  \qquad
  \mathcal S=\mathbf 1+i\mathcal T\,.
\end{equation}
The first term is the identity: the particles go through unchanged.\footnote{For
identical scalars it is the Bose-symmetrized product of one-particle
overlaps,
\(\braket{p_3,p_4}{p_1,p_2}=S_{1\to1}(p_3|p_1)S_{1\to1}(p_4|p_2)+S_{1\to1}(p_3|p_2)S_{1\to1}(p_4|p_1)\),
with \(S_{1\to1}(p|q)=2E_p(2\pi)^{d-1}\delta^{(d-1)}(\vec p-\vec q)\) and
\(E_p=\sqrt{m^2+|\vec p|^2}\). In LSZ language these terms come from the
disconnected products of two-point functions in the four-point
correlator.} The second contains the interaction. Momentum conservation
gives it an overall delta function, and what remains is the scattering
amplitude \(T\):
\begin{equation}
  \bra{p_3,p_4}\mathcal T\ket{p_1,p_2}
  =
  (2\pi)^d\,\delta^{(d)}(p_1+p_2-p_3-p_4)\,T(p_1,\dots,p_4)\,.
\end{equation}
The function \(T\) is what a \(2\to2\) experiment measures, and it is the
object of these lectures. It has mass dimension \(4-d\), so in \(d=4\) it
is a pure number, and so are the bounds on it. In a local QFT, \(T\) is
computed by LSZ reduction: take the connected time-ordered four-point
function, amputate the external propagators, and put the momenta on shell.

The S-matrix is not the only observable of a QFT. Matrix elements of local
operators between asymptotic states, the form factors, are observables too. A
familiar example is the electromagnetic form factor of the pion,
\begin{equation}
  \bra{\pi^+(p_1)\pi^-(p_2)}J^\mu_{\rm EM}(0)\ket{0}
  =
  (p_1-p_2)^\mu F_\pi(s)\,,
  \qquad
  s=(p_1+p_2)^2\,,
\end{equation}
whose value at zero momentum transfer is the electric charge, and whose slope
is the charge radius. In gravity there are no local observables of this kind,
and in asymptotically flat space the S-matrix is the natural one; see
\cite{Pasterski:2021raf} for a modern formulation.

Our choice of a massive scalar also avoids a real difficulty. When forces
have long range, as in QED or gravity, a charged particle is always
accompanied by its field and by arbitrarily soft radiation. An amplitude
with a fixed number of particles is then not by itself physical, and one must
use dressed states or inclusive observables. With a mass gap the definition
above is the physical one.

\subsection{Constraints}

\begin{figure}[tb]
  \centering
  \begin{tikzpicture}[>=Stealth]
    \begin{scope}
      \draw[->,gray] (-2.4,0) -- (3.0,0) node[right,black] {\(t\)};
      \draw[->,gray] (0,-0.3) -- (0,2.0) node[above,black] {\(S(t)\)};
      \draw[very thick,blue!70!black] (-2.3,0) -- (0,0);
      \draw[very thick,blue!70!black,domain=0:2.8,samples=60,smooth]
        plot (\x,{3.2*\x*exp(-1.6*\x)});
      \node[font=\small,align=center] at (-1.25,0.55) {\(S(t)=0\)\\for \(t<0\)};
    \end{scope}
    \begin{scope}[xshift=6.6cm,yshift=0.6cm]
      \fill[blue!10] (-2.2,0) rectangle (2.2,1.7);
      \draw[->,gray] (-2.3,0) -- (2.5,0) node[right,black] {\(\re\omega\)};
      \draw[->,gray] (0,-1.2) -- (0,1.9) node[above,black] {\(\im\omega\)};
      \node[font=\small,align=center] at (1.1,1.0) {\(S(\omega)\)\\analytic};
      \node[font=\small,align=center,gray] at (1.1,-0.7) {no guarantee};
    \end{scope}
    \draw[->,thick] (3.5,0.8) -- node[above,font=\small] {Fourier} (4.2,0.8);
  \end{tikzpicture}
  \caption{The signal model of causality. Left: a response kernel that
  vanishes before the signal arrives, \(S(t)=0\) for \(t<0\). Right: its
  Fourier transform is then analytic in the upper half of the complex
  frequency plane (shaded), because \(e^{i\omega t}\) decays there for
  every \(t>0\). Nothing is implied in the lower half-plane.}
  \label{fig:signal-model}
\end{figure}
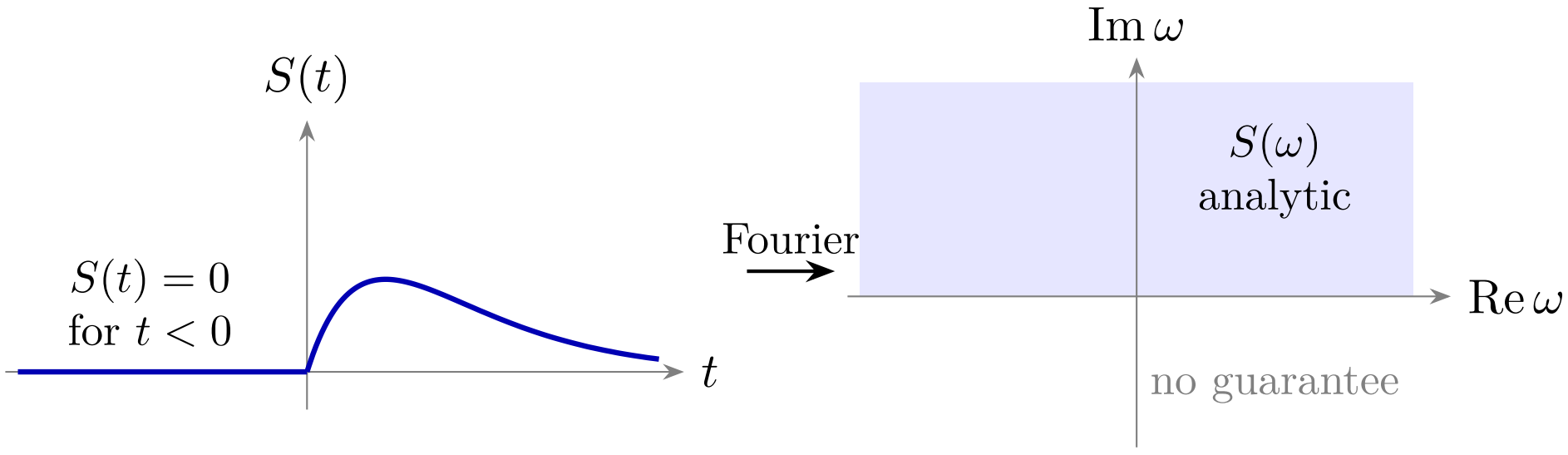

\paragraph{Causality.}\label{causality1}
The cleanest way to see what causality does is a linear response. Suppose
an incoming signal \(f_{\rm in}(t)\) produces an outgoing one through a
kernel,
\begin{equation}
  f_{\rm out}(t)=\int_{-\infty}^{\infty} dt'\,S(t-t')f_{\rm in}(t')\,.
\end{equation}
Causality means that the output at time \(t\) does not depend on the input
at later times, so the kernel vanishes before the signal arrives,
\(S(t)=0\) for \(t<0\), as in Figure~\ref{fig:signal-model}. Its Fourier
transform is then an integral over positive times only,
\begin{equation}
  S(\omega)=\int_0^\infty dt\, e^{i\omega t}S(t)\,,
\end{equation}
and for \(\im\omega>0\) the factor \(e^{i\omega t}\) decays, so the integral
converges and defines an analytic function of \(\omega\) in the upper
half-plane.\footnote{This needs a condition on the late-time growth of
\(S(t)\). It is enough that \(S(t)\) is a tempered distribution, and then
\(S(\omega)\) is also polynomially bounded.} In this model,
causality \emph{is} analyticity, together with a bound on the growth at
large \(\omega\). This is the prototype of the relation between causality,
analyticity and polynomial boundedness in relativistic scattering
\cite{ZhiboedovNotes,Camanho:2014apa}.

The proof in a relativistic QFT has the same ingredients, compared in
Table~\ref{tab:causality}. Causality is a property of the local operators: measurements at
spacelike separation do not influence each other,
\begin{equation}
  [\mathcal O_1(x),\mathcal O_2(y)]=0\,,
  \qquad
  (x-y)^2<0\,.
\end{equation}
The LSZ formula writes the amplitude, schematically, as the Fourier transform of
a retarded commutator,
\begin{equation}
  T\sim\int \dd^4x\,e^{iq\cdot x}\,\theta(x^0)\,
  \bra{p'}[\mathcal O(x),\mathcal O(0)]\ket{p}\,,
\end{equation}
where \(q\) is the momentum of one of the particles and \(\mathcal O\) the local operator
that creates it. The commutator vanishes unless \(x\) is in the future light cone, as
\(S(t)\) vanishes unless \(t>0\), and \(e^{iq\cdot x}\) decays there if \(\im q\)
is also in the future light cone.

The new difficulty is the mass shell. Write \(q=a+ib\) with \(b\) timelike. Then
\(q^2=m^2\) requires \(a\cdot b=0\), so \(a^2\leq0\), and
\(q^2=a^2-b^2<0\): no point of this domain is on shell. Reaching the physical
amplitude takes two more ingredients, which the model does not need: the
spectrum of the theory, with its mass gap, and unitarity.

\begin{table}[tb]
\centering
\renewcommand{\arraystretch}{1.2}
\begin{tabular}{lll}
\hline
 & signal model & relativistic QFT\\
\hline
causality & \(S(t)=0\) for \(t<0\) & commutator zero at spacelike separation\\
variable & frequency \(\omega\) & momentum \(q\), on the mass shell\\
analytic for & \(\im\omega>0\) & \(\im q\) in the future light cone, off shell\\
growth & \(S(t)\) tempered & fields tempered\\
negative energy & \(S(-\omega)=S(\omega)^*\) & a different process, by crossing\\
also needed & nothing & mass gap, unitarity\\
\hline
\end{tabular}
\caption{The ingredients of the relation between causality and analyticity.}
\label{tab:causality}
\end{table}

The outcome is that the amplitude is the boundary value of a
function that is analytic in a domain of complex momenta. We assume that its
singularities are only where on-shell intermediate states can propagate: poles for
single particles and branch cuts for multiparticle states. In the
bootstrap, causality therefore enters as an assumption about where the
amplitude may be singular. Section~\ref{sec:analyticity} says how much of
this is proved and how much is assumed; for \(2\to2\) scattering it is this
analyticity that makes dispersion relations possible.

\paragraph{Unitarity.}
Probability is conserved: whatever goes in must come
out, so \(\mathcal S^\dagger \mathcal S=\mathbf 1\). With
\(\mathcal S=\mathbf 1+i\mathcal T\) this reads
\(\mathcal T-\mathcal T^\dagger=i\,\mathcal T^\dagger \mathcal T\). Taking the
matrix element between an initial state \(i\) and a final state \(f\),
writing \(T_{i\to f}=\bra f\mathcal T\ket i\), and inserting a complete set
of asymptotic states, \(\mathbf 1=\sum_n \int \dd\Phi_n\,\ket n\bra n\),
we find
\begin{equation}
  T_{i\to f}-T_{f\to i}^*
  =
  i\sum_n\int \dd\Phi_n\,
  T_{f\to n}^*\,T_{i\to n}\,.
  \label{eq:unitarity_general}
\end{equation}
The sum runs over the states \(n\) that can actually be produced, on
shell, at the given energy.

\begin{figure}[tb]
  \centering
  \begin{tikzpicture}[>=Stealth,blob/.style={circle,draw,thick,fill=gray!20,minimum size=0.9cm}]
    \node at (-0.9,0) {\(2\,\im\)};
    \node[blob] (A) at (0.6,0) {\(T\)};
    \draw[thick] (A) -- ++(150:1.0); \draw[thick] (A) -- ++(210:1.0);
    \draw[thick] (A) -- ++(30:1.0);  \draw[thick] (A) -- ++(-30:1.0);
    \node at (2.4,0) {\(=\;\displaystyle\sum_n\int\! d\Phi_n\)};
    \node[blob] (L) at (4.2,0) {\(T\)};
    \node[blob] (R) at (6.6,0) {\(T^*\)};
    \draw[thick] (L) -- ++(150:1.0); \draw[thick] (L) -- ++(210:1.0);
    \draw[thick] (R) -- ++(30:1.0);  \draw[thick] (R) -- ++(-30:1.0);
    \foreach \y in {-0.3,-0.1,0.1,0.3} \draw[thick] (L.east |- 0,\y) -- (R.west |- 0,\y);
    \draw[dashed,red!70!black,thick] (5.4,-0.9) -- (5.4,0.9) node[above,font=\small] {\(n\) on shell};
    \node at (8.0,0) {\(\;\geq 0\)};
  \end{tikzpicture}
  \caption{The optical theorem: the imaginary part of the forward amplitude is
  the total rate of scattering into all on-shell states \(n\).}
  \label{fig:unitarity-cut}
\end{figure}
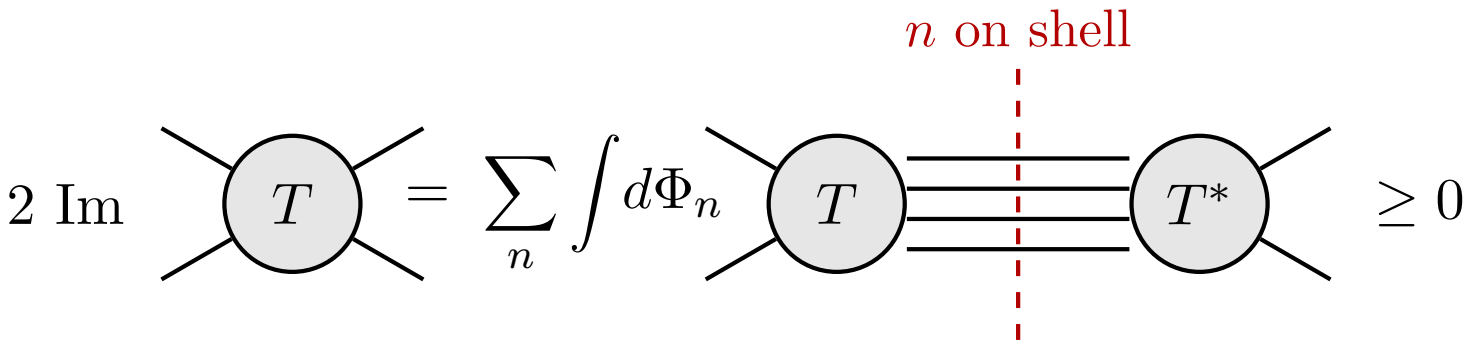

For forward scattering, \(f=i\), this becomes the optical theorem,
\begin{equation}
  2\,\im T_{i\to i}
  =
  \sum_n\int \dd\Phi_n\,|T_{i\to n}|^2\geq0\,.
\end{equation}
Figure~\ref{fig:unitarity-cut} shows it as a picture. Positivity alone fixes the
signs of some low-energy couplings, as we will see in
Section~\ref{sec:dispersion-coefficients}. The full relation
\eqref{eq:unitarity_general} says more: its right-hand side is quadratic in the
amplitude and its left-hand side is linear, so the amplitude cannot be large. For
partial waves this bound becomes the unit disk of Section~\ref{sec:disk}.

Which states \(n\) contribute depends on the energy. For two identical
particles of mass \(m\), the lightest intermediate state is two particles,
which can be produced only for centre-of-mass energy \(E\geq2m\). Above
higher thresholds more states contribute, and each threshold is set by the
masses of the particles produced.\footnote{With several mass scales the
amplitude can also have \emph{anomalous thresholds}: singularities on the
physical sheet whose position is not the total mass of any intermediate
state. They come from triangle and more complicated diagrams in which all
internal particles are on shell at once, and they appear when an external
particle is loosely bound. The deuteron is the classic example. Its form
factor is singular at \(t\simeq16\gamma^2\), where \(\gamma\simeq46\)~MeV is
the binding momentum, well below the lightest normal threshold
\(t=4m_\pi^2\): the singularity reflects the large size \(1/\gamma\) of the
deuteron. They are absent in our problem, with a single particle and no
bound states. Their treatment requires a
refinement of the naive single-channel unitarity relation, often called
\emph{extended unitarity}; see
\cite{Eden:1966,Homrich:2019cbt,Correia:2022dyp}.}

The left-hand side of \eqref{eq:unitarity_general} is the difference of
two amplitudes, for \(i\to f\) and, conjugated, for \(f\to i\). To turn
unitarity into a statement about one analytic function we need one more
property, \emph{hermitian analyticity}: the two are the boundary values of
the same analytic function, approached from the two sides of the branch
cut that the intermediate states produce. The difference is then the
discontinuity across the cut, also called the absorptive part of the
amplitude,
\begin{equation}
  T_{i\to f}-T^*_{f\to i}=2i\,\disc T_{i\to f}\,,
\end{equation}
and unitarity becomes an equation for it,
\begin{equation}
  2\,\disc T_{i\to f}
  =
  \sum_n\int \dd\Phi_n\,
  T_{f\to n}^*\,T_{i\to n}\,.
  \label{eq:unitarity_schematic}
\end{equation}
The intermediate states on the right are the singularities that causality
allowed; unitarity fixes their strength. For
identical scalars hermitian analyticity is real analyticity,
\(T(s^*,t^*)=T(s,t)^*\). It follows from the axioms of a local QFT, while in an
abstract S-matrix approach it is assumed \cite{Eden:1966,Polkinghorne:1966}.

Together, these constraints bound the couplings, as we show in
Section~\ref{sec:constraints}. A low-energy coupling is the value of
the amplitude, or of its derivatives, at a point below threshold. By analyticity,
Cauchy's theorem writes it as an integral over the energies above threshold, and
there unitarity bounds every partial wave.

\begin{exercise}{Causal and acausal signals}{causal_signals}
Take the signal model, and three candidates for \(S(\omega)\), with \(a\) real
and \(\gamma>0\),
\begin{equation}
  S_1=e^{i\omega a}\,,
  \qquad
  S_2=\frac{\omega-i\gamma}{\omega+i\gamma}\,,
  \qquad
  S_3=\frac{\omega+i\gamma}{\omega-i\gamma}\,.
\end{equation}
\begin{enumerate}[leftmargin=2em]
\item Show that all three satisfy \(|S(\omega)|=1\) for real \(\omega\), so that
unitarity alone cannot tell them apart.
\item Compute \(S(t)\) for each of them. Which ones are causal?
\item \(S_1\) is analytic everywhere, for either sign of \(a\). Which assumption
fails when \(a<0\)?
\item Let \(S(\omega)\) be analytic and polynomially bounded in the upper
half-plane, with \(|S|\leq1\) on the real axis. Use the maximum modulus principle
to show that \(|S(i\kappa)|\leq1\) for every \(\kappa>0\). Check that the acausal
candidates violate this bound.
\end{enumerate}
\end{exercise}

\section{The \texorpdfstring{\(2\to2\)}{2 to 2} amplitude and the scalar island}\label{sec:island}

Section~\ref{sec:definition} fixed the input, one scalar of mass \(m=1\), and
the object, the amplitude \(T\) for two scalars to scatter into two. In this
section we introduce the variables on which \(T\) depends, state crossing
symmetry, and turn the amplitude near low energy into a list of real
numbers, the S-matrix data \(c_{n,m}\). We then meet the scalar island of
Figure~\ref{fig:island}, the set of values of the first two of these numbers
that consistency allows, and say what its points mean.

\subsection{\texorpdfstring{\(2\to2\)}{2 to 2} kinematics and crossing}\label{sec:kinematics}

Two scalars with momenta \(p_1,p_2\) collide and two come out with
momenta \(p_3,p_4\), all on shell, \(p_i^2=m^2\). By Lorentz invariance the
amplitude depends only on the invariants that can be built from the
momenta, the Mandelstam variables
\begin{equation}
  s=(p_1+p_2)^2\,,
  \qquad
  t=(p_1-p_3)^2\,,
  \qquad
  u=(p_1-p_4)^2\,.
\end{equation}
In the centre-of-mass frame \(s\) is the total energy squared, and \(t\)
and \(u\) measure the momentum transferred to the particles that come out
in the direction of \(p_3\) and \(p_4\). Momentum conservation leaves only
two of them independent,
\begin{equation}
  s+t+u=4m^2\,,
\end{equation}
so we write the amplitude as \(T(s,t,u)\), or \(T(s,t)\) with
\(u=4m^2-s-t\). We often set \(m=1\).

For real scattering, \(s\geq4m^2\), and the other two invariants are fixed
by the scattering angle \(\theta\). With \(z=\cos\theta\),
\begin{equation}
  t(s,z)=-\frac{s-4m^2}{2}(1-z)\,,
  \qquad
  u(s,z)=-\frac{s-4m^2}{2}(1+z)\,,
  \qquad
  z=1+\frac{2t}{s-4m^2}\,.
\end{equation}
Forward scattering, \(z=1\), has \(t=0\); backward scattering, \(z=-1\),
has \(u=0\). In between, \(t\) and \(u\) are negative: in the physical
region of this process they are spacelike momentum transfers.

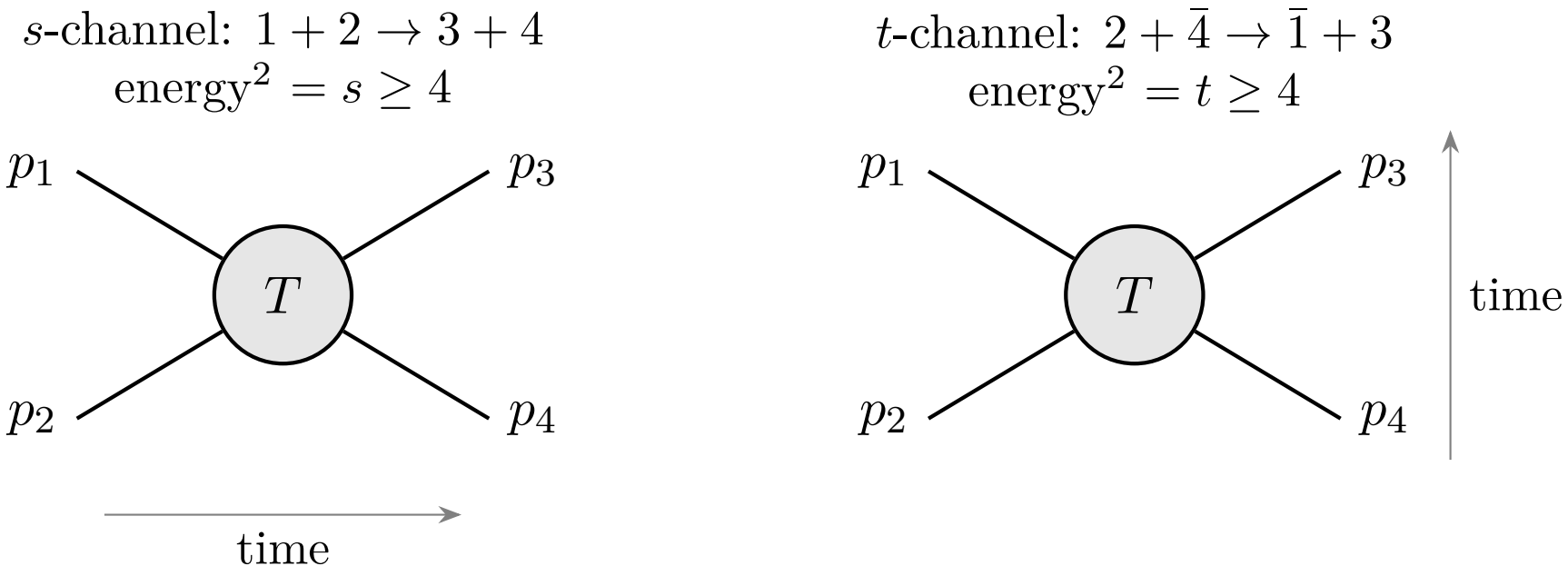
\begin{figure}[tb]
  \centering
  \begin{tikzpicture}[>=Stealth,blob/.style={circle,draw,thick,fill=gray!20,minimum size=1.0cm}]
    \begin{scope}
      \node[blob] (A) at (0,0) {\(T\)};
      \draw[thick] (A) -- (-1.5,0.9) node[left] {\(p_1\)};
      \draw[thick] (A) -- (-1.5,-0.9) node[left] {\(p_2\)};
      \draw[thick] (A) -- (1.5,0.9) node[right] {\(p_3\)};
      \draw[thick] (A) -- (1.5,-0.9) node[right] {\(p_4\)};
      \draw[->,gray] (-1.3,-1.6) -- node[below,font=\small,black] {time} (1.3,-1.6);
      \node[font=\small,align=center] at (0,1.7) {\(s\)-channel: \(1+2\to3+4\)\\energy\(^2\) \(=s\geq4\)};
    \end{scope}
    \begin{scope}[xshift=6.2cm]
      \node[blob] (B) at (0,0) {\(T\)};
      \draw[thick] (B) -- (-1.5,0.9) node[left] {\(p_1\)};
      \draw[thick] (B) -- (-1.5,-0.9) node[left] {\(p_2\)};
      \draw[thick] (B) -- (1.5,0.9) node[right] {\(p_3\)};
      \draw[thick] (B) -- (1.5,-0.9) node[right] {\(p_4\)};
      \draw[->,gray] (2.3,-1.2) -- node[right,font=\small,black] {time} (2.3,1.2);
      \node[font=\small,align=center] at (0,1.7) {\(t\)-channel: \(2+\bar 4\to\bar 1+3\)\\energy\(^2\) \(=t\geq4\)};
    \end{scope}
  \end{tikzpicture}
  \caption{Crossing. The same amplitude \(T\) read with time running
  left to right (left) describes \(1+2\to3+4\), with centre-of-mass
  energy squared \(s\). Read with time running upwards (right), it
  describes \(2+\bar4\to\bar1+3\): an outgoing particle of momentum
  \(p\) becomes an incoming antiparticle of momentum \(-p\), and vice
  versa, and the energy squared of the new process is
  \((p_2-p_4)^2=(p_1-p_3)^2=t\). For identical real scalars
  the particle is its own antiparticle, so all three channels are the
  same physical process and \(T\) is symmetric under every permutation of
  \(s,t,u\).}
  \label{fig:s2-crossing}
\end{figure}

The same amplitude describes other processes. Read the diagram of
Figure~\ref{fig:s2-crossing} with time running upwards instead of to the
right: particle 4 now comes in, as an antiparticle with momentum
\(-p_4\), and particle 1 goes out, as an antiparticle with momentum
\(-p_1\). The energy squared of this new process is
\((p_2-p_4)^2=(p_1-p_3)^2=t\), so its physical
region is \(t\geq4m^2\) with \(s,u\leq0\); in the same way the \(u\)-channel
process has \(u\geq4m^2\) with \(s,t\leq0\). The content of crossing is that
one analytic function of complex \(s\) and \(t\) has all three physical
regions as boundary values: they are connected by analytic continuation
once the external momenta are complexified. For identical real scalars
each particle is its own antiparticle, so the three processes are the same
process with the particles relabelled, and the amplitude is fully
symmetric,
\begin{equation}
  T(s,t,u)=T(\pi(s,t,u))\,,
  \qquad
  \pi\in S_3\,.
\end{equation}
This is the third principle of the bootstrap, next to causality and
unitarity.\footnote{A rigorous proof of crossing symmetry in local QFT is
technically involved. For \(2\to2\) amplitudes of stable particles, see the
classic work of Bros, Epstein and Glaser \cite{Bros:1965kbd}; see also modern
discussions such as \cite{Mizera:2021ujs}.}

\subsection{The Mandelstam plane and the S-matrix data}

\begin{figure}[tb]
    \centering
    \includegraphics[width=0.8\linewidth]{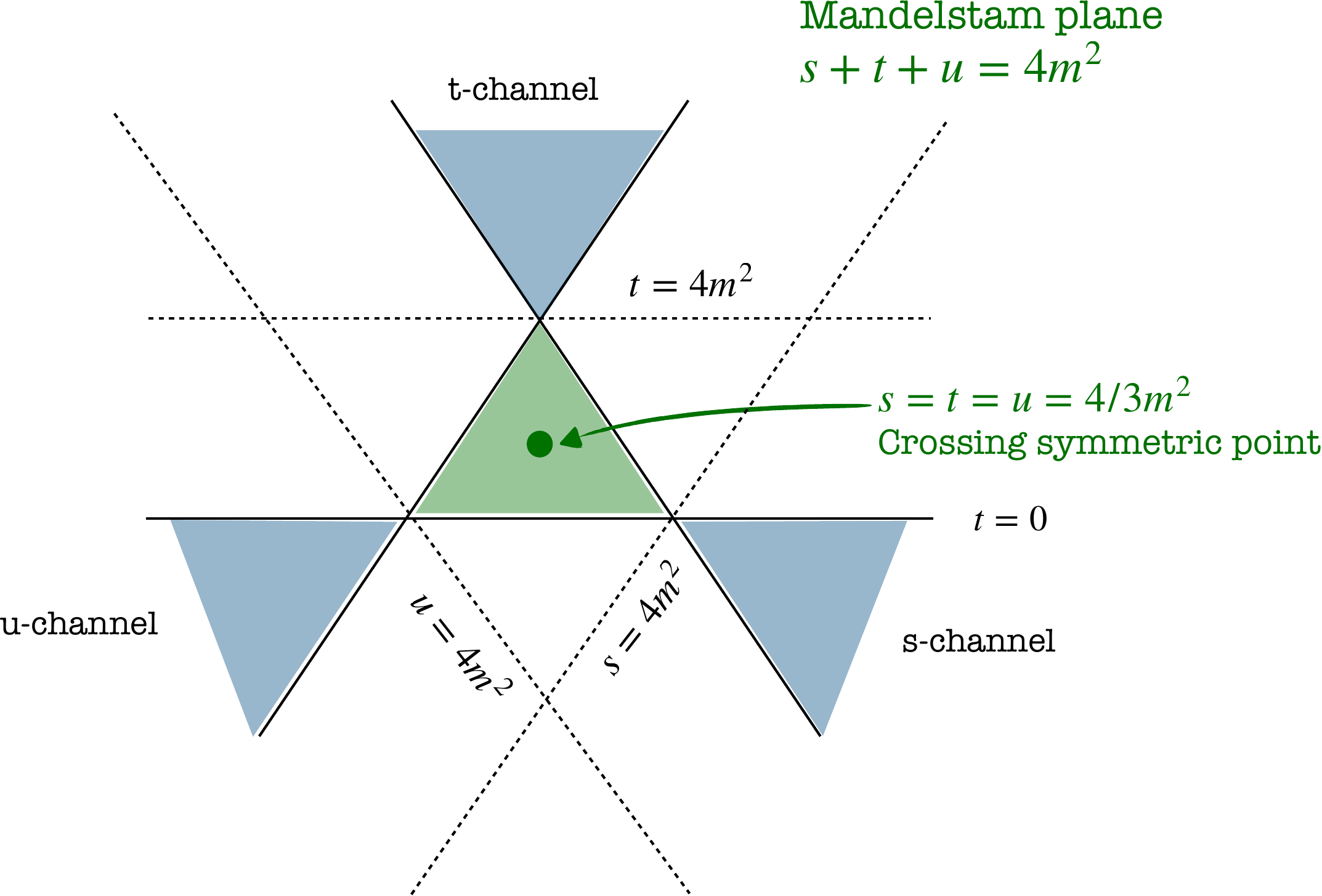}
    \caption{The Mandelstam plane for \(m=1\). Blue: the physical regions of the
    three channels. Green: the Mandelstam triangle, with the crossing-symmetric
    point at its centre.}
    \label{fig:mandelstam-plane}
\end{figure}

Since \(s+t+u=4\), the amplitude lives on a plane, shown in
Figure~\ref{fig:mandelstam-plane}. Its centre is the Mandelstam triangle,
\(s,t,u<4\), below the two-particle threshold of every channel. There the sum over
intermediate states in \eqref{eq:unitarity_schematic} is empty. Away from possible
poles, the amplitude is therefore analytic and, by hermitian analyticity, real,
and we can expand it in a Taylor series.

The natural expansion point is the centre of the triangle, where the three
channels are on the same footing, \(s=t=u=\tfrac43\). We measure the
distance from it with
\begin{equation}
  \bar s=s-\tfrac43\,,
  \qquad
  \bar t=t-\tfrac43\,,
  \qquad
  \bar u=u-\tfrac43\,,
  \qquad
  \bar s+\bar t+\bar u=0\,.
\end{equation}
Crossing allows only symmetric functions of \(\bar s,\bar t,\bar u\), and
since the three add up to zero every symmetric polynomial in them is a
polynomial in just two building blocks, the quadratic and the cubic
invariants
\begin{equation}
  \sigma=\bar s^2+\bar t^2+\bar u^2\,,
  \qquad
  \tau=\bar s\,\bar t\,\bar u\,.
\end{equation}
The low-energy expansion of the amplitude is therefore a double series,
\begin{equation}
  \frac{T(s,t,u)}{32\pi}=\sum_{n,m\geq0} c_{n,m}\,\sigma^n\tau^m\,.
  \label{eq:s2-low-energy-expansion}
\end{equation}
The coefficients \(c_{n,m}\) are real, because the expansion point lies
in the triangle where \(T\) is real.\footnote{The factor \(32\pi\) matches
the normalization of partial waves in Section~\ref{sec:disk}: a constant
amplitude \(T=32\pi c_{0,0}\) has S-wave \(f_0=2c_{0,0}\).} They are the
\emph{S-matrix data}: the Taylor coefficients of an analytic function, well
defined in any theory, with no Lagrangian in sight. Only when the theory is
weakly coupled at low energy can they be read as the Wilson coefficients of
an effective field theory, as we see next. The first two are the ones of
Figure~\ref{fig:island}: \(c_{0,0}\) is the value of the amplitude at the
symmetric point, and \(c_{1,0}\) its curvature there.

\subsection{The scalar S-matrix island}

\begin{figure}[tb]
  \centering
  \includegraphics[width=0.85\linewidth]{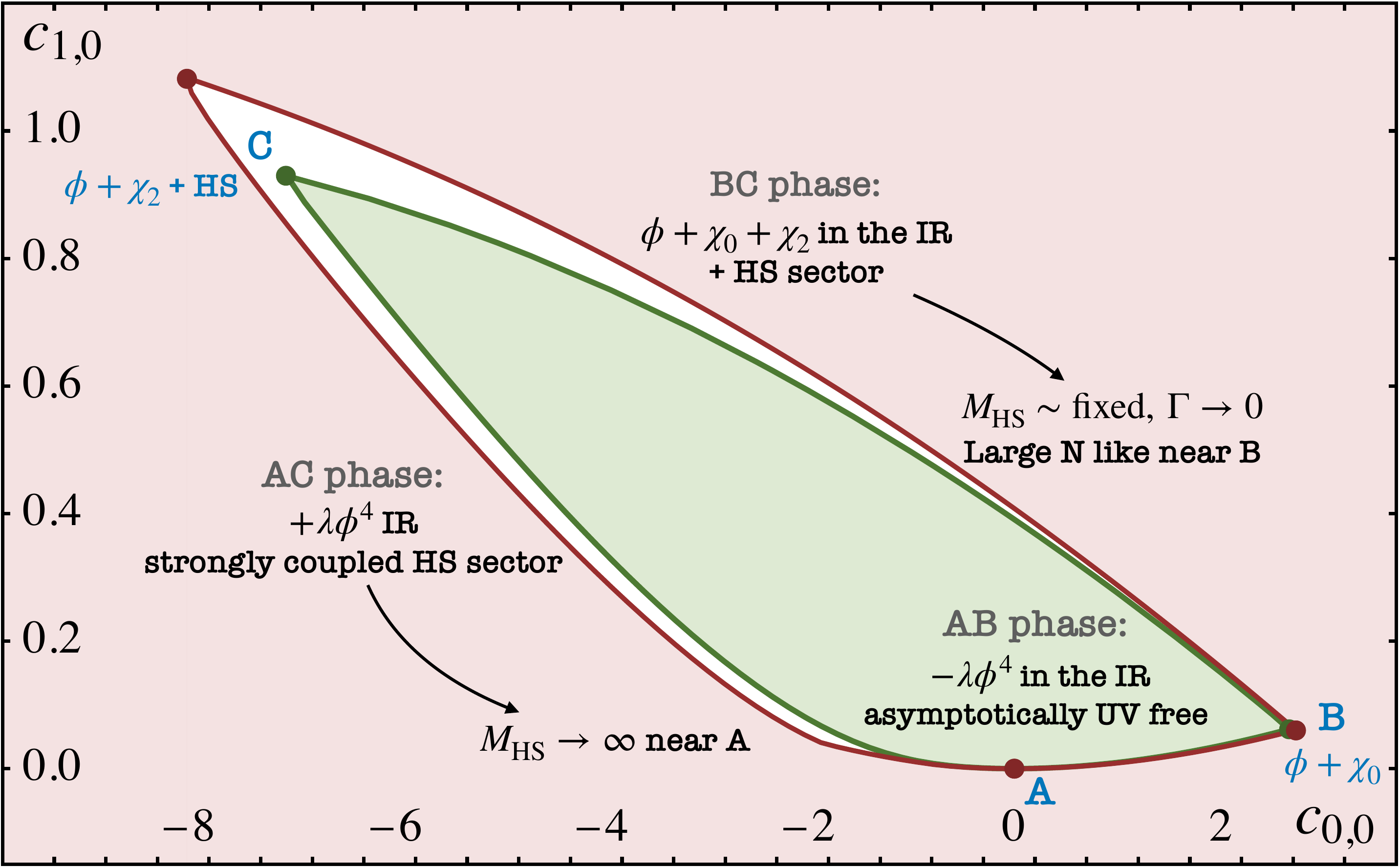}
  \caption{The scalar S--matrix island: the values of the two leading
  low-energy constants \(c_{0,0}\) (horizontal) and \(c_{1,0}\) (vertical)
  that a causal, crossing-symmetric and unitary amplitude of one scalar of
  mass \(m=1\) can have. The green region is ruled in by the primal
bootstrap of Section~\ref{sec:primal}: each of its points is an explicit
amplitude that satisfies every constraint. The red region is ruled out by
the dual bootstrap. The true boundary lies between the two, and where the
gap is still wide the extent of the island is known only within it.
  The free theory sits at the bottom, at \(A=(0,0)\). The two cusps
  \(B\) and \(C\) are amplitudes with a state at the two-particle
  threshold, of spin zero (\(\chi_0\)) and spin two (\(\chi_2\))
  respectively. The three arcs between \(A\), \(B\) and \(C\) are three
  ``phases'', with different ultraviolet physics, labelled inside the plot
  (HS stands for a tower of higher-spin states). Adapted from
  \cite{EliasMiro:2026utl}.}
  \label{fig:island}
\end{figure}

The \(c_{n,m}\) could a priori be any real numbers. The statement of the
bootstrap is that they cannot: causality, crossing and unitarity together
confine them to a bounded region, and Figure~\ref{fig:island} shows its
simplest projection, onto the plane of \(c_{0,0}\) and \(c_{1,0}\), keeping
only
\begin{equation}
  \frac{T(s,t,u)}{32\pi}=c_{0,0}+c_{1,0}\,\sigma+\dots
\end{equation}
The island is mapped from two sides \cite{Chen:2022nym,EliasMiro:2022xaa,EliasMiro:2026utl}.
Primal amplitudes, which satisfy every constraint, give points that are
certainly inside; dual functionals exclude regions that are certainly
outside. The boundary is where the two meet.

The meaning of \(c_{0,0}\) and \(c_{1,0}\) is clearest in a weakly
coupled effective field theory. Suppose that the only stable particle
below a cutoff \(\Lambda\) is a real scalar \(\phi\) with the \(\mathbb Z_2\)
symmetry \(\phi\to-\phi\), and take, in units \(m=1\),
\begin{equation}
  \mathcal L
  =
  \frac12(\partial\phi)^2
  -
  \frac12\phi^2
  -
  \frac{\lambda}{4!}\phi^4
  +
  \frac{g_2}{2\Lambda^4}
  \left[(\partial\phi)^2\right]^2
  +\cdots\,.
\end{equation}
At tree level the two couplings give (Exercise~\ref{ex:tree-level})
\begin{equation}
  32\pi c_{0,0}
  =
  -\lambda+\frac{4g_2}{3\Lambda^4}
  +\cdots\,,
  \qquad
  32\pi c_{1,0}
  =
  \frac{g_2}{\Lambda^4}
  +\cdots\,.
\end{equation}
So \(c_{0,0}\) is the strength of the contact interaction at the symmetric
point, and \(c_{1,0}\) that of the first interaction with derivatives.

Loops also contribute. We define \(\lambda\) as the renormalized quartic
coupling at the symmetric point, so that the one-loop correction to
\(c_{0,0}\) is absorbed in it. The one-loop \(\lambda\phi^4\) contribution
to \(c_{1,0}\) is then finite and fixed,
\begin{equation}
  32\pi c_{1,0}
  =
  \frac{g_2}{\Lambda^4}
  +
  \frac{9\lambda^2}{8192\pi^2}
  \left(
    14
    -
    15\sqrt2\,\arctan\frac{1}{\sqrt2}
  \right)
  +\cdots\,.
\end{equation}
The bracket is \(0.944\) to three digits, so the loop adds about
\(1.05\times10^{-4}\lambda^2\) to \(32\pi c_{1,0}\): positive, as it must
be, since a pure \(\lambda\phi^4\) theory with \(g_2=0\) still has to sit
at \(c_{1,0}\geq0\) (Section~\ref{sec:dispersion-coefficients}). This
dictionary holds only when the theory is weakly coupled and the scales are
separated,
\begin{equation}
  E^2\ll \Lambda^2\,,
  \qquad
  |\lambda|\ll 16\pi^2\,.
\end{equation}
Away from this regime \(c_{0,0}\) and \(c_{1,0}\) remain perfectly good
S-matrix data, but they should not be read as couplings of a weakly coupled
Lagrangian. Most of the island lies there. At tree level the condition
\(|\lambda|\ll16\pi^2\approx158\) means \(|c_{0,0}|\ll1.6\): weak coupling
describes only a small neighbourhood of the free theory, and most of
Figure~\ref{fig:island} is strongly coupled.

The loop has a consequence that is visible on the island. In a pure
\(\lambda\phi^4\) theory, \(g_2=0\), the two numbers are no longer
independent. At leading order \(32\pi c_{0,0}=-\lambda\), and eliminating
\(\lambda\) gives
\begin{equation}
  c_{1,0}
  =
  \frac{9}{256\pi}
  \left(14-15\sqrt2\,\arctan\frac{1}{\sqrt2}\right)c_{0,0}^2
  \approx 0.011\,c_{0,0}^2\,.
\end{equation}
A quartic coupling, however weak, therefore lifts \(c_{1,0}\) off zero,
quadratically. The reason is unitarity: the probability of scattering is
quadratic in \(c_{0,0}\), and it makes \(c_{1,0}\) positive
(Section~\ref{sec:dispersion-coefficients}). Near the free theory \(A\), this
parabola is the lower edge of the island. We derive it in
Exercise~\ref{ex:one-loop}, with the tools of Section~\ref{sec:constraints}.

\begin{exercise}{Tree-level matching}{tree-level}
Show that the interactions
\(-\frac{\lambda}{4!}\phi^4+\frac{g_2}{2\Lambda^4}[(\partial\phi)^2]^2\) give
\begin{equation}
  T_{\rm tree}(s,t,u)
  =
  -\lambda
  +
  \frac{g_2}{\Lambda^4}
  \left[
    (s-2)^2+(t-2)^2+(u-2)^2
  \right].
\end{equation}
Expand around the symmetric point and derive the tree-level values of
\(c_{0,0}\) and \(c_{1,0}\) quoted above.
\end{exercise}

The boundary is the most interesting part of the island: each of its points is
one extremal amplitude, whose physics we can study. Section~\ref{sec:primal}
explains how to find them. The physics changes along the boundary
\cite{EliasMiro:2026utl}. Three points are special. The free theory,
\(A\), has all low-energy data zero. The two cusps carry a state exactly
at the two-particle threshold \(s=4\): of spin zero at \(B\) and of spin
two at \(C\). The arcs between them are three phases, distinguished by how
the amplitude is completed at high energy. On the arc from \(A\) to \(B\)
the amplitudes are asymptotically weak, with a coupling that decreases
logarithmically, as in \(-\lambda\phi^4\), and they contain an infinite
tower of virtual states rather than ordinary resonances. On the arc from
\(A\) to \(C\) a strongly coupled sector of higher-spin states appears, on
Regge-like trajectories, and its characteristic mass grows, in an
approximately self-similar way, as the free theory is approached. On the
arc from \(B\) to \(C\) the higher-spin states stay at roughly fixed mass
while their couplings to the light scalar become small, a pattern
reminiscent of the decoupling of mesons at a large number of
colours \(N_c\). The cusp \(C\)
will return at the end of the lectures: it coincides with the amplitude
that maximizes the integrated total cross-section \cite{Correia:2025uvc},
the \emph{Froissart amplitude} of Section~\ref{sec:cross-section-bootstrap},
whose cross-section is plotted in Figure~\ref{fig:s7-froissart-sigma}.
\section{The constraints in detail}\label{sec:constraints}

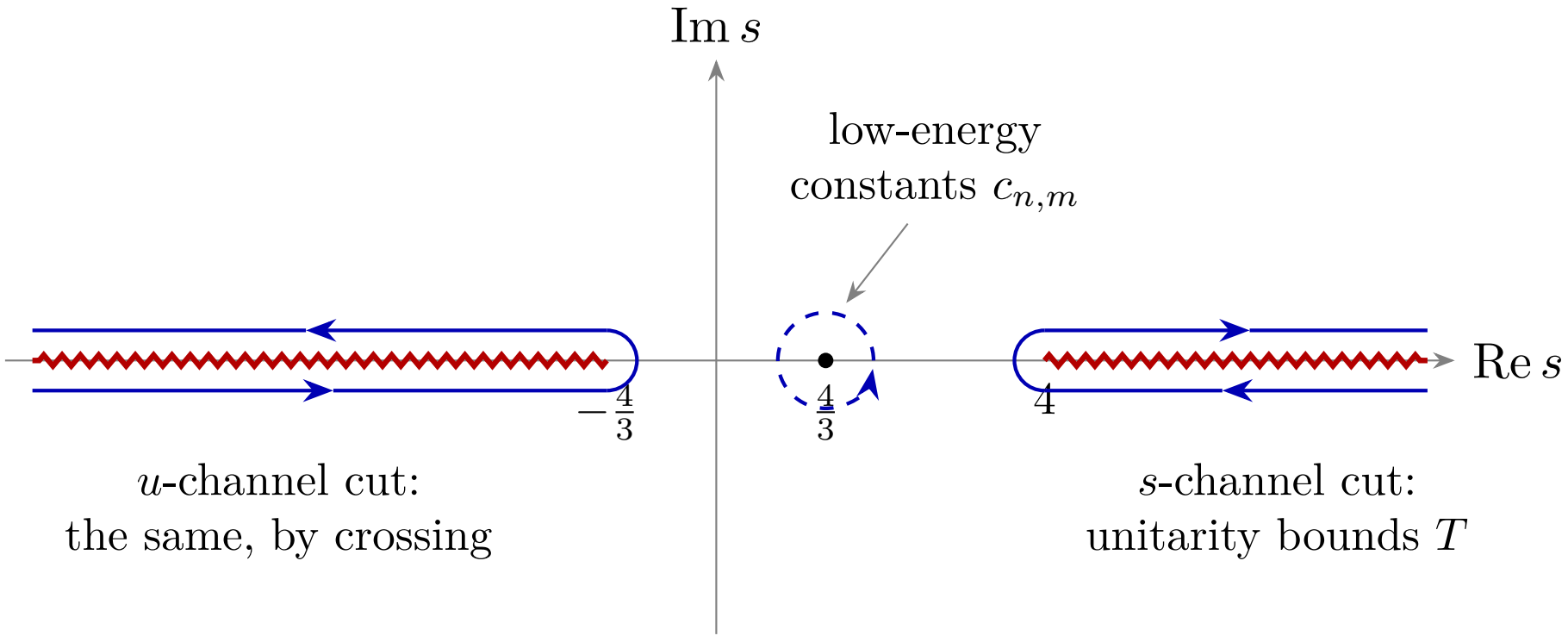
\begin{figure}[tb]
  \centering
  \begin{tikzpicture}[scale=1.05,>=Stealth]
    \draw[->,gray] (-5.2,0) -- (5.4,0) node[right,black] {\(\re s\)};
    \draw[->,gray] (0,-2.0) -- (0,2.2) node[above,black] {\(\im s\)};
    \draw[very thick,red!70!black,decorate,decoration={zigzag,amplitude=1.2pt,segment length=4pt}] (2.4,0) -- (5.2,0);
    \draw[very thick,red!70!black,decorate,decoration={zigzag,amplitude=1.2pt,segment length=4pt}] (-0.8,0) -- (-5.0,0);
    \node[below,font=\small] at (2.4,-0.05) {\(4\)};
    \node[below,font=\small] at (-0.8,-0.05) {\(-\tfrac43\)};
    \fill (0.8,0) circle (1.6pt);
    \node[below,font=\small] at (0.8,-0.05) {\(\tfrac43\)};
    \draw[thick,blue!70!black,dashed,->] (1.15,0) arc (0:350:0.35);
    \draw[thick,blue!70!black,->] (2.4,0.22) -- (3.9,0.22);
    \draw[thick,blue!70!black] (3.9,0.22) -- (5.2,0.22);
    \draw[thick,blue!70!black,->] (5.2,-0.22) -- (3.7,-0.22);
    \draw[thick,blue!70!black] (3.7,-0.22) -- (2.4,-0.22);
    \draw[thick,blue!70!black] (2.4,-0.22) arc (270:90:0.22);
    \draw[thick,blue!70!black,->] (-5.0,-0.22) -- (-2.8,-0.22);
    \draw[thick,blue!70!black] (-2.8,-0.22) -- (-0.8,-0.22);
    \draw[thick,blue!70!black] (-0.8,-0.22) arc (-90:90:0.22);
    \draw[thick,blue!70!black,->] (-0.8,0.22) -- (-3.0,0.22);
    \draw[thick,blue!70!black] (-3.0,0.22) -- (-5.0,0.22);
    \node[align=center,font=\small] at (1.6,1.45) {low-energy\\constants \(c_{n,m}\)};
    \draw[->,gray] (1.4,1.0) -- (0.95,0.42);
    \node[align=center,font=\small] at (4.1,-1.1) {\(s\)-channel cut:\\unitarity bounds \(T\)};
    \node[align=center,font=\small] at (-3.2,-1.1) {\(u\)-channel cut:\\the same, by crossing};
  \end{tikzpicture}
  \caption{Why the low-energy constants are bounded: the complex \(s\)-plane at
  fixed \(t=\tfrac43\). The constants are derivatives of \(T\) at the symmetric point,
  a small contour around it (dashed). Analyticity lets us open the contour
  until it wraps the two cuts (solid), where unitarity bounds the amplitude. The
  arcs at infinity are controlled by the growth at high energy
  (Section~\ref{sec:regge-boundedness}).}
  \label{fig:dispersion-mechanism}
\end{figure}

We now turn causality, crossing and unitarity into conditions on the function
\(T(s,t)\) that a computer can impose, and see what they imply for the
low-energy data. The thread is the one of Figure~\ref{fig:dispersion-mechanism}:
unitarity bounds each partial wave above threshold, analyticity and the bounded
growth at high energy let us move the contour from the symmetric point to the
cuts, and dispersion relations turn this into bounds on the low-energy constants.

\subsection{Partial waves and disk unitarity}\label{sec:disk}

Unitarity is a statement about probabilities, and probabilities are
simplest to count at fixed angular momentum. In the centre-of-mass frame
the total momentum of two particles is \((\sqrt s,\vec 0\,)\), as for a single particle of mass
\(\sqrt s\) at rest. The little group of Section~\ref{sec:definition} then labels the two-particle
states by an angular momentum \(\ell\), which we also call spin. Since angular momentum is
conserved, scattering never mixes states of different \(\ell\). The
unitarity relation \eqref{eq:unitarity_schematic}, which integrates over
the directions of the intermediate particles, then becomes one algebraic
condition for each \(\ell\).

In \(d=4\), with \(z=\cos\theta=1+2t/(s-4)\) the cosine of the scattering
angle, the partial waves \(f_\ell(s)\) are defined by
\begin{equation}
  T(s,t)=16\pi\sum_{\ell=0}^{\infty}(2\ell+1)\,f_\ell(s)\,P_\ell(z)\,,
  \qquad
  f_\ell(s)=\frac{1}{32\pi}\int_{-1}^{1}dz\,P_\ell(z)\,T\bigl(s,t(s,z)\bigr)\,,
\end{equation}
where \(P_\ell\) are the Legendre polynomials. For identical scalars the
amplitude is symmetric under \(z\to-z\), so only even \(\ell\)
contribute.\footnote{In \(d\) dimensions the \(P_\ell\) become Gegenbauer
polynomials; the formulas are in \cite{Correia:2020xtr}.}

Consider first energies at which two particles can only become two
particles. With the \(\mathbb Z_2\) symmetry, the next state that can be
produced has four particles, so this elastic window is \(4<s<16\). There
two particles that come in with angular momentum \(\ell\) must come out as two
particles with the same \(\ell\), and the unitarity relation becomes (Exercise~\ref{ex:unitarity_cut_spin_basis})
\begin{equation}
  2\,\im f_\ell(s)=\rho(s)\,|f_\ell(s)|^2\,,
  \qquad
  \rho(s)=\sqrt{\frac{s-4}{s}}\,,
\end{equation}
with \(\rho\) the two-particle phase space.\footnote{In \(d\) dimensions,
\(\rho_d(s)=(s-4)^{\frac{d-3}{2}}/\sqrt s\).} Above the four-particle
threshold, other final states can be produced. These
contribute a positive amount to the right-hand side, and the equality
becomes an inequality,
\(2\,\im f_\ell(s)\geq\rho(s)\,|f_\ell(s)|^2\).

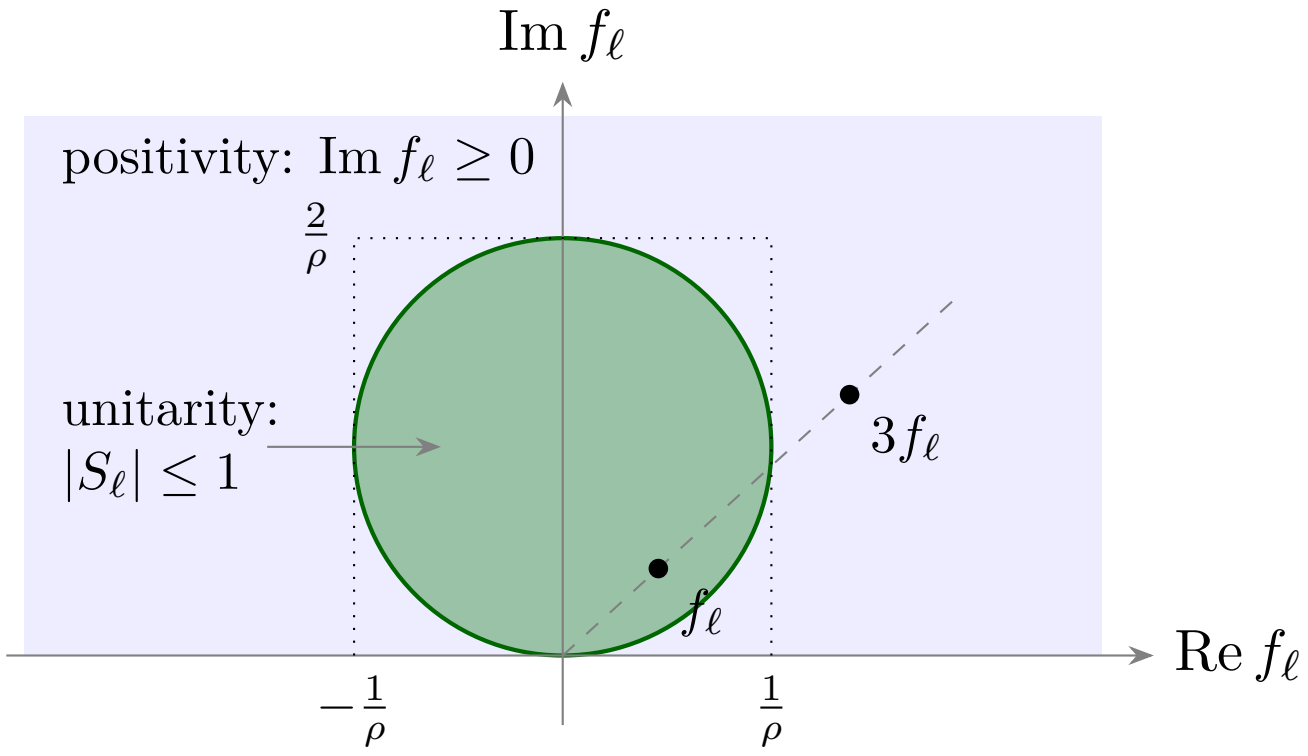
\begin{figure}[tb]
  \centering
  \begin{tikzpicture}[scale=1.15,>=Stealth]
    \fill[blue!7] (-3.1,0) rectangle (3.1,3.1);
    \fill[green!45!black,opacity=0.35] (0,1.2) circle (1.2);
    \draw[thick,green!40!black] (0,1.2) circle (1.2);
    \draw[->,gray] (-3.2,0) -- (3.4,0) node[right,black] {\(\re f_\ell\)};
    \draw[->,gray] (0,-0.4) -- (0,3.3) node[above,black] {\(\im f_\ell\)};
    \draw[dotted] (-1.2,0) -- (-1.2,2.4) -- (1.2,2.4) -- (1.2,0);
    \node[below,font=\small] at (-1.2,0) {\(-\tfrac1\rho\)};
    \node[below,font=\small] at (1.2,0) {\(\tfrac1\rho\)};
    \node[left,font=\small] at (-1.2,2.4) {\(\tfrac2\rho\)};
    \draw[dashed,gray] (0,0) -- (2.3,2.09);
    \fill (0.55,0.5) circle (1.6pt) node[below right,font=\small] {\(f_\ell\)};
    \fill (1.65,1.5) circle (1.6pt) node[below right,font=\small] {\(3f_\ell\)};
    \node[font=\small,align=left,anchor=west] at (-3.0,2.85) {positivity: \(\im f_\ell\geq0\)};
    \node[font=\small,align=left,anchor=west] at (-3.0,1.2) {unitarity:\\\(|S_\ell|\leq1\)};
    \draw[->,gray] (-1.7,1.2) -- (-0.7,1.2);
  \end{tikzpicture}
  \caption{Unitarity of one partial wave at fixed energy \(s>4\). Positivity allows
  the whole upper half-plane (light shading), unitarity only the disk (green),
  whose boundary is elastic scattering. Rescaling \(f_\ell\) keeps it in the
  half-plane, but takes it out of the disk.}
  \label{fig:unitarity-disk}
\end{figure}

The inequality has a simple geometry. Define the partial-wave S-matrix
\(S_\ell(s)=1+i\rho(s)f_\ell(s)\), the amplitude for a wave of spin
\(\ell\) to come out still as two particles. Then unitarity is the
\emph{disk condition}
\begin{equation}
  |S_\ell(s)|\leq1\,,\qquad s>4\,,
  \label{eq:disk}
\end{equation}
saturated, \(|S_\ell|=1\), in the elastic window. Writing
\(S_\ell=\eta_\ell\,e^{2i\delta_\ell}\), the phase shift \(\delta_\ell\)
measures how much the wave is delayed or advanced, and the elasticity
\(0\leq\eta_\ell\leq1\) how much of it survives: \(\eta_\ell^2\) is the probability that
the two particles come out as two particles. In the plane of
\(f_\ell\) the condition is a disk of radius \(1/\rho\) centred at
\(i/\rho\), shown in Figure~\ref{fig:unitarity-disk}. Every partial wave is
therefore bounded in size, \(|\re f_\ell|\leq1/\rho\) and
\(0\leq\im f_\ell\leq2/\rho\), at every energy. This is the bound of
Figure~\ref{fig:dispersion-mechanism}. It is also more than positivity:
\(\im f_\ell\geq0\) allows the whole upper half-plane, while the disk is
compact, and this difference will decide whether \(c_{0,0}\) is bounded
(Section~\ref{sec:positivity-not-enough}).

\begin{exercise}{Unitarity cut in the spin basis}{unitarity_cut_spin_basis}
In this exercise you derive the elastic partial-wave unitarity condition used
throughout these lectures. Work in \(d=4\) with identical scalars of mass
\(m=1\).
\begin{enumerate}[leftmargin=2em]
\item For \(4<s<16\) only two-particle states contribute to the unitarity relation
\eqref{eq:unitarity_schematic}. Evaluate their phase-space integral in the
centre-of-mass frame and, with the symmetry factor \(\tfrac{1}{2!}\) for identical
particles, show that
\begin{equation}
  2\,\text{Disc}\,T(p_1p_2\to p_3p_4)
  =
  \frac{\rho(s)}{64\pi^2}
  \int \dd\Omega_{\hat k}\,
  T^*(p_3p_4\to k_1k_2)\,
  T(p_1p_2\to k_1k_2),
\end{equation}
where \(\rho(s)=\sqrt{\frac{s-4}{s}}\) and \(\hat k\) is the direction of the
intermediate pair.
\item Insert the partial-wave expansion
\(T=16\pi\sum_\ell(2\ell+1)f_\ell(s)P_\ell(z)\) for both amplitudes and use the identity
\begin{equation}
  \int \dd\Omega_{\hat k}\,
  P_\ell(\hat p\cdot\hat k)\,
  P_{\ell'}(\hat k\cdot\hat p\,')
  =
  \frac{4\pi}{2\ell+1}\,
  \delta_{\ell\ell'}\,
  P_\ell(\hat p\cdot\hat p\,'),
  \label{eq:legendre_addition}
\end{equation}
which follows from the addition theorem for spherical harmonics. Matching
Legendre coefficients, conclude that
\begin{equation}
  2\,\operatorname{Im}f_\ell(s)
  =
  \rho(s)\,|f_\ell(s)|^2,
  \qquad
  4<s<16 .
\end{equation}
\item Above the inelastic threshold, each multiparticle sector contributes a
manifestly non-negative term to the right-hand side of
\eqref{eq:unitarity_schematic}. Conclude that in general
\begin{equation}
  2\,\operatorname{Im}f_\ell(s)
  \geq
  \rho(s)\,|f_\ell(s)|^2,
\end{equation}
and show that this inequality is equivalent to the disk condition
\(|S_\ell(s)|\leq1\) for \(S_\ell=1+i\rho f_\ell\), with equality in the elastic
window.
\end{enumerate}
\end{exercise}

\subsection{Causality and analyticity}\label{sec:analyticity}

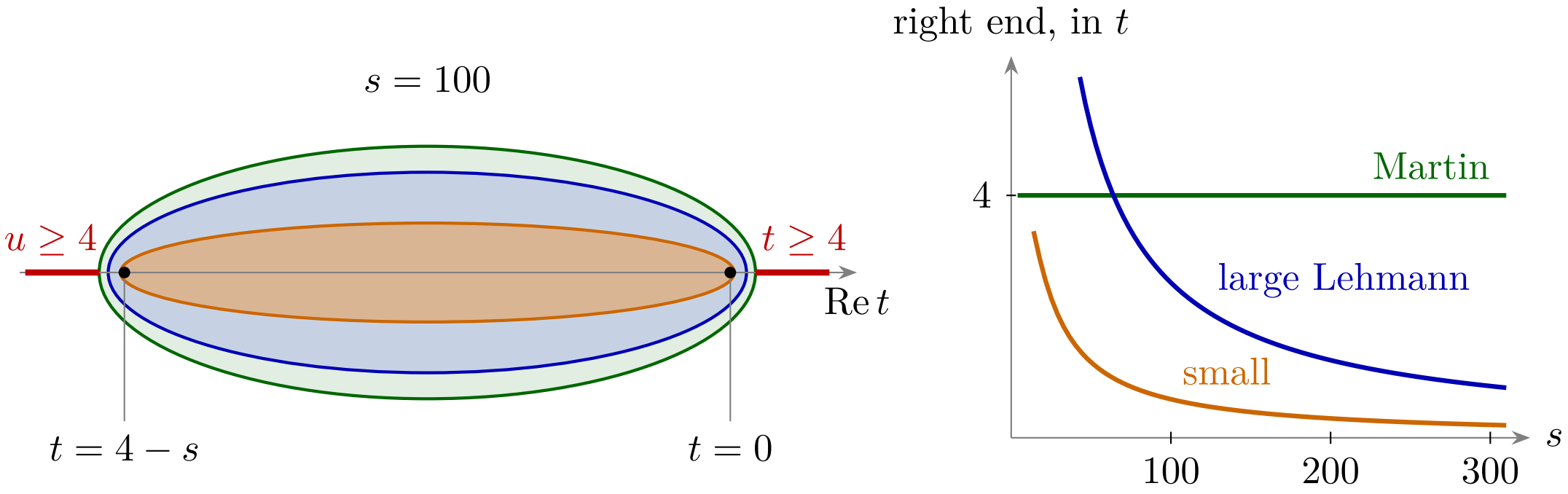
\begin{figure}[tb]
  \centering
  \begin{tikzpicture}[>=Stealth]
    \fill[green!45!black,opacity=0.12] (0,0) ellipse (2.979 and 1.146);
    \fill[blue,opacity=0.12] (0,0) ellipse (2.897 and 0.910);
    \fill[orange,opacity=0.35] (0,0) ellipse (2.786 and 0.449);
    \draw[thick,green!40!black] (0,0) ellipse (2.979 and 1.146);
    \draw[thick,blue!70!black] (0,0) ellipse (2.897 and 0.910);
    \draw[thick,orange!80!black] (0,0) ellipse (2.786 and 0.449);
    \draw[->,gray] (-3.7,0) -- (3.9,0) node[below,black,font=\small] {\(\re t\)};
    \draw[red!75!black,line width=1.6pt] (2.979,0) -- (3.65,0);
    \draw[red!75!black,line width=1.6pt] (-2.979,0) -- (-3.65,0);
    \node[above,red!75!black,font=\small] at (3.42,0.02) {\(t\geq4\)};
    \node[above,red!75!black,font=\small] at (-3.42,0.02) {\(u\geq4\)};
    \fill (2.75,0) circle (1.5pt);
    \fill (-2.75,0) circle (1.5pt);
    \draw[gray,thin] (2.75,-0.06) -- (2.75,-1.35) node[below,black,font=\small] {\(t=0\)};
    \draw[gray,thin] (-2.75,-0.06) -- (-2.75,-1.35) node[below,black,font=\small] {\(t=4-s\)};
    \node[font=\small] at (0,1.75) {\(s=100\)};
    \begin{scope}[shift={(5.3,-1.5)},x=0.0145cm,y=0.55cm]
      \draw[->,gray] (0,0) -- (325,0) node[right,black,font=\small] {\(s\)};
      \draw[->,gray] (0,0) -- (0,6.3) node[above,black,font=\small] {right end, in \(t\)};
      \draw (3,4) -- (-3,4) node[left,font=\small] {\(4\)};
      \foreach \x in {100,200,300} \draw (\x,0.1) -- (\x,-0.1) node[below,font=\small] {\(\x\)};
      \draw[very thick,green!40!black] (4,4) -- (310,4) node[above left,font=\small] {Martin};
      \draw[very thick,blue!70!black] plot[domain=43:310,samples=80] (\x,{256/\x});
      \draw[very thick,orange!80!black] plot[domain=14:310,samples=80] (\x,{128/\x/(1+sqrt(1+256/\x/(\x-4)))});
      \node[blue!70!black,font=\small,anchor=west] at (120,2.6) {large Lehmann};
      \node[orange!80!black,font=\small,anchor=west] at (98,1.1) {small};
    \end{scope}
  \end{tikzpicture}
  \caption{Left: the three ellipses in the \(t\)-plane at \(s=100\), to scale. The
  amplitude is analytic in the small Lehmann ellipse (orange), its absorptive part
  in the large one (blue) and in Martin's (green), which touches the cut (red).
  Right: how far each one reaches on the positive \(t\)-axis. The Lehmann
  ellipses shrink to \(t=0\) as the energy grows, Martin's does not.}
  \label{fig:lehmann-ellipses}
\end{figure}

In the signal model of Section~\ref{causality1}, causality gave
analyticity in a whole half-plane at once. For \(2\to2\) amplitudes the
analogous statement, that \(T\) is analytic except where on-shell
intermediate states require a singularity, is called Mandelstam (or
maximal) analyticity, and it has not been proved from the axioms of QFT,
even for identical massive scalars. What is proved, from microcausality,
the spectral condition and unitarity, is a smaller domain due to Lehmann
and Martin. It is worth knowing exactly what it is, because every
dispersion relation we write must live inside it. Figure~\ref{fig:lehmann-ellipses}
collects the ellipses that build it.

Fix a physical energy \(s>4\) and regard the amplitude as a function of
the scattering angle,
\begin{equation}
  t(s,z)=-\frac{s-4}{2}(1-z)\,,
  \qquad
  u(s,z)=-\frac{s-4}{2}(1+z)\,,
  \qquad
  z=\cos\theta\,,
\end{equation}
continued to complex \(z\). A Legendre series converges inside ellipses
with foci at \(z=\pm1\), so this is the natural shape of the domain. If
only the singularities required by unitarity were present, the first
ones would appear where a crossed channel can produce two particles,
\(t=4\) or \(u=4\), that is at \(z=\pm\bigl(1+\tfrac{8}{s-4}\bigr)\).
What Lehmann could prove is smaller. The amplitude is analytic in an
ellipse with these foci, the small Lehmann ellipse, whose right endpoint
for pion-like kinematics is
\begin{equation}
  z_{\rm small}^2=1+\frac{256}{s(s-4)}\,,
\end{equation}
inside the naive one at high energy: in the \(t\)-plane it reaches only
\(t\approx64/s\), not \(t=4\).

The absorptive part, \(\disc_sT(s,t)=\im T(s+i0,t)\) at real \(t\),
does better. Its partial-wave expansion converges in a larger ellipse,
whose right endpoint is \(z_{\rm large}=2z_{\rm small}^2-1\). The reason
is unitarity: if the partial waves decay at large spin as
\(f_\ell\sim e^{-\ell\alpha}\), then \(\im f_\ell\sim|f_\ell|^2\sim
e^{-2\ell\alpha}\) decays twice as fast, and a series that decays faster
converges further out. In the \(t\)-plane, where the foci \(z=\pm1\)
become \(t=0\) and \(t=4-s\), the right end of this large Lehmann ellipse
sits at \(t=256/s\). It tends to zero at high energy, as shown on the right of
Figure~\ref{fig:lehmann-ellipses}, so the Lehmann domain alone collapses exactly
where a dispersion relation needs it.

\begin{figure}[tb]
  \centering
  \raisebox{-0.5\height}{\includegraphics[width=0.45\linewidth,trim=0 0 892 0,clip]{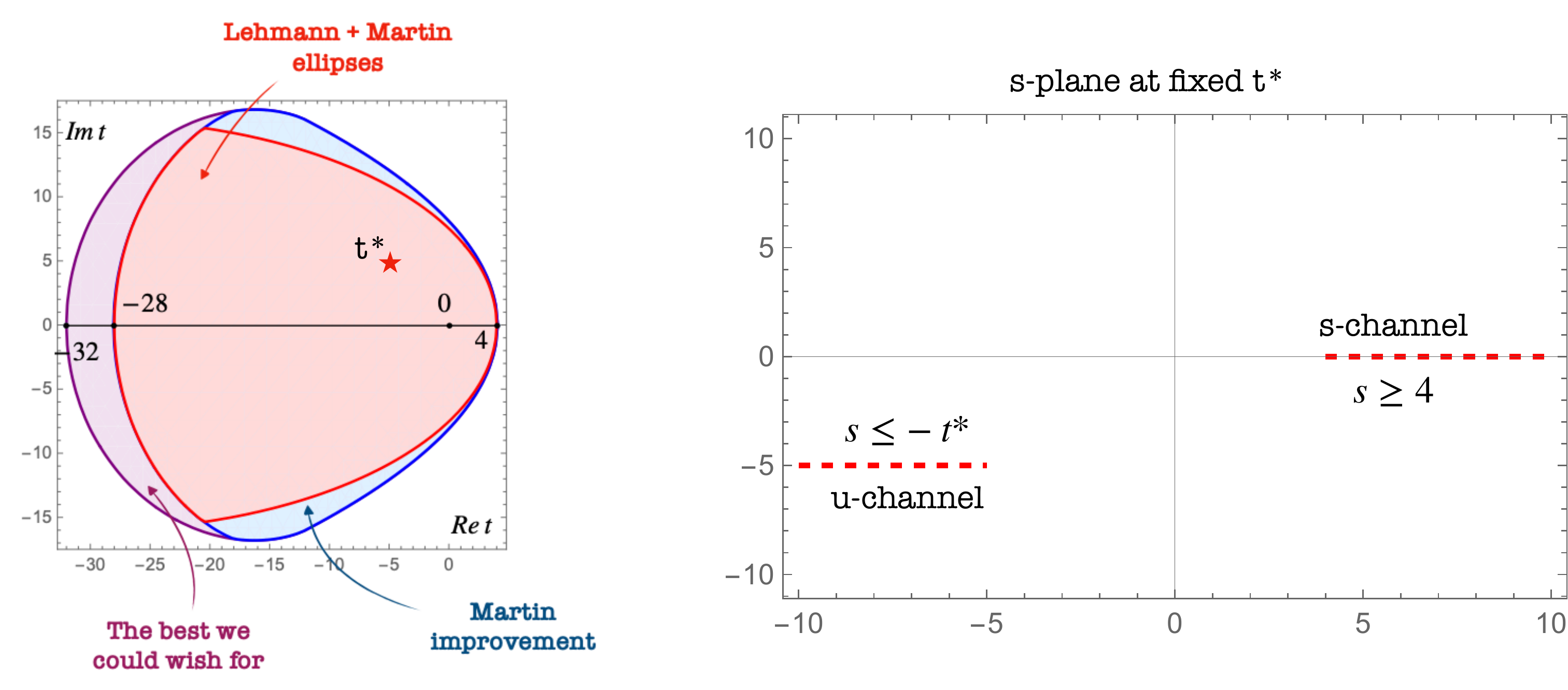}}
  \hfill
  \raisebox{-0.5\height}{\begin{tikzpicture}[>=Stealth,scale=0.33]
    \draw[->,gray] (-9,0) -- (11.2,0) node[below,black,font=\small] {\(\re s\)};
    \draw[->,gray] (0,-7.5) -- (0,4.5) node[above,black,font=\small] {\(\im s\)};
    \draw[red!75!black,line width=1.6pt] (4,0) -- (10.4,0);
    \draw[red!75!black,line width=1.6pt] (5,-5) -- (-9,-5);
    \fill[red!75!black] (4,0) circle (5pt) node[below,black,font=\small] {\(4\)};
    \fill[red!75!black] (5,-5) circle (5pt) node[right,black,font=\small] {\(-t^*\)};
    \node[above,font=\small] at (7.3,0.1) {\(s\)-channel cut};
    \node[above,font=\small] at (-4.7,-4.9) {\(u\)-channel cut};
  \end{tikzpicture}}
  \caption{The rigorous analyticity domain. Left: the \(t\)-plane. The Lehmann and
  Martin ellipses, intersected over all energies, give the red region; Martin later
  extended it to the blue one \cite{Martin:1969}, and the purple one is the most that
  these arguments could give. Right: the \(s\)-plane at the point \(t^*\) marked by
  the star. The amplitude is analytic away from the two cuts, \(s\geq4\) and
  \(u\geq4\), which is what a dispersion relation needs.}
  \label{fig:domain_analyticity}
\end{figure}
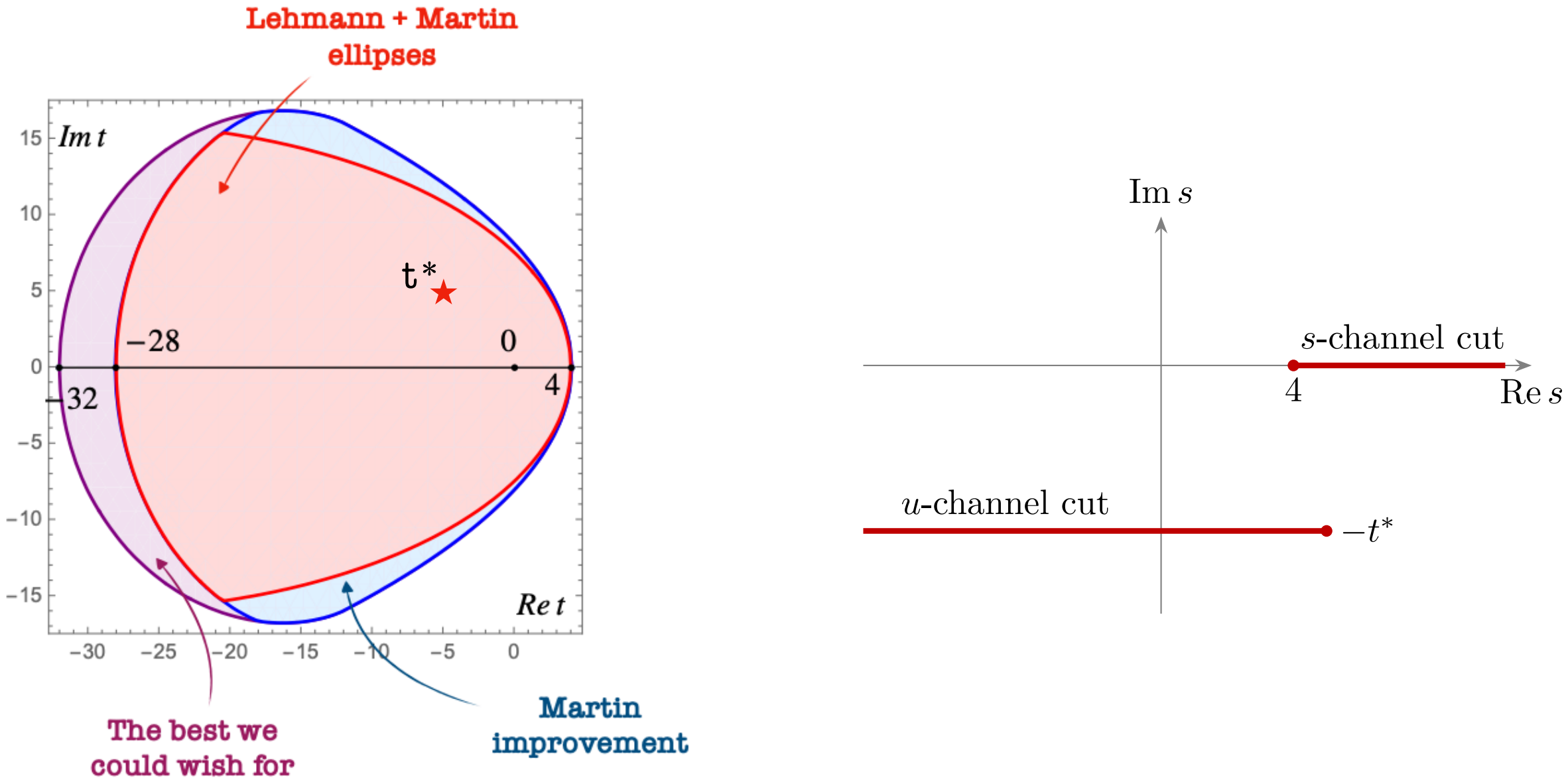

Martin's theorem removes this problem \cite{Martin:1966}. Using
unitarity once more, he proved that the absorptive part is analytic in a
\(t\)-ellipse with the same foci but with the right endpoint fixed at the
threshold, \(t=4\), at every energy. Combining the Lehmann and Martin
ellipses at each \(s\) and intersecting over all \(s\geq4\) gives a
domain in the complex \(t\)-plane, the Martin domain, often called the
``potato''.\footnote{Six decades of axiomatic quantum field theory, and the
crowning rigorous achievement is a potato. Rigour does not guarantee
glamour.} On the real axis it contains \(-28\leq t<4\). For \(t\) inside
it, \(T(s,t)\) is analytic in the complex \(s\)-plane away from the
\(s\)- and \(u\)-channel cuts, so it obeys fixed-\(t\) dispersion
relations. Figure~\ref{fig:domain_analyticity} shows this domain.

The status of analyticity is therefore the following. Proven: the
Lehmann ellipses, Martin's \(t\)-domain, and the fixed-\(t\) dispersion
relations and rigorous bounds that follow from them. Assumed: maximal
analyticity, which is natural and passes many perturbative tests but is
not a theorem. For a modern review see
\cite{EliasMiro:2025csdr}, and for the relation with Landau singularities
\cite{Correia:2020xtr,Correia:2021etg}.

\subsection{Regge boundedness}
\label{sec:regge-boundedness}

A dispersion relation also needs the contour at infinity under control:
how fast can the amplitude grow at high energy and fixed momentum
transfer? In the signal model, causality came with polynomial
boundedness. In a gapped theory, causality together with unitarity gives
the Regge bound
\begin{equation}
  \lim_{|s|\to\infty}\frac{T(s,t)}{|s|^2}=0\,,
  \qquad t<4\,.
\end{equation}
The amplitude grows more slowly than \(s^2\), so an integrand that falls
like \(T/s'^3\) is integrable, and a dispersion relation with two
subtractions converges. This is the statement that makes the large arcs of
Figure~\ref{fig:dispersion-mechanism} drop out. A stronger consequence of
the same physics is the Froissart--Martin bound
\cite{Froissart:1961ux,Martin:1962rt} on the total cross-section,
\(\sigma_{\rm tot}(s)\lesssim\log^2s\) as \(s\to\infty\), up to
theory-dependent constants. We derive it in
Section~\ref{sec:froissart-derivation}, from unitarity in the
impact-parameter representation and the dispersive representation of the
low-energy data.

Without a mass gap the standard proof does not apply, but in the
important examples one still expects growth slower than \(s^2\). In gravity
this holds if scattering at large impact parameter is controlled by
semiclassical gravity \cite{Haring:2022sdp}. In QCD with massless pions the
strong interaction is still effectively short-ranged at high energy, where the
Pomeron grows much more slowly than \(s^2\).

\subsection{Low-energy coefficients from dispersion relations}\label{sec:dispersion-coefficients}

We can now make Figure~\ref{fig:dispersion-mechanism} quantitative.
Recall the expansion around the symmetric point,
\begin{equation}
  \frac{T(s,t,u)}{32\pi}
  =c_{0,0}+\sum_{(n,m)\neq(0,0)}c_{n,m}\,\sigma^n\tau^m\,,
  \qquad
  \sigma=\bar s^2+\bar t^2+\bar u^2\,,
  \qquad
  \tau=\bar s\bar t\bar u\,.
\end{equation}
A dispersion relation writes each low-energy coefficient as an integral
of the absorptive part \(\im T(s,t)\) over the cuts, a \emph{moment} of it.
Positivity of \(\im T\), which follows from unitarity, then turns into a sign
for the coefficient \cite{Adams:2006sv,Arkani-Hamed:2020blm}.

Not every coefficient is a moment, and \(c_{0,0}\) is the exception. It is
the value of the amplitude at the symmetric point,
\(32\pi c_{0,0}=T(\tfrac43,\tfrac43)\). Writing it with Cauchy's theorem,
\begin{equation}
  32\pi c_{0,0}=\frac{1}{2\pi i}\oint\frac{T(s',\tfrac43)}{s'-\tfrac43}\,ds'\,,
\end{equation}
and opening the contour as in Figure~\ref{fig:dispersion-mechanism}, the
kernel decays only like \(1/s'\) while the amplitude may grow almost like
\(s'^2\). The arcs at infinity do not vanish, and \(c_{0,0}\) is not
determined by the cuts. It is a \emph{subtraction constant}: an input to
the dispersion relation rather than an output. The same is true of the
amplitude itself, which can only be written dispersively once subtraction
constants are introduced.

The first coefficient that is a moment is \(c_{1,0}\). At \(t=\tfrac43\)
the amplitude is symmetric under \(s\leftrightarrow u\) about
\(s=\tfrac43\), and two derivatives in \(s\) give a kernel that falls like
\(1/s'^3\), fast enough for the Regge bound:
\begin{equation}
  32\pi c_{1,0}
  =\frac{1}{\pi}\int_4^\infty\frac{\dd s'}{\bigl(s'-\tfrac43\bigr)^3}\,
  \im T\bigl(s',\tfrac43\bigr)\,.
\end{equation}
This formula does not rest on the assumption of maximal analyticity: the
point \(t=\tfrac43\) lies inside the Martin domain, the red potato of
Figure~\ref{fig:domain_analyticity}, where the fixed-\(t\)
dispersion relation is proven. For
\(0\leq t<4\) the absorptive part is a sum of positive terms: each
\(\im f_\ell\geq0\) by unitarity, and \(P_\ell(z)>0\) for \(z>1\), which is
where \(t>0\) puts us. Hence \(\im T(s',\tfrac43)\geq0\) for \(s'\geq4\), and
\begin{equation}
  c_{1,0}\geq0\,.
\end{equation}
This is the simplest positivity bound.

Higher coefficients follow from more derivatives. Some are positive
moments of the absorptive part, like \(c_{1,0}\); others involve
derivatives in \(t\) or subtraction constants and have no definite sign.
The exercise below works this out at fixed \(t\).

\begin{exercise}{Fixed-\(t\) positivity}{fixed_t_positivity}
Fix \(0<t_0<4\), let \(s_\star=2-\frac{t_0}{2}\) and \(x=s-s_\star\), and assume
that there are no subthreshold poles.
\begin{enumerate}[leftmargin=2em]
\item Show that \(s\leftrightarrow u\) crossing makes \(T(s_\star+x,t_0)\) even
in \(x\), and derive from a fixed-\(t\) dispersion relation
\begin{equation}
T(s_\star+x,t_0)
=
T(s_\star,t_0)
+
\frac{2x^2}{\pi}
\int_4^\infty
\frac{\dd s'\,\im T(s',t_0)}
{(s'-s_\star)\bigl[(s'-s_\star)^2-x^2\bigr]}\,.
\label{eq:fixed_t_even_dispersion}
\end{equation}
\item Expand \(T(s_\star+x,t_0)=a_0(t_0)+\sum_{n\geq1}a_n(t_0)x^{2n}\) and show
that
\begin{equation}
a_n(t_0)
=
\frac{2}{\pi}
\int_4^\infty
\frac{\dd s'\,\im T(s',t_0)}
{(s'-s_\star)^{2n+1}}\,,
\qquad
n\geq1\,.
\label{eq:fixed_t_moments}
\end{equation}
Why is there no analogous formula for \(a_0(t_0)\)?
\item Use the partial-wave expansion, \(\im f_\ell\geq0\) and \(P_\ell(z)>0\) for
\(z>1\) to show that \(\im T(s',t_0)\geq0\) for \(s'\geq4\). Conclude that
\(a_n(t_0)\geq0\) for \(n\geq1\), and that \(T(s,t_0)\) is convex in \(s\)
between the two cuts, with its minimum at \(s_\star\).
\end{enumerate}
\end{exercise}

The moments \(a_n(t_0)\) of a positive measure also obey infinitely many
nonlinear inequalities, of which the simplest is
\(a_1(t_0)\,a_3(t_0)\geq a_2(t_0)^2\). They use all of the positivity of the
absorptive part, but nothing more: they know that \(\im f_\ell\geq0\), not that
\(f_\ell\) lies in the disk.

\paragraph{Why positivity is not enough.}\label{sec:positivity-not-enough}
Every constraint of the previous paragraphs is invariant under rescaling.
If an amplitude \(T\) has \(\im f_\ell\geq0\) for all \(\ell\) and \(s\),
so does \(\lambda T\) for any \(\lambda>0\): positivity defines a cone.
It can fix signs, ratios and the positivity of moment matrices, but it
cannot bound the overall strength of the interaction. Full partial-wave
unitarity can, because it is not homogeneous:
\(2\,\im f_\ell\geq\rho\,|f_\ell|^2\) is linear in \(f_\ell\) on the left
and quadratic on the right, so it fails for \(\lambda f_\ell\) once
\(\lambda\) is large enough. Geometrically, positivity places \(f_\ell\)
in the upper half-plane, and unitarity in a disk of finite size,
as in Figure~\ref{fig:unitarity-disk}. This scale is what turns positivity
bounds into a compact island.

\subsection{Fixed-$t$ dispersion relations}\label{sec:fixed-t-dispersion}

The dispersion relation for the whole amplitude has a single subtraction constant,
the value at the symmetric point \cite{Roy:1971tc},
\begin{equation}
  T(s,t)=32\pi c_{0,0}
  +\frac1\pi\int_4^\infty\dd s'\,\Bigl[\im T(s',t)\,K(s';s,t)
  +\im T(s',\tfrac43)\,K(s';t,\tfrac43)\Bigr]\,,
  \label{eq:crossing-dispersion}
\end{equation}
with the kernel
\begin{equation}
  K(s';s,t)=\frac{1}{s'-s}+\frac{1}{s'-u}-\frac{1}{s'-\frac43}-\frac{1}{s'-\frac83+t}\,.
\end{equation}
It is proven for \(t\) in the Martin domain, when there are no bound states; the
derivation is in Appendix~A of
\cite{Guerrieri:2021tak}.

\paragraph{Crossing is not automatic: null constraints.}\label{sec:null-constraints}
The dispersion relation is symmetric under \(s\leftrightarrow u\), but not under
\(t\leftrightarrow u\). We must impose
\(T(s,t)=T(s,u)\) as an extra condition, the \emph{crossing equation}. The
subtraction constant cancels in the difference, and what remains involves only the
absorptive part \cite{Roy:1971tc,EliasMiro:2022xaa},
\begin{equation}
  \int_4^\infty\dd s'\sum_{\ell\ {\rm even}}(2\ell+1)\,\im f_\ell(s')\,F_\ell(s';s,t)=0\,,
  \label{eq:crossing-equation}
\end{equation}
with
\begin{equation}
\begin{aligned}
  F_\ell(s';s,t)={}&P_\ell\bigl(1+\tfrac{2t}{s'-4}\bigr)K(s';s,t)
  -P_\ell\bigl(1+\tfrac{2u}{s'-4}\bigr)K(s';s,u)\\
  &+P_\ell\bigl(1+\tfrac{8}{3(s'-4)}\bigr)\bigl[K(s';t,\tfrac43)-K(s';u,\tfrac43)\bigr]\,.
\end{aligned}
\end{equation}
Spin zero drops out, \(F_0=0\). The equation holds for every \(s\) and \(t\) in the
Mandelstam triangle, and we expand it around the symmetric point. Up to third order it
is trivially satisfied. At fourth order it gives exactly one condition,
\begin{equation}
  F_\ell=\bar s\bar t\bar u\,(\bar u-\bar t)\,N_\ell(s')+\dots
  \quad\Longrightarrow\quad
  \int_4^\infty \dd s'\sum_{\ell\ {\rm even}}(2\ell+1)\,
  \im f_\ell(s')\,N_\ell(s')=0\,,
  \label{eq:null-constraint}
\end{equation}
with \(N_\ell\) computed in Exercise~\ref{ex:null_constraint}. Such sum rules are
called \emph{null constraints}:\footnote{They were introduced by Caron-Huot and Van
Duong \cite{Caron-Huot:2020cmc}, see also \cite{Tolley:2020gtv}, and are the
backbone of the positivity bootstrap of effective field theories.} the low-energy coefficients drop out, and what
remains is a condition on the spectrum above threshold. Higher orders give more of
them.

The kernel has \(N_2<0\), while every \(N_\ell\) with
\(\ell\geq4\) is positive. Since \(\im f_\ell\geq0\),
\eqref{eq:null-constraint} is a balance: absorption in the D-wave must be
compensated by absorption at spin four or higher. An amplitude whose heavy
spectrum is a single spin-two resonance violates crossing, and this is the
first sign of the towers of higher-spin states that appear along the boundary
of the island. The ansatz of Section~\ref{sec:primal} is crossing symmetric by
construction, and there the null constraints need not be imposed.

\begin{exercise}{The first null constraint \((\star)\)}{null_constraint}
There is a shortcut to the first null constraint, with the moments
\eqref{eq:fixed_t_moments}.
\begin{enumerate}[leftmargin=2em]
\item Expand the amplitude around the symmetric point, and show that \(c_{2,0}\)
appears twice,
\begin{equation}
  32\pi c_{2,0}
  =\frac14\,a_2\bigl(\tfrac43\bigr)
  =\frac1{12}\,\partial_t^2a_1(t)\Bigr|_{t=\frac43}\,,
\end{equation}
once as a moment and once as the curvature in \(t\) of a lower moment.
\item Require that the two agree, and derive \eqref{eq:null-constraint} with
\begin{equation}
  N_\ell(s')
  =
  \partial_t^2\!\left[\frac{P_\ell\bigl(1+\frac{2t}{s'-4}\bigr)}
  {\bigl(s'-2+\frac t2\bigr)^3}\right]_{t=\frac43}
  -\frac{3\,P_\ell\bigl(1+\frac{8}{3(s'-4)}\bigr)}{\bigl(s'-\frac43\bigr)^5}\,.
\end{equation}
\item Show that \(N_0=0\), and compute \(N_2\). \emph{Hint:} write
\(y=s'-2+t/2\), so that \(\partial_t y=\tfrac12\).
\end{enumerate}
\end{exercise}

\subsection{Roy equations}\label{sec:roy}

Projecting the fixed-\(t\) dispersion relation onto partial waves, by
integrating over the angle at fixed \(s\), gives the Roy equations: an
infinite set of equations that carry the crossing symmetry of the
amplitude into the partial waves \cite{Roy:1971tc}. Schematically,
\begin{equation}
  \re f_\ell(s)=2c_{0,0}\,\delta_{\ell0}
  +\int_4^\infty ds'\sum_{\ell'=0}^\infty k_{\ell\ell'}(s,s')\,\im f_{\ell'}(s')\,,
\end{equation}
where the integral is a principal value. The kernels are explicit
functions \cite{Ananthanarayan:2000ht}; their singular part is diagonal,
\(k_{\ell\ell'}(s,s')=\delta_{\ell\ell'}/[\pi(s'-s)]+\ldots\), the
Cauchy kernel of an ordinary dispersion relation, and the rest is
regular and couples the waves. The subtraction constant does not
depend on the angle, so it enters only the S-wave: a constant
\(T=32\pi c_{0,0}\) has \(f_0=2c_{0,0}\) and no higher partial waves.
The equations hold only where the partial-wave series of
\(\im T(s',t)\) converges for every \(t\) the projection needs, that is
inside the large Lehmann ellipse. This gives the rigorous range
\(-4<s<60\) \cite{Ananthanarayan:2000ht}, that is
\(\sqrt s\lesssim1.1\)~GeV for pions.

The Roy equations show directly why positivity cannot bound \(c_{0,0}\).
Solve the S-wave equation for it: \(c_{0,0}\) is fixed by \(\re f_0\) and
by an integral of the \(\im f_{\ell'}\). Positivity constrains only the
imaginary parts, and says nothing about \(\re f_0\), so it leaves
\(c_{0,0}\) free. The disk bounds the real part as well,
\(|\re f_0|\leq1/\rho\), together with the imaginary parts. This is the
information that bounds \(c_{0,0}\), and that the numerical bootstrap of
Section~\ref{sec:primal} exploits.

\begin{exercise}{One loop from unitarity \((\star)\)}{one-loop}
In the theory \(\mathcal L_{\rm int}=-\lambda\phi^4/4!\) the tree-level amplitude
is the constant \(T=-\lambda\). Derive the next order without computing a Feynman
diagram: unitarity gives the imaginary part, and the dispersion relation the real
part.
\begin{enumerate}[leftmargin=2em]
\item Find the partial waves at tree level, and use
\(2\,\im f_\ell=\rho\,|f_\ell|^2\) to show that at order \(\lambda^2\)
\begin{equation}
  \im T(s,t)=\frac{\lambda^2}{32\pi}\,\rho(s)\,,
\end{equation}
independently of \(t\). Why does this hold for all \(s>4\), although four particles
can be produced for \(s>16\)?
\item Insert this in \eqref{eq:crossing-dispersion}, and define \(\lambda\) by
\(T(\tfrac43,\tfrac43)=32\pi c_{0,0}=-\lambda\). Show that the two kernels
add up to a crossing-symmetric sum, so that
\begin{equation}
  T=-\lambda+\frac{\lambda^2}{16\pi^2}\bigl[f(s)+f(t)+f(u)\bigr]\,,
  \qquad
  f(s)=\frac12\int_4^\infty\dd s'\,\rho(s')
  \left[\frac1{s'-s}-\frac1{s'-\frac43}\right].
\end{equation}
\item Do the integral for \(0<s<4\), and find
\begin{equation}
  f(s)=\sqrt2\arctan\frac{1}{\sqrt2}
  -\sqrt{\frac{4-s}{s}}\,\arctan\sqrt{\frac{s}{4-s}}\,.
\end{equation}
\emph{Hint:} use \(\rho\) as integration variable, \(s'=4/(1-\rho^2)\).
\item Expand around the symmetric point and recover the one-loop term of
\(32\pi c_{1,0}\) and the parabola \(c_{1,0}\approx0.011\,c_{0,0}^2\) of
Section~\ref{sec:island}.
\item Show that at high energy and fixed angle
\(T\simeq-\lambda-\frac{3\lambda^2}{32\pi^2}\log s\). For which sign of \(\lambda\)
does the loop weaken the interaction? Up to which energy can you trust the
formula?
\end{enumerate}
\end{exercise}

\section{The primal bootstrap problem}\label{sec:primal}

The previous sections stated the constraints; this one turns them into a
computation. The strategy of the primal bootstrap is constructive. We write
a family of amplitudes that obeys crossing and analyticity by construction,
so that the only constraint left to impose is unitarity, and we ask which
member of the family pushes a chosen observable furthest. In this way we solve identically the
infinitely many Roy equations of Section~\ref{sec:roy}, and the price is infinitely many
inequalities, one for each energy and spin. Every amplitude
found this way satisfies all the constraints, so the primal method fills
the allowed region from inside.

Concretely, the family is a finite sum of basis functions,
\begin{equation}
  T_{\rm ans}(s,t,u)
  =
  \sum_n \alpha_n B_n(s,t,u)\,,
\end{equation}
where each \(B_n\) is crossing symmetric and has the assumed analytic
structure, and the real coefficients \(\alpha_n\) are the unknowns. The
observables we optimize, such as the low-energy constants \(c_{n,m}\), are
linear functionals of the amplitude, so on the ansatz they become linear
functions of the coefficients, \(\mathcal O[T_{\rm ans}]=\sum_n\alpha_n o_n\).
The partial waves are linear in the coefficients too. Unitarity, finally,
is the disk condition \eqref{eq:disk} for every spin and energy.

\begin{figure}[htb]
  \centering
  \begin{tikzpicture}[>=Stealth,scale=1.15]
    \fill[blue!6] (0,0) circle (1.6);
    \draw[thick,blue!60!black] (0,0) circle (1.6);
    \draw[->,gray] (-2.1,0) -- (2.3,0) node[right,black] {\(\re S_\ell\)};
    \draw[->,gray] (0,-2.0) -- (0,2.0) node[above,black] {\(\im S_\ell\)};
    \coordinate (A) at (1.05,1.0);
    \coordinate (B) at (-1.25,-0.6);
    \draw[very thick,red!70!black] (A) -- (B);
    \fill[red!70!black] (A) circle (2pt) node[above right,black,font=\small] {\(S_\ell^{A}(s_i)\)};
    \fill[red!70!black] (B) circle (2pt) node[below left,black,font=\small] {\(S_\ell^{B}(s_i)\)};
    \fill (barycentric cs:A=0.35,B=0.65) circle (1.8pt);
    \node[font=\small,align=left,anchor=west] at (2.0,-1.2) {\(\lambda S^A_\ell+(1-\lambda)S^B_\ell\)};
    \draw[->,gray] (1.95,-1.15) -- (barycentric cs:A=0.38,B=0.62);
    \node[font=\small] at (-1.35,1.55) {\(|S_\ell|\leq1\)};
  \end{tikzpicture}
  \caption{Why the primal problem is convex: at every energy \(s_i\) and spin
  \(\ell\), the mixture of two allowed amplitudes \(A\) and \(B\) stays in the
  unitarity disk.}
  \label{fig:primal-convexity}
\end{figure}
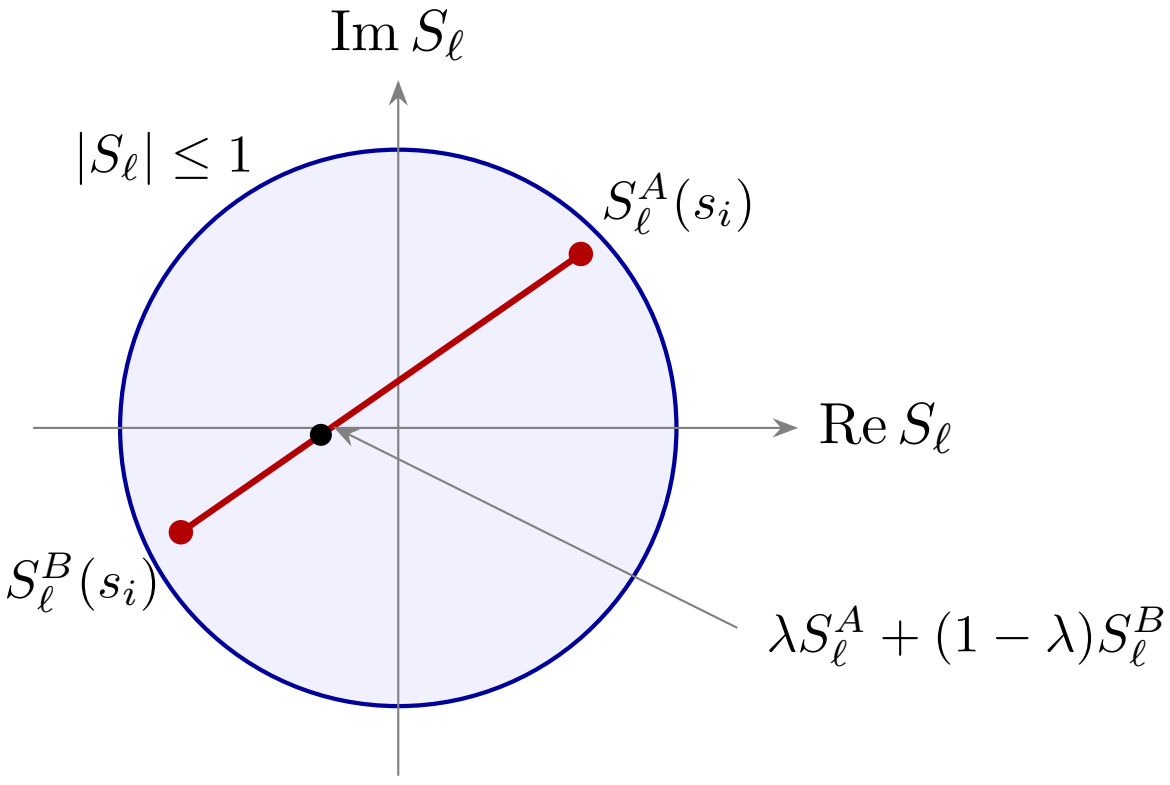

These three facts make the problem convex. Mix two amplitudes of the family that
satisfy unitarity, \(T^\lambda=\lambda T^A+(1-\lambda)T^B\) with
\(0\leq\lambda\leq1\). Crossing and analyticity are linear, so the mixture has them
too, and a segment between two points of a disk stays in the disk, as shown in
Figure~\ref{fig:primal-convexity}. The allowed coefficients form a convex set, and
we maximize a linear function over it: any optimum the solver finds is the global
one, although more than one amplitude may attain it. For the same reason the allowed
regions, such as the island of Figure~\ref{fig:island}, are convex.

One caveat. Below the first inelastic threshold, \(s=16\) for a
\(\mathbb Z_2\)-symmetric theory, unitarity is the equality \(|S_\ell|=1\),
and a circle, unlike a disk, is not convex: the mixture of two points on it
falls inside. Nothing forbids imposing the equality numerically, but it is
a quadratic equation for the coefficients \(\alpha_n\), and the search
becomes non-convex: a solver can stop at a local optimum, and we would no
longer know that the value it returns is the maximum. The primal problem
therefore imposes the disk \(|S_\ell|\leq1\) at all energies. This
relaxation is what makes it convex, and whether an optimal amplitude saturates the circle in the
elastic region is something to check on the solution
(Exercise~\ref{ex:first_primal_solution}).

\subsection{The primal ansatz}

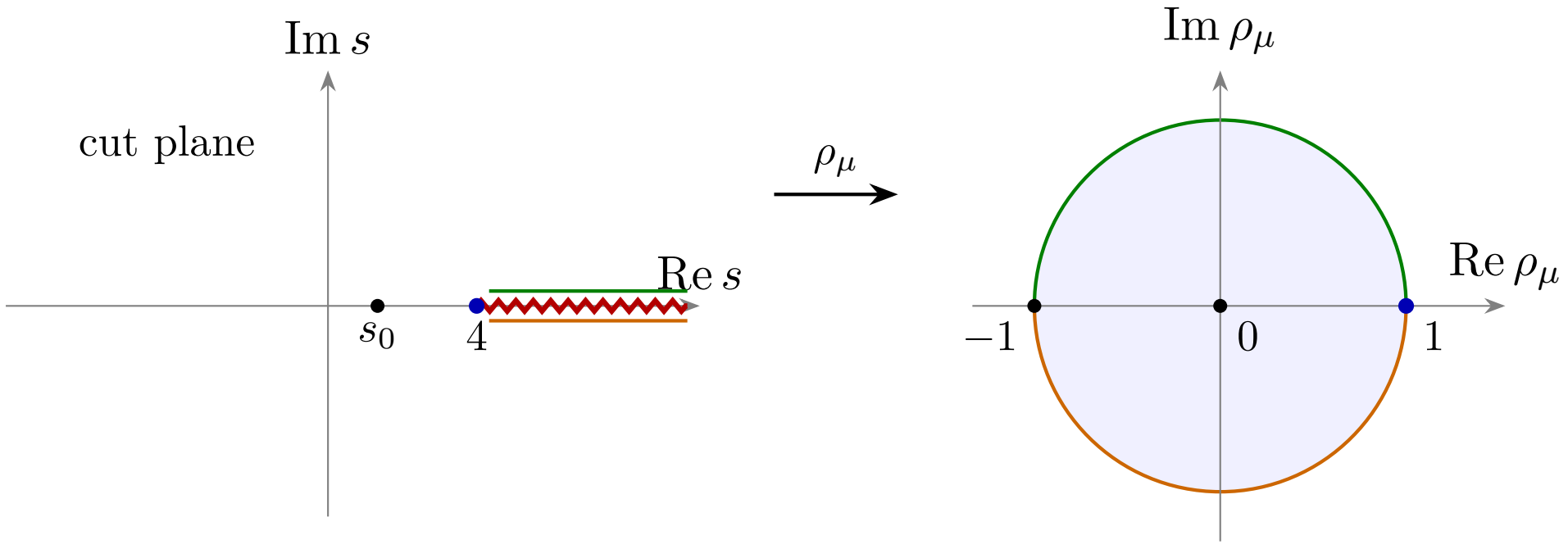
\begin{figure}[htb]
  \centering
  \begin{tikzpicture}[>=Stealth]
    \begin{scope}
      \draw[->,gray] (-2.6,0) -- (3.0,0) node[above,black] {\(\re s\)};
      \draw[->,gray] (0,-1.7) -- (0,1.9) node[above,black] {\(\im s\)};
      \draw[very thick,red!70!black,decorate,decoration={zigzag,amplitude=1.2pt,segment length=4pt}] (1.2,0) -- (2.9,0);
      \fill[blue!70!black] (1.2,0) circle (1.8pt) node[below,font=\small,black] {\(4\)};
      \fill (0.4,0) circle (1.6pt) node[below,font=\small] {\(s_0\)};
      \draw[thick,green!50!black] (1.3,0.12) -- (2.9,0.12);
      \draw[thick,orange!80!black] (1.3,-0.12) -- (2.9,-0.12);
      \node[font=\small,align=center] at (-1.3,1.3) {cut plane};
    \end{scope}
    \draw[->,thick] (3.6,0.9) -- node[above,font=\small] {\(\rho_\mu\)} (4.6,0.9);
    \begin{scope}[xshift=7.2cm]
      \fill[blue!6] (0,0) circle (1.5);
      \draw[thick,green!50!black] (1.5,0) arc (0:180:1.5);
      \draw[thick,orange!80!black] (1.5,0) arc (0:-180:1.5);
      \draw[->,gray] (-2.0,0) -- (2.3,0) node[above,black] {\(\re\rho_\mu\)};
      \draw[->,gray] (0,-1.9) -- (0,1.9) node[above,black] {\(\im\rho_\mu\)};
      \fill[blue!70!black] (1.5,0) circle (1.8pt) node[below right,font=\small,black] {\(1\)};
      \fill (-1.5,0) circle (1.6pt) node[below left,font=\small] {\(-1\)};
      \fill (0,0) circle (1.6pt) node[below right,font=\small] {\(0\)};
    \end{scope}
  \end{tikzpicture}
  \caption{The variable \(\rho_\mu(s)\) maps the cut \(s\)-plane (left) onto the unit
  disk (right). The two lips of the cut, where real scattering happens, become the
  two halves of the unit circle (green and orange), and \(s_0=8-\mu\) goes to the
  centre.}
  \label{fig:rho-map}
\end{figure}

We need functions with exactly the right singularities: a cut starting at
the two-particle threshold \(s=4\), and nothing else. A standard way to
build them is a conformal map of the cut plane. For \(\mu>4\), define
\begin{equation}
  \rho_\mu(s)
  =
  \frac{\sqrt{\mu-4}-\sqrt{4-s}}
       {\sqrt{\mu-4}+\sqrt{4-s}}\,.
\end{equation}
This maps the complex \(s\)-plane, cut along \(s\geq4\), onto the unit disk,
as shown in Figure~\ref{fig:rho-map}.\footnote{The variable \(\rho_\mu\) always
carries its subscript; \(\rho(s)\) without one is the phase space of
Section~\ref{sec:disk}.} The threshold \(s=4\) goes to \(\rho_\mu=1\); the
two lips of the cut, where physical scattering happens, go to the upper and
lower halves of the unit circle; infinity goes to \(\rho_\mu=-1\); and the point
\(s_0=8-\mu\) goes to the centre. For instance, \(\mu=20/3\) puts the centre
at the crossing-symmetric point \(s=4/3\). A function that is analytic in
the cut plane is analytic in the disk, and so has a convergent power series
in \(\rho_\mu\). Truncating it at order \(N\) gives a systematic ansatz, and
since every power is bounded by one, no term can grow at high energy.

Crossing symmetry is imposed by building products of these variables in two
channels and symmetrizing over \(s,t,u\):
\begin{align}
  T_{\rm ans}(s,t,u)
  &=
  \sum_{0\leq n+m\leq N} \alpha_{(n,m)}
  \bigl(\rho_\mu(s)^n \rho_\mu(t)^m+\rho_\mu(s)^n \rho_\mu(u)^m+\rho_\mu(t)^n \rho_\mu(u)^m\bigr)
  \nonumber\\
  &\equiv\sum_{0\leq n+m\leq N} \alpha_{(n,m)} B_{n,m}(s,t,u)\,,
\end{align}
with \(\alpha_{(n,m)}=\alpha_{(m,n)}\). Since the sum includes both
\((n,m)\) and \((m,n)\), the ansatz is fully symmetric under permutations
of \(s,t,u\). The parameter \(N\) is the size of the ansatz. A single map resolves best the energies around \(s=\mu\). When the
physics has more than one scale, for instance a resonance at higher energy, we add the same
terms with other values of \(\mu\), one for each scale
\cite{Guerrieri:2024jkn,Correia:2025uvc}. We need this for the pions of
Section~\ref{chap:pion-scattering}, with \(\mu=20/3\), \(30\), \(50\), \(86\) and \(146\), where \(30\) is the
\(\rho\) and \(86\) the \(f_2\).

Every quantity we need is now linear in the \(\alpha_{(n,m)}\). The
low-energy constants are an example. At fixed \(t=4/3\) we have
\(\bar t=0\), so \(\sigma=2\bar s^2\) and \(\tau=0\), and the expansion of
Section~\ref{sec:island} gives
\begin{equation}
  c_{0,0}=\frac{T_{\rm ans}(4/3,4/3)}{32\pi}\,,
  \qquad
  c_{1,0}=\frac{1}{128\pi}
  \left.\frac{\partial^2}{\partial s^2}T_{\rm ans}(s,4/3)\right|_{s=4/3}\,,
  \label{eq:primal_c00_c10}
\end{equation}
both linear in the coefficients. The partial waves are the other example.
In \(d=4\),
\begin{equation}
  f_\ell(s_i)
  =
  \sum_{0\leq n+m\leq N} \alpha_{(n,m)} \phi_{\ell,n,m}(s_i)\,,
  \qquad
  \phi_{\ell,n,m}(s_i)
  =
  \frac{1}{32\pi}
  \int_{-1}^{1}\dd z\,
  P_\ell(z)\,
  B_{n,m}\bigl(s_i,t(s_i,z),u(s_i,z)\bigr)\,,
\end{equation}
with \(t(s,z)=-\tfrac{s-4}{2}(1-z)\) and \(u=4-s-t\). The projections
\(\phi_{\ell,n,m}\) do not depend on the unknowns, so they are computed
once. The integral looks delicate, because \(\rho_\mu\) has square roots, but
these disappear in the angle \(\beta\) defined by
\(4-t=(s+4)\sin^2\beta\) and \(4-u=(s+4)\cos^2\beta\), and a Gauss quadrature
then gives as many digits as we need.

\subsection{Unitarity as a semidefinite constraint}

The disk condition \eqref{eq:disk} is quadratic in the unknowns, while numerical
solvers accept constraints of one standard form: a matrix that depends linearly on the
unknowns and must be positive semidefinite. The disk can be written in this form, at
each energy \(s_i\) of a grid and for each spin \(\ell\),
\begin{equation}
  \begin{pmatrix}
  1+\re S_\ell(s_i) & \im S_\ell(s_i)\\
  \im S_\ell(s_i) & 1-\re S_\ell(s_i)
  \end{pmatrix}
  \succeq0\,.
\end{equation}
The trace of this matrix is \(2\) and its determinant is
\(1-|S_\ell|^2\), so both eigenvalues are non-negative exactly inside the
disk. Since \(S_\ell(s_i)\) is linear in the \(\alpha_{(n,m)}\), unitarity becomes a set
of \(2\times2\) semidefinite constraints on the unknowns, and the primal
problem is a semidefinite program.

In practice the infinite set of constraints is truncated. We impose
unitarity for the even spins \(\ell=0,2,\ldots,L\) (only even spins appear
for identical scalars) and on a grid of energies \(s_1,\ldots,s_M\). The
result is a finite problem with three knobs: the ansatz size \(N\), the spin
cutoff \(L\) and the number of grid points \(M\). Adding spins adds constraints, so a maximum can only
go down as \(L\) grows. Enlarging the ansatz enlarges the family, so a
maximum can only go up as \(N\) grows. At fixed \(N\) and too small \(L\),
the optimal amplitude may violate unitarity in the spins that were not
imposed, so it is not yet a genuine point of the allowed region.

\begin{figure}[htb]
  \centering
  \includegraphics[width=0.92\linewidth]{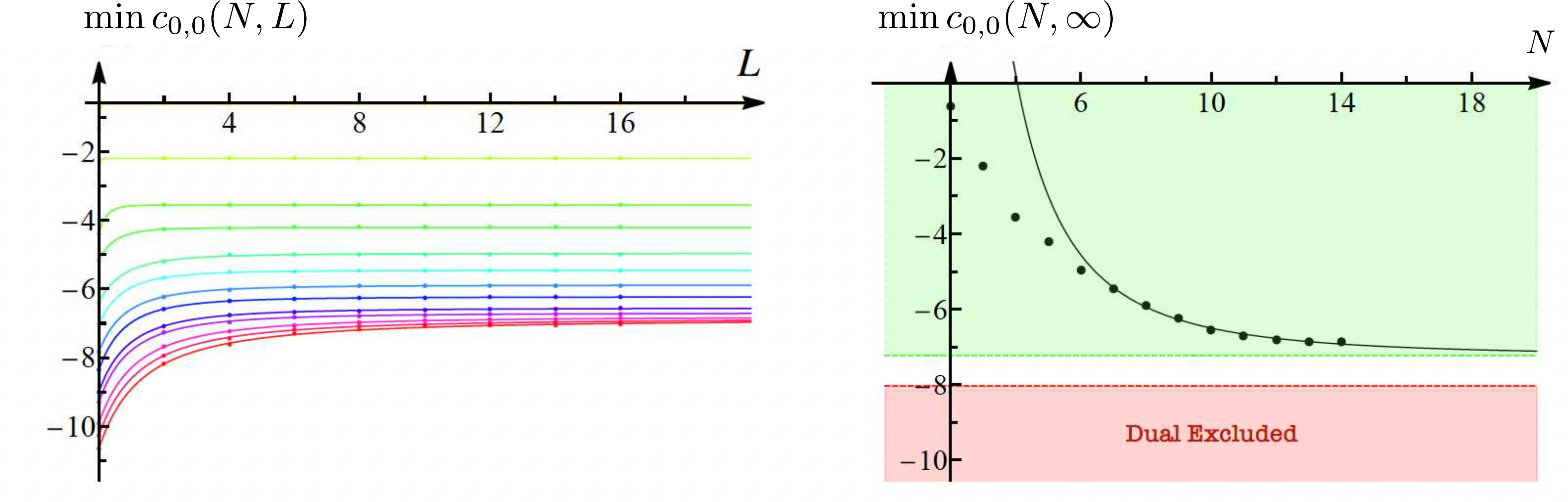}
  \caption{Convergence of the minimum of \(c_{0,0}\). Left: with the spin cutoff
  \(L\), at fixed ansatz size \(N\). Right: with \(N\), after extrapolating in \(L\);
  green is allowed by the primal bootstrap, red excluded by the dual, and the boundary
  lies in the gap.}
  \label{fig:convergence_plot}
\end{figure}

This dictates the procedure in current practice:
\begin{enumerate}[leftmargin=2em]
\item choose a fixed energy grid, with \(M\) large enough that adding points
no longer changes the optimum;
\item at fixed \(N\), optimize the objective \(\mathcal O\) for increasing \(L\) until the
optimum converges;
\item only then increase \(N\), and follow the converged optimum as a
function of \(N\).
\end{enumerate}
The grid must resolve the ansatz. On the unit circle, where the physical
energies lie, \(\rho_\mu^n\) oscillates faster as \(n\) grows, so \(M\) has
to grow with \(N\). With too few points the solver finds amplitudes that satisfy
unitarity on the grid and violate it in between, which is easily checked
on the solution.
Figure~\ref{fig:convergence_plot} shows this for the minimum of
\(c_{0,0}\). On the left, at fixed \(N\), the optimum settles as \(L\)
grows. On the right, the converged values move towards the boundary as
\(N\) grows, from the allowed side, while the dual bootstrap excludes the
red band from the other side.

\begin{furtherreading}{Improved positivity}
The convergence in spin can be improved by imposing additional positivity
constraints on the absorptive part at fixed \(t\). For \(0\leq t<4\),
\begin{equation}
  \im T(s,t)
  =
  16\pi
  \sum_{\ell=0}^{\infty}
  (2\ell+1)
  \im f_\ell(s)
  P_\ell\!\left(1+\frac{2t}{s-4}\right)\geq 0\,,
\end{equation}
since \(\im f_\ell(s)\geq0\) and \(P_\ell(z)>0\) for \(z>1\). On the ansatz,
the semidefinite constraints impose this positivity spin by spin up to
\(\ell=L\), but not on the infinite tail of higher spins. Subtracting
explicitly the spins already controlled by unitarity, one obtains the linear
constraint
\begin{equation}
  \im T(s,t)
  -
  16\pi
  \sum_{\ell\leq L}
  (2\ell+1)
  \im f_\ell(s)
  P_\ell\!\left(1+\frac{2t}{s-4}\right)
  \geq0\,,
\end{equation}
which says that the spins above the cutoff, taken together, contribute
positively. These constraints do not replace the unitarity disk; they
supplement it by controlling the spins above the numerical cutoff. As an
empirical observation, they accelerate the convergence in \(L\). Being
linear, they keep the problem convex.
\end{furtherreading}

\subsection{Normal and radial scans}

\begin{figure}[htb]
\centering
\begin{tikzpicture}[scale=1.15,>=Stealth]
\begin{scope}
\draw[thick, fill=blue!8, draw=blue!60!black] (0,0.9) ellipse[x radius=1.7,y radius=0.9];
\draw[->] (-2.0,0) -- (2.2,0) node[right,font=\small] {$c_{0,0}$};
\draw[->] (0,-0.3) -- (0,2.3) node[left,font=\small] {$c_{1,0}$};
\fill (0,0) circle (1.4pt) node[below left,font=\scriptsize] {free};
\coordinate (P) at (1.093,1.589);
\draw[red!70!black, thick] ($(P)+(-24:1.1)$) -- ($(P)+(156:1.1)$);
\draw[->, red!70!black, thick] (P) -- ($(P)+(66:0.6)$)
  node[right,font=\scriptsize] {$(\cos\theta,\sin\theta)$};
\fill[red!70!black] (P) circle (1.7pt);
\node[font=\small] at (0.1,-0.75) {normal scan};
\end{scope}
\begin{scope}[xshift=5.9cm]
\draw[thick, fill=blue!8, draw=blue!60!black] (0,0.9) ellipse[x radius=1.7,y radius=0.9];
\draw[->] (-2.0,0) -- (2.2,0) node[right,font=\small] {$c_{0,0}$};
\draw[->] (0,-0.3) -- (0,2.3) node[left,font=\small] {$c_{1,0}$};
\fill (0,0) circle (1.4pt) node[below left,font=\scriptsize] {free};
\coordinate (Q) at (1.642,1.133);
\draw[->, red!70!black, thick] (0,0) -- (Q)
  node[midway, above left, font=\scriptsize] {$R$};
\fill[red!70!black] (Q) circle (1.7pt);
\draw[dashed, red!70!black] (0.6,0) arc (0:34.6:0.6);
\node[right,font=\scriptsize, red!70!black] at (0.58,0.19) {$\theta$};
\node[font=\small] at (0.1,-0.75) {radial scan};
\end{scope}
\end{tikzpicture}
\caption{The two ways to map the boundary of the allowed region, schematically.
Left: a normal scan pushes a line with fixed normal until it touches the region.
Right: a radial scan maximizes the distance \(R\) along a fixed ray. In both, the
red dot is the extremal amplitude.}
\label{fig:scans}
\end{figure}
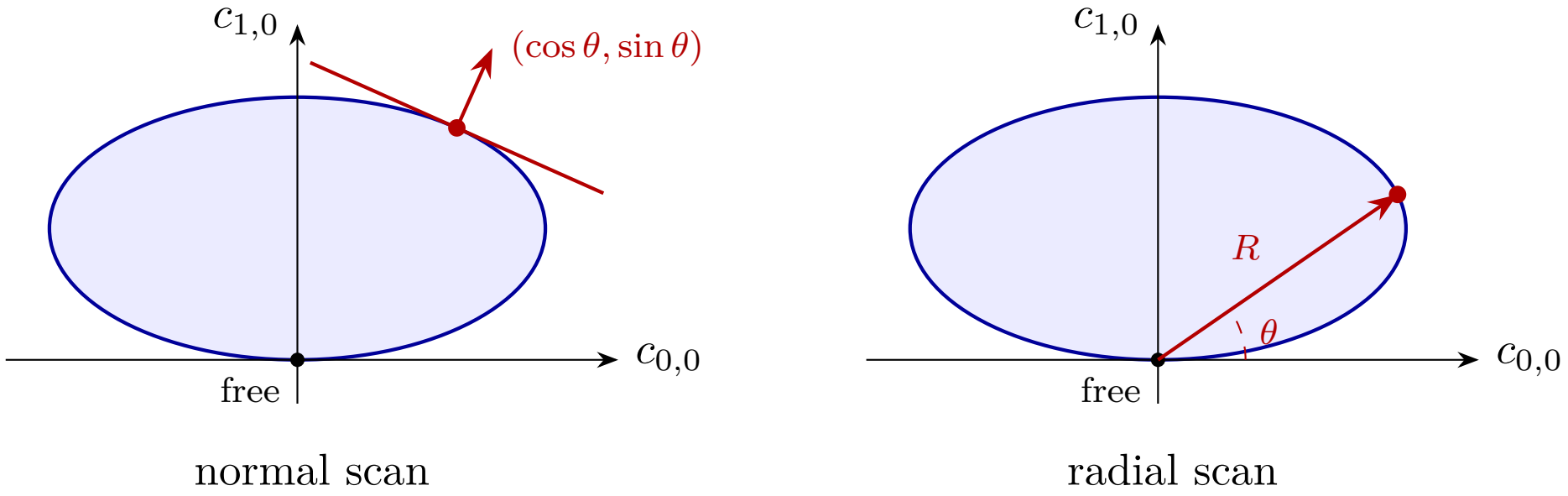

The solver returns one number, the optimum of one observable. To draw a
region such as the island of Figure~\ref{fig:island} in the
\((c_{0,0},c_{1,0})\) plane, we need a family of optimizations that traces
its boundary. There are two useful strategies, normal scans and radial
scans, introduced in the study of the \(O(N)\) S-matrix monolith
\cite{Cordova:2019lot} and compared in Figure~\ref{fig:scans}.

A normal scan fixes an angle \(\theta\) and maximizes the linear functional
\begin{equation}
  \mathcal{O}_{\theta}
  =
  c_{0,0}\cos\theta+c_{1,0}\sin\theta\,,
\end{equation}
with \(c_{0,0}\) and \(c_{1,0}\) given by \eqref{eq:primal_c00_c10}. The
angles \(\theta=0,\pi/2,\pi,3\pi/2\) maximize or minimize one of the two
coefficients. Geometrically, each optimization slides a straight line with
normal \((\cos\theta,\sin\theta)\) outwards until it last touches the
region: a supporting line, tangent to the boundary. Varying \(\theta\)
traces the boundary. At a smooth point of the boundary this selects a
unique extremal amplitude. At a corner, such as the cusps \(B\) and \(C\) of
Figure~\ref{fig:island}, a whole range of angles lands on the same point,
and on a flat stretch of boundary the optimum need not be unique.

A radial scan fixes instead a direction \(\theta\) and imposes
\begin{equation}
  c_{0,0}=R\cos\theta\,,
  \qquad
  c_{1,0}=R\sin\theta\,,
  \qquad
  R\geq0\,,
\end{equation}
which are linear constraints, and maximizes \(R\). This finds the furthest
allowed point along the ray that starts at the free theory,
\((c_{0,0},c_{1,0})=(0,0)\).\footnote{The free theory lies on the boundary
of the island (point \(A\) of Figure~\ref{fig:island}), so only rays that
point into the island give \(R>0\). Any interior point can serve as the
origin of the rays instead.}

\subsection{Running the accompanying numerical code}
\label{sec:primal-code}

The code of these lectures is a short Mathematica program, available at
\begin{center}
\url{https://github.com/andreaguerr/s-matrix-bootstrap-school}.
\end{center}
The file \texttt{bootstrap.wl} follows this section step by step: the ansatz,
the partial waves, the grid of energies, and the constraints. The constraints are
written in a text file, one per line, and solved by \texttt{scone}
\cite{Guerrieri:2026scone}, a solver for this kind of problem, which must be
installed first from \url{https://github.com/andreaguerr/scone}. It ends each run
with a certificate that the optimum is correct. The general solver
\texttt{SDPB} \cite{Simmons-Duffin:2015qma,Landry:2019qug},
available at \url{https://github.com/davidsd/sdpb}, solves the same semidefinite
program, and is the common choice in the literature.

The examples are in \texttt{run.wl}. One line solves one problem,
\begin{verbatim}
solution = bootstrap["Nmax" -> 2, "Lmax" -> 2, "theta" -> 0];
\end{verbatim}
where \texttt{Nmax} is the size \(N\) of the ansatz, \texttt{Lmax} the largest
spin \(L\) on which unitarity is imposed, and \texttt{theta} the angle of the
normal scan, so that \texttt{theta = 0} maximizes \(c_{0,0}\). It takes a few
seconds and gives \(c_{0,0}=2.650\). These small values of \(N\) and \(L\) are
a first test, not a converged result. The code also imposes the
improved positivity constraints described above, at a few values of \(t\).

By default the ansatz contains one more element,
\begin{equation}
  \frac{1}{\rho_\mu(s)-1}+\frac{1}{\rho_\mu(t)-1}+\frac{1}{\rho_\mu(u)-1}\,,
\end{equation}
which describes a bound state at threshold, as at the cusp \(B\) of
Figure~\ref{fig:island}. There the S-wave diverges as \(1/\sqrt{s-4}\) for
\(s\to4\) (Section~\ref{sec:extremal}), while every product of powers of
\(\rho_\mu\) is finite at \(s=4\), where \(\rho_\mu=1\). The new element has the
divergence built in, since \(\rho_\mu(s)-1\propto\sqrt{4-s}\) near threshold.
The option \texttt{"ThresholdState" -> False} removes it.

The solution is an explicit amplitude. The coefficients are in
\texttt{solution["a"]}, the two low-energy constants in
\texttt{solution["c00"]} and \texttt{solution["c10"]}, and the functions
\begin{verbatim}
amplitude[solution, s, t]     Smatrix[solution, l, s]
\end{verbatim}
evaluate \(T(s,t)\) and \(S_\ell(s)\).

\begin{exercise}{A first primal bootstrap solution}{first_primal_solution}
Run the code with \texttt{Nmax = 2}, \texttt{Lmax = 2} and \texttt{theta = 0}.
\begin{enumerate}[leftmargin=2em]
\item Plot \(1-|S_\ell(s)|^2\) for \(\ell=0,2\). At which energies is the
scattering elastic? Did we ask for it?
\item Repeat with \texttt{Lmax = 4}. Why can \(c_{0,0}\) not increase? You will
find that it does not change: what does this say about \(S_4\) in the first
solution?
\item Set \texttt{"ThresholdState" -> False}. How much does the maximum of
\(c_{0,0}\) change, and why?
\item Compare the maximum of \(c_{0,0}\) (\texttt{theta = 0}) with its minimum
(\texttt{theta = Pi}) for \texttt{Nmax = 2, 4, 6} and \texttt{Lmax = 6}. Which one
converges faster? Can you say why?
\end{enumerate}
\end{exercise}
\section{Physics of the extremal amplitudes}\label{sec:extremal}

The primal problem of Section~\ref{sec:primal} does more than draw the
boundary of the island. At every boundary point it returns an explicit
amplitude, a function that satisfies all the constraints and is pushed as
far as they allow. Such an amplitude is scattering data in the same sense as
the output of an experiment, and it poses the same inverse problem: which
states and which dynamics produce it? Answering it is no less indirect than
inferring quarks from pion scattering. In this sense the bootstrap is a
\emph{theoretical collider}.\footnote{With certain advantages over the
experimental kind: the luminosity is bounded only by CPU hours, the detector
needs no calibration, and beam time is granted by SLURM rather than by
committee.} This section gives the detectors: how to find the states
hidden in an extremal amplitude, from the analytic continuation of its
partial waves and from its behaviour at threshold. The high-energy
behaviour and Regge theory come in Section~\ref{sec:cross-section-bootstrap}.

\subsection{What is a particle?}

In the bootstrap there is no Lagrangian that tells us what the particles are.
What remains is the analytic structure of the amplitude, and the answer must be
phrased in terms of it.

The first answer is that a stable particle is a pole. A propagating field
produces a pole in tree-level Feynman diagrams, and more generally the
spectral representation of a two-point function contains an isolated term
for each stable particle, on top of a continuum from multiparticle states.
These are the particles for which the S-matrix of Section~\ref{sec:definition}
is defined. In our problem the scalar itself is such a pole, and a bound
state of two scalars would be another. A bound state of spin \(\ell\) and
mass \(m_B\) below the two-particle threshold, \(0<m_B^2<4\), appears in
the \(s\)-channel as
\begin{equation}
  T(s,t,u)
  \underset{s\to m_B^2}{\sim}
  \frac{
    g_B^2\,
    P_\ell\!\left(1+\frac{2t}{m_B^2-4}\right)
  }{
    m_B^2-s
  }
  +\text{regular}\,.
\end{equation}
The residue is a Legendre polynomial in the scattering angle, and its
degree is the spin of the state: the angular dependence of the residue
is the spin made visible. Crossing requires the same pole in the
\(t\)- and \(u\)-channels, and for identical scalars only even \(\ell\) can
appear.

Stability, however, is relative. A particle only needs to live long enough
on the time scale of the experiment for an S-matrix description to be
useful; we will use this for the pions of Section~\ref{chap:pion-scattering},
which are not absolutely stable. Particles that live a short time and then
decay into the scattered particles are \emph{resonances}. They mix with the
two-particle continuum, and they often show up as bumps in a cross-section.
A bump, however, is not a definition. Is a resonance also a pole? It is,
but not on the sheet where we scatter, and to see this we need to follow
the partial waves off the real axis.

\subsection{Zeros, poles, and Riemann sheets}\label{sec:sheets}

\begin{figure}[tb]
  \centering
  \begin{tikzpicture}[scale=1.45,>=Stealth]
    \colorlet{bd}{green!40!black}\colorlet{vt}{orange!85!black}\colorlet{rs}{red!70!black}
    \fill[blue!6] (-3.4,0) rectangle (3.4,1.6);
    \fill[gray!10] (-3.4,-1.6) rectangle (3.4,0);
    \node[font=\small,anchor=north west,blue!50!black] at (-3.35,1.55) {sheet I (physical)};
    \node[font=\small,anchor=south west,gray!30!black] at (-3.35,-1.55) {sheet II};
    \draw[->,gray] (-3.4,0) -- (3.6,0) node[right,black] {\(\re k\)};
    \draw[->,gray] (0,-1.6) -- (0,1.8) node[above,black] {\(\im k\)};
    \draw[line width=2pt,blue!70!black] (0,0) -- (3.3,0);
    \node[font=\small,above,blue!70!black] at (1.55,0.02) {scattering, \(s>4\)};
    \node[font=\small,below left] at (0,0) {\(s=4\)};
    \draw (-0.06,1.15) -- (0.06,1.15) node[right,font=\small] {\(s=0\)};
    \draw (-0.06,-1.15) -- (0.06,-1.15) node[right,font=\small] {\(s=0\)};
    \fill[bd] (0,0.8) circle (1.8pt) node[right,xshift=2pt,font=\small] {bound state};
    \draw[thick,bd,fill=gray!10] (0,-0.8) circle (2pt);
    \fill[vt] (0,-0.42) circle (1.8pt) node[right,xshift=2pt,font=\small] {virtual state};
    \draw[thick,vt,fill=blue!6] (0,0.42) circle (2pt);
    \fill[rs] (2.6,-0.55) circle (1.8pt) node[below,yshift=-2pt,font=\small] {resonance};
    \fill[rs] (-2.6,-0.55) circle (1.8pt) node[below,yshift=-2pt,font=\small] {its mirror};
    \draw[thick,rs,fill=blue!6] (-2.6,0.55) circle (2pt);
    \draw[thick,rs,fill=blue!6] (2.6,0.55) circle (2pt);
  \end{tikzpicture}
  \caption{The states of an elastic partial wave in the plane of the momentum
  \(k=\sqrt{s/4-1}\). Filled dots are poles of \(S_\ell\), open circles its zeros: each
  pole at \(k\) comes with a zero at \(-k\), on the other sheet (same colour).}
  \label{fig:s5-kplane}
\end{figure}
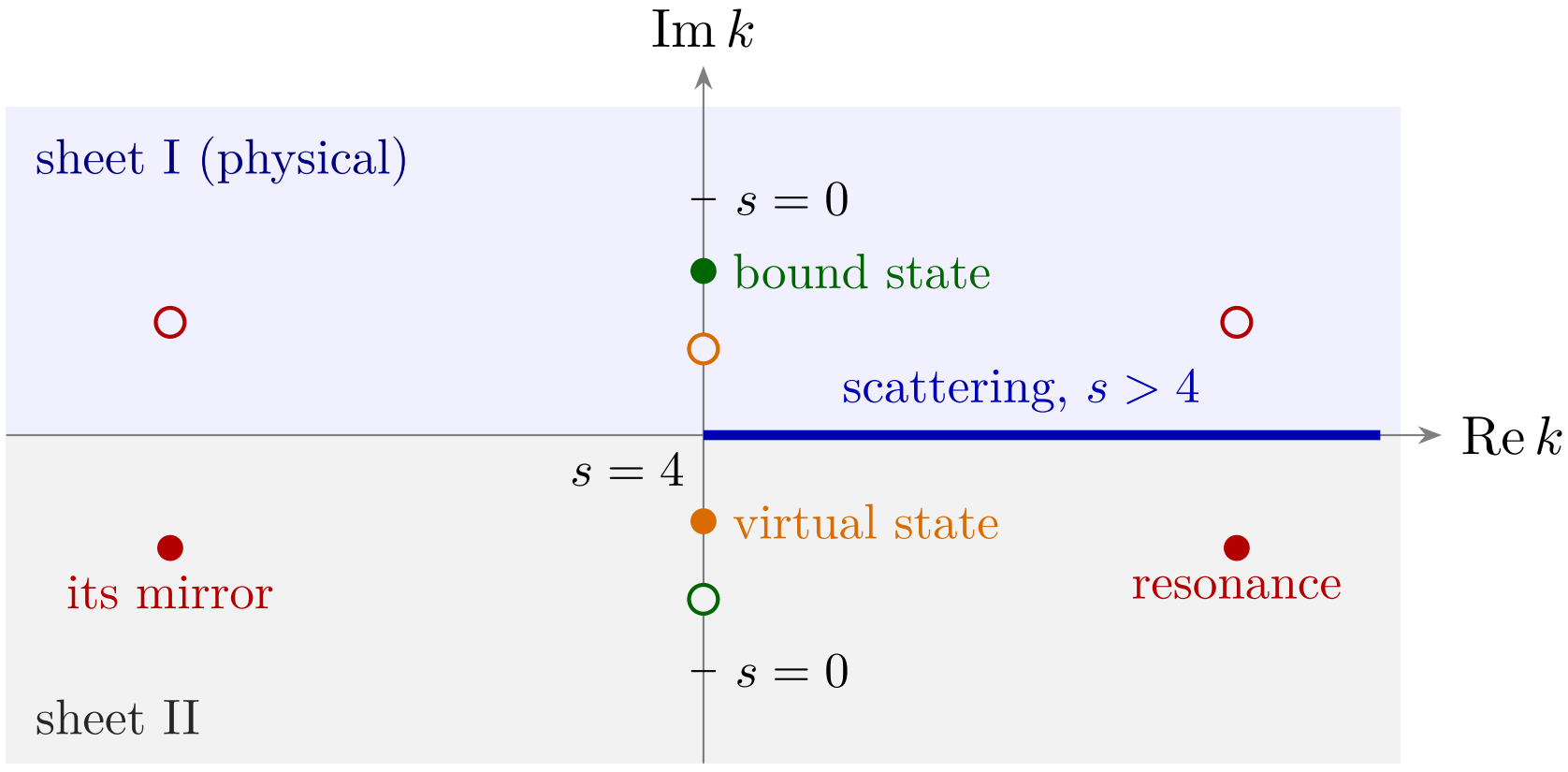

A partial wave has a branch point at the two-particle threshold, \(s=4\),
because the phase-space factor
\begin{equation}
  \rho(s)=\sqrt{\frac{s-4}{s}}
\end{equation}
does. The \emph{physical sheet} is the one on which \(\rho>0\) on the upper
edge of the cut, \(s>4\); there we scatter. Going once around \(s=4\)
flips the sign of \(\rho\) and lands on the \emph{second sheet}. The
picture becomes simple in the centre-of-mass momentum
\(k=\sqrt{s/4-1}\), which opens up the branch point,
as shown in Figure~\ref{fig:s5-kplane}: the physical sheet is the upper half
\(k\)-plane, the second sheet the lower half, and the two values \(\pm k\)
describe the same \(s\) on the two sheets.

In the elastic region the two sheets are tied together by unitarity.
There \(|S_\ell|=1\), and combined with hermitian analyticity this gives
\(S_\ell(s+i0)\,S_\ell(s-i0)=1\). Continuing this identity through the cut,
\begin{equation}
  S_\ell^{\rm II}(s)
  =
  \frac{1}{S_\ell^{\rm I}(s)}\,.
\end{equation}
A zero of the partial-wave S-matrix on the physical sheet is therefore a
pole on the second sheet, at the same \(s\). This is the practical point:
to find second-sheet poles in a numerical amplitude, we do not need to
construct the second sheet at all; it is enough to look for zeros of
\(S_\ell\) on the sheet we already have.

With this, the states of an elastic partial wave can be told apart by
where they sit in Figure~\ref{fig:s5-kplane}. A \emph{bound state} is a pole
on the physical sheet, on the real axis below threshold. A \emph{virtual
state} also sits on the real axis below threshold, \(0<s_V<4\), but on the
second sheet; on the physical sheet it shows up as a real zero of
\(S_\ell\). It is not a particle, but when it is close to threshold it
dominates low-energy scattering, as we will see in the next subsection. A
\emph{resonance} is a pole on the second sheet in the complex plane, just
below the physical region. On the physical sheet it is a complex zero of
\(S_\ell\) with \(\re s>4\). Zeros come in complex-conjugate pairs, and we
label the resonance by the zero in the upper half-plane,
\begin{equation}
  S_\ell^{\rm I}(s_R)=0\,,
  \qquad
  \sqrt{s_R}
  =
  M_\ell+\frac{i}{2}\Gamma_\ell\,,
\end{equation}
with \(M_\ell\) its mass and \(\Gamma_\ell\) its width. Its conjugate
partner sits at the same position as the usual second-sheet pole,
\(\sqrt s=M_\ell-\tfrac{i}{2}\Gamma_\ell\). When the resonance is narrow
this pole is close to the real axis, and it is what produces the peak in
the cross-section and the rapid rise of the phase shift; the pole, not the
bump, is the invariant characterization. Bound and virtual states may sit
at nearby values of \(s\): only the sheet tells them apart.

For an extremal amplitude we find the zeros of \(S_\ell(s)\) with Newton's method, and
follow them along the boundary of the island. A zero counts as physical only if it is
stable as the ansatz, the spin cutoff and the grid are increased. There are often many,
in partial waves of increasing spin, and when their masses and spins line up they form a
Regge trajectory. None of this is put in by hand.

The relation \(S_\ell^{\rm II}=1/S_\ell^{\rm I}\) holds on the whole sheet reached
through the elastic cut, \(4<s<16\). Above \(s=16\) this is no longer the sheet next to
the physical region. Crossing the cut there leads to another sheet, where a resonance
has its pole at a different position from the zero of \(S_\ell^{\rm I}\). The two
coincide when the resonance decouples from the inelastic channels. For small
inelasticity the zeros are therefore a good guide, better for the mass than for the
width. In a numerical amplitude, moreover, we impose only \(|S_\ell|\leq1\), and the
relation is as good as the saturation of elastic unitarity between \(4\) and \(16\).

\begin{furtherreading}{When a resonance has no zero}
A zero can also disappear from the physical sheet while the resonance is still there.
Close to a narrow resonance on a small background,
\begin{equation}
  S_\ell(s)\simeq1-\frac{2x}{1-i\,\frac{s-M^2}{M\Gamma}}\,,
  \qquad
  x=\frac{\Gamma_{\rm el}}{\Gamma}\,,
\end{equation}
with \(\Gamma\) the total width and \(x\) the fraction of decays into the elastic
channel. As the energy crosses the resonance, \(S_\ell\) goes once around a circle of
radius \(x\) that starts and ends at \(1\). For \(x>\frac12\) the circle goes around the
origin, and \(S_\ell\) has a zero on the physical sheet. For \(x=\frac12\) the zero is at a
real energy, where the wave is completely absorbed. For \(x<\frac12\) the zero has
crossed the cut and left the physical sheet. A narrow resonance has a zero on the
physical sheet only if it decays more than half of the time into the elastic channel
(Exercise~\ref{ex:two_channel}). If a zero followed along the boundary of the island
reaches the real axis above \(s=16\) and disappears, the resonance may still be there.
\end{furtherreading}

\begin{exercise}{The tree-level virtual state}{tree_level_virtual_state}
Even the simplest amplitude has interesting sheet structure. Consider the
constant amplitude \(T(s,t,u)=32\pi c_{0,0}\).
\begin{enumerate}[leftmargin=2em]
\item Compute its partial waves, and continue \(S_0=1+i\rho f_0\) below threshold,
to \(0<s<4\), where \(\rho=i\sqrt{(4-s)/s}\).
\item For which sign of \(c_{0,0}\) does \(S_0\) have a zero there? Find its
position, and say which state it describes.
\item What happens to this state when \(c_{0,0}\to0\), and when \(c_{0,0}\) is
large? In which of the two limits do you trust the result?
\item Test your formula with the code of Section~\ref{sec:primal}. Take
\texttt{Nmax = 4}, \texttt{Lmax = 4} and the angles \texttt{theta =
ArcTan[Cos[phi], 40 Sin[phi]]}, for a few values of \texttt{phi} between
\(-0.45\,\pi\) and \(-0.3\,\pi\): these amplitudes lie on the arc from \(A\) to
\(B\). For each of them, find the zero of \texttt{Re[Smatrix[solution, 0, s]]}
with \texttt{FindRoot}, and compare.
\end{enumerate}
\end{exercise}

\begin{exercise}{A resonance with two decay channels \((\star)\)}{two_channel}
A resonance of bare mass \(m_0>4\) decays into two pairs of particles, with thresholds
at \(s=4\) and \(s=16\). A simple model of its elastic S-matrix is \cite{Flatte:1976xu}
\begin{equation}
  S(s)=\frac{m_0^2-s+ig_1k_1-ig_2k_2}{m_0^2-s-ig_1k_1-ig_2k_2}\,,
  \qquad
  k_1=\sqrt{\tfrac s4-1}\,,
  \qquad
  k_2=\sqrt{\tfrac s4-4}\,,
\end{equation}
with \(g_1,g_2>0\), and \(k_1,k_2>0\) on the upper edge of the cut.
\begin{enumerate}[leftmargin=2em]
\item Compute \(1-|S|^2\) for \(s>16\). When is the scattering elastic?
\item For small couplings, set \(\gamma_i=g_ik_i(m_0^2)\), which is \(m_0\) times the
partial width in channel \(i\). Find the zero of \(S\) on the physical sheet, and the pole
on the sheet reached by crossing the cut above \(s=16\). Which one knows the total
width?
\item What happens to the zero when \(\gamma_2\) grows and passes \(\gamma_1\)? What is
\(S\) at \(s=m_0^2\)?
\item Suppose you look for resonances only through the zeros of \(S\). What do you
miss?
\end{enumerate}
\end{exercise}

\subsection{Complex angular momentum}\label{sec:trajectories}

Resonances of different spin often line up on a smooth curve, a trajectory. To see
why, we would like to treat the spin as a continuous variable.

Consider first the exchange of one particle of mass \(m\) in the \(t\)-channel,
\(T=1/(m^2-t)\). With \(t=-\frac{s-4}{2}(1-z)\) its partial waves are
\begin{equation}
  \frac{1}{32\pi}\int_{-1}^{1}\dd z\,\frac{P_\ell(z)}{m^2-t}
  =\frac{1}{8\pi(s-4)}\,Q_\ell\!\left(1+\frac{2m^2}{s-4}\right),
  \qquad
  Q_\ell(z_0)=\frac12\int_{-1}^1\dd z\,\frac{P_\ell(z)}{z_0-z}\,,
\end{equation}
where \(Q_\ell\) is the Legendre function of the second kind. The left-hand side makes
sense only for integer \(\ell\), but \(Q_\ell(z_0)\) is a smooth function of \(\ell\), which
decays as \(z_0^{-\ell-1}\). One exchange thus gives all the spins at once, as the values
at the integers of a single function.

The full amplitude is a sum of such exchanges, with weight \(\disc_tT\). For even
\(\ell\), large enough for the integral to converge, this gives the Froissart--Gribov
formula \cite{Gribov:2003nw,Correia:2020xtr}
\begin{equation}
  S_\ell(s)
  =
  1+\frac{i}{4\pi^2}
  \int_4^\infty \dd t\,
  Q_\ell\!\left(1+\frac{2t}{s-4}\right)
  \frac{\disc_t T(s,t)}{\sqrt{s(s-4)}}\,.
  \label{eq:froissart-gribov}
\end{equation}
We can now replace \(\ell\) by a complex \(J\).\footnote{Among the functions that do not
grow too fast in \(J\), this continuation is unique (Carlson's theorem).}

The growth of the amplitude at large \(t\) becomes a pole in \(J\). If
\(\disc_tT\sim t^{\alpha(s)}\), the large-\(t\) part of the integral is
\begin{equation}
  \int^\infty\dd t\;t^{-J-1}\,t^{\alpha(s)}\;\sim\;\frac{1}{J-\alpha(s)}\,.
\end{equation}
The curve \(J=\alpha(s)\) is a \emph{Regge trajectory}. Where it passes close to an even
integer, the partial wave of that spin has a nearby pole: a particle or a resonance. This
is why the states line up.

For an extremal amplitude \(\disc_tT\) is known, and we can follow the zeros of
\(S_J(s)\) in the space of \((s,J)\). The resonances of the extremal amplitudes do lie on
rising trajectories \cite{EliasMiro:2026utl}. The region of small and negative \(s\) is
harder, because there \(\re J\) approaches the value below which
\eqref{eq:froissart-gribov} no longer converges.

\subsection{Threshold data and near-threshold states}

Close to threshold only the S-wave survives, because the centrifugal barrier suppresses the
wave of spin \(\ell\) like \(k^{2\ell}\), with \(k=\sqrt{s/4-1}\) as before. We write it through
its phase shift, \(S_0=e^{2i\delta_0}\),
\begin{equation}
  f_0(s)
  =
  \frac{2\sqrt{1+k^2}}{k\cot\delta_0-ik}\,.
  \label{eq:s_wave_effective_range}
\end{equation}
The relation \(S_0(k)S_0(-k)=1\) makes \(\delta_0\) odd in \(k\), so \(k\cot\delta_0\) is even, and
two numbers describe it at low energy,
\begin{equation}
  k\cot\delta_0
  =
  \frac{1}{a_0}
  +\frac{1}{2}r_e k^2
  +\mathcal{O}(k^4)\,,
  \label{eq:effective_range_general}
\end{equation}
the scattering length \(a_0\) and the effective range \(r_e\).\footnote{The expansion stops at the
nearest zero of \(f_0\), where \(k\cot\delta_0\) has a pole. For the pions of
Section~\ref{chap:pion-scattering} this is the Adler zero.} At threshold \(f_0=2a_0\), and
attraction gives a positive scattering length.\footnote{In non-relativistic quantum mechanics the
convention is the opposite, \(a^{\rm QM}=-a\).}

A large scattering length is the signature of a state near threshold. If \(|a_0|\) is much
larger than the range \(R_{\rm typ}\) of the interaction, we can neglect the effective range,
and \eqref{eq:s_wave_effective_range} has a pole at
\begin{equation}
  k\simeq-\frac{i}{a_0}\,,
  \qquad
  s\simeq4\left(1-\frac{1}{a_0^2}\right).
\end{equation}
For \(a_0>0\) the pole is in the lower half \(k\)-plane. It is a virtual state, and \(S_0\) has a
zero at the same \(s\) on the physical sheet. For \(a_0<0\) the pole is in the upper half: a bound
state. When \(|a_0|\) is of order \(R_{\rm typ}\), the pole is outside the region where we can
trust the expansion, and there is no state: a small negative \(a_0\) is just a repulsive
interaction.

In our problem the scalar is the only stable particle, and bound states are not allowed. The
scattering length can then be large and positive, but not large and negative: it has a lower
bound, and no upper bound. The arc of the island from the free theory \(A\) to the cusp \(B\)
shows how it grows \cite{EliasMiro:2026utl}. Its amplitudes have a virtual state of spin zero,
which moves up towards the threshold. At the cusp it reaches it, and \(a_0\to+\infty\).

\begin{figure}[tb]
  \centering
  \begin{tikzpicture}[>=Stealth,font=\small]
    \begin{scope}
      \draw[->,gray] (0,0) -- (4.6,0) node[right,black] {\(s\)};
      \draw[->,gray] (0,-0.3) -- (0,2.6) node[above,black] {\(\delta_0\)};
      \draw (-0.06,2) -- (0.06,2) node[left,xshift=-2pt] {\(\tfrac{\pi}{2}\)};
      \node[below] at (0,0) {\(4\)};
      \draw[very thick,blue!70!black] (0,2) .. controls (0.6,1.2) and (1.6,0.85) .. (4.3,0.7);
      \draw[thick,dashed,blue!50] (0,0) .. controls (0.08,1.6) and (0.25,1.85) .. (0.55,1.6)
        .. controls (1.4,1.05) and (2.4,0.85) .. (4.3,0.72);
      \node[align=center] at (2.4,2.3) {\(a_0=\infty\) (solid),\\ \(a_0\) large, \(>0\) (dashed)};
    \end{scope}
    \begin{scope}[xshift=6.2cm,yshift=1.3cm]
      \draw[->,gray] (0,0) -- (4.6,0) node[right,black] {\(s\)};
      \draw[->,gray] (0,-2.6) -- (0,1.3) node[above,black] {\(\delta_0\)};
      \node[above left] at (0,0) {\(4\)};
      \draw[very thick,red!70!black] (0,0) .. controls (0.6,-0.8) and (1.4,-1.5) .. (2.3,-1.7)
        .. controls (2.8,-1.8) and (3.0,-1.25) .. (3.3,-1.3)
        .. controls (3.6,-1.35) and (3.9,-1.9) .. (4.3,-2.1);
      \draw[thin,red!60!black,->] (3.4,-0.5) -- (3.15,-1.15);
      \node[red!60!black] at (3.6,-0.35) {broad bump};
      \node[align=center] at (1.6,0.7) {\(a_0<0\): repulsion};
    \end{scope}
  \end{tikzpicture}
  \caption{S-wave phase shifts near threshold, schematically. Left: with a state
  at threshold (solid) and with a nearby virtual state (dashed). Right: for a repulsive
  interaction.}
  \label{fig:s5-phase-shifts}
\end{figure}
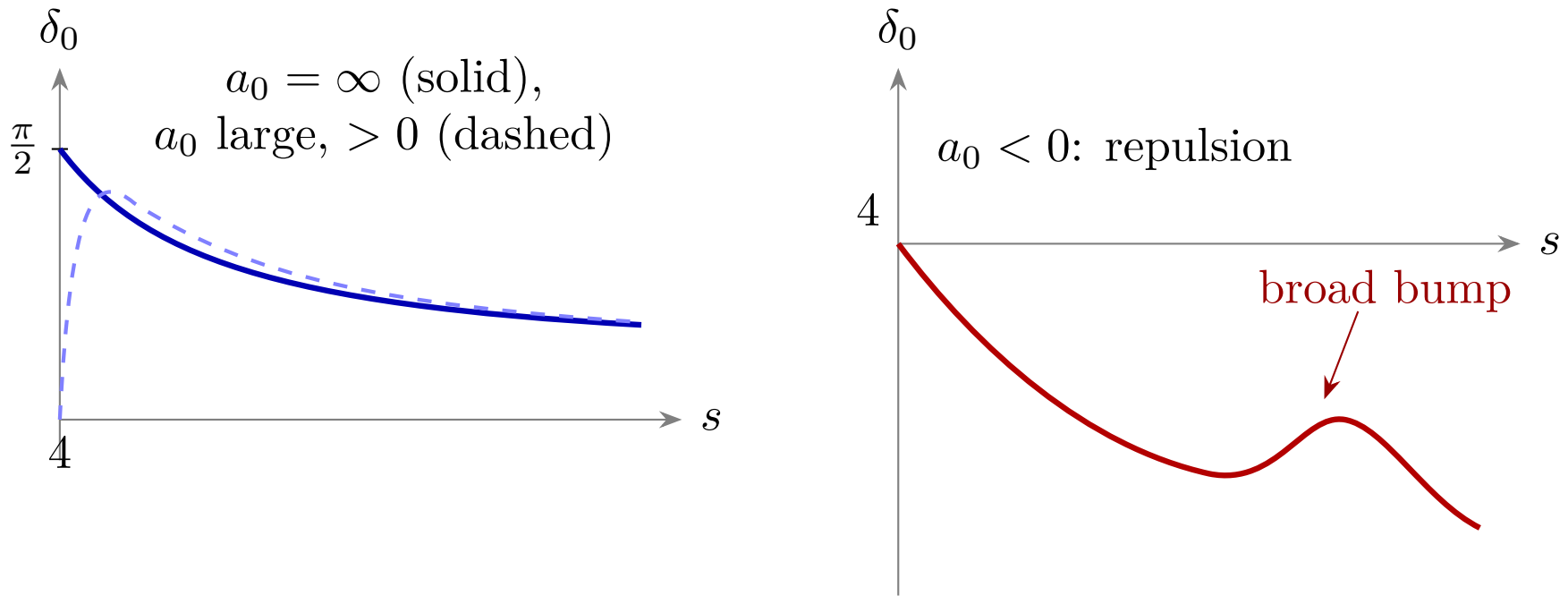

Figure~\ref{fig:s5-phase-shifts} sketches the phase shift. At the cusp \(\cot\delta_0\) vanishes at
threshold, and the phase starts at \(\pi/2\). Close to the cusp it climbs from zero to almost
\(\pi/2\) within a momentum \(k\approx1/a_0\), and then turns down. For a repulsive interaction it
starts at zero and decreases.

\subsection{Molecules or compact states?}
A pole says that a state exists, not what it is made of. Is it a loosely bound pair of
the scattered particles, a \emph{molecule}, or a more compact object? For a shallow
S-wave bound state, Weinberg showed that its binding energy and the two threshold
parameters \(a_0\) and \(r_e\) are enough to answer \cite{Weinberg:1965zz,Hyodo:2013nka}.

A bound state of mass \(m_B<2\) has size \(R=1/\gamma\), with
\(\gamma=\frac12\sqrt{4-m_B^2}\) its binding momentum. When the binding is weak, \(R\) is
much larger than the range of the forces \(R_{\rm typ}\). Let \(X\) be the
\emph{compositeness}, the probability to find the state in the two-particle channel.
Weinberg's relations are
\begin{equation}
  a_0=-\frac{2X}{1+X}\,R+\mathcal{O}(R_{\rm typ})\,,
  \qquad
  r_e=-\frac{1-X}{X}\,R+\mathcal{O}(R_{\rm typ})\,.
\end{equation}
The effective range is the one to look at. For a molecule, \(X=1\), the large term
vanishes and \(r_e\) is of the order of the range of the forces. A compact component makes
it large and negative: \(r_e\simeq-R\) already at \(X=\frac12\).

Weinberg applied this to the deuteron. Its binding energy gives \(R\simeq4.3\)~fm, and
the measured parameters are \(a_0\simeq-5.4\)~fm and \(r_e\simeq1.7\)~fm. The effective
range is positive and close to \(1/m_\pi\simeq1.4\)~fm, the range of the nuclear force: the
deuteron is a proton--neutron molecule. The difference between \(|a_0|\) and \(R\) is of the
size of the neglected corrections, which are important for more deeply bound states and
for coupled channels \cite{Baru:2003qq,Hyodo:2013nka}.

The same test applies to a shallow bound state in a bootstrap amplitude, where \(m_B\),
\(a_0\) and \(r_e\) can all be read from \(S_0(s)\).

\begin{exercise}{Near-threshold states and the deuteron}{sheets_threshold_states}
\begin{enumerate}[leftmargin=2em]
\item Neglect the effective range in \eqref{eq:s_wave_effective_range} and write
\(S_0(k)\). Check that \(|S_0|=1\) for real \(k\).
\item Follow the pole and the zero of \(S_0\) in the \(k\)-plane while
\(1/a_0\) goes from positive to negative values. When does the virtual state
become a bound state? How does the same motion look in the \(s\)-plane?
\item The deuteron is a bound state of a proton and a neutron, with
\(a_0=-5.4\)~fm in our convention. Estimate its binding energy
\(B=\gamma^2/M\), with \(M=939\)~MeV the nucleon mass and
\(\hbar c=197\)~MeV\,fm.
\item Now keep the effective range, \(r_e=1.7\)~fm. There are two poles. Which one
is the deuteron, and why should you not believe the other? Compare the new binding
energy with the measured one, \(2.2\)~MeV.
\item Impose \(2\im f_0=\rho|f_0|^2\) order by order in \(k\) on
\(f_0(k)=f_0+if_1k+f_2k^2+if_3k^3+\dots\). Which coefficients are fixed, and
which are free?
\end{enumerate}
\end{exercise}
\section{Applications: $\pi\pi$ scattering}
\label{chap:pion-scattering}

We now point the same machinery at real QCD, in its lightest corner: the scattering of two
pions. At very low energy chiral symmetry predicts this amplitude, as an expansion that fails a
few hundred MeV above threshold, where the \(\sigma\) and the \(\rho\) dominate. We ask where QCD
sits in the space of consistent amplitudes, and whether one consistent amplitude can describe
the data.

The first study \cite{Guerrieri:2018uew} used as input the \(\rho\) and the scattering lengths.
Later ones changed the input: massless
pions \cite{Guerrieri:2020bto}, constraints from relative entropy and selection
rules \cite{Bose:2020bgh,Bose:2021qzx}, large \(N_c\)
\cite{Albert:2022qcs,Albert:2023qgm,Bocchia:2026lty}, and input from gauge theory and
low-energy QCD observables \cite{He:2023qgz,He:2024qpy}. The Bootstrap Fit
\cite{Guerrieri:2024jkn} uses the space of consistent amplitudes as the space in
which to fit experimental and lattice data, and predicts a tetraquark.

\subsection{Pions as asymptotic states}

Pions are the lightest hadrons, with masses
\(m_\pi\simeq140\,\mathrm{MeV}\), small compared with the characteristic
hadronic scale. They are light for a reason: they are the
pseudo-Goldstone bosons of the approximate chiral symmetry of QCD, broken
spontaneously as
\begin{equation}
  SU(2)_L\times SU(2)_R \longrightarrow SU(2)_V\,,
\end{equation}
and the same symmetry strongly constrains how they interact at low energy.

To use the bootstrap we need pions to be stable asymptotic particles, which they
are not. The charged pion, however, lives
\(\tau_{\pi^\pm}\simeq2.6\times10^{-8}\,\mathrm{s}\), sixteen orders of
magnitude longer than the strong-interaction time
\(\tau_{\rm QCD}\sim10^{-24}\,\mathrm{s}\). By hadronic standards pions are
immortal, and we neglect their decays.

We also neglect the mass splitting of the three pions, about three per cent,
which comes mostly from electromagnetism. In the isospin-symmetric limit they
form a triplet of \(O(3)\). Throughout this section we work in units of the pion
mass, \(m_\pi=1\), so that \(s+t+u=4\).

There is no beam of free pions to scatter on a pion target, so the data
are indirect. At intermediate energies the phase shifts were extracted from
production reactions, \(\pi N\to\pi\pi N\)
\cite{Protopopescu:1973sh,Hyams:1973zf,Grayer:1974cr,Losty:1973et,Hoogland:1977kt}. At
small momentum transfer this reaction is dominated by the exchange of one pion, and the residue
of the pion pole, at \(t=m_\pi^2\), is the \(\pi\pi\) amplitude. The experiments have \(t<0\), so the
data must be extrapolated to the pole. This is why their errors are large, and in good part
systematic. Close to threshold, precise
information comes from \(K_{e4}\) decays, \(K^\pm\to\pi^+\pi^-e^\pm\nu\)
\cite{Rosselet:1976pu,Pislak:2003sv,NA482:2010dug}. Finally,
lattice QCD relates the energy levels of pions in a finite box to
infinite-volume phase shifts, which is especially valuable in channels that
experiments hardly reach.

\subsection{Isospin amplitudes and partial waves}

With three pions, the amplitude carries isospin indices. Because the pions
form a vector of \(O(3)\), the amplitude for
\(\pi^a\pi^b\to\pi^c\pi^d\) can contain only three structures, one for each
way of pairing the four indices, and crossing relates their coefficients.
The whole amplitude is therefore built from a single function \(A\),
\begin{equation}
  T_{ab}^{\ \ cd}(s,t,u)
  =
  A(s|t,u)\delta_{ab}\delta^{cd}
  +
  A(t|s,u)\delta_a^{\ c}\delta_b^{\ d}
  +
  A(u|s,t)\delta_a^{\ d}\delta_b^{\ c}\,,
  \qquad
  A(s|t,u)=A(s|u,t)\,.
\end{equation}
This is the pion version of the crossing symmetry of
Section~\ref{sec:kinematics}: one function, evaluated with its arguments
permuted, describes all channels.

Two pions in the \(s\) channel can be in total isospin \(I=0\) (singlet),
\(I=1\) (antisymmetric vector) or \(I=2\) (symmetric traceless), and the
corresponding amplitudes are
\begin{align}
  T^{(0)}(s,t,u)
  &=
  3A(s|t,u)+A(t|s,u)+A(u|s,t)\,,
  \nonumber\\
  T^{(1)}(s,t,u)
  &=
  A(t|s,u)-A(u|s,t)\,,
  \nonumber\\
  T^{(2)}(s,t,u)
  &=
  A(t|s,u)+A(u|s,t)\,.
\end{align}
Each is projected onto partial waves exactly as for the scalar, with
\(z=\cos\theta=1+2t/(s-4)\) and \(u=4-s-t\),
\begin{equation}
  f_\ell^{(I)}(s)
  =
  \frac{1}{32\pi}
  \int_{-1}^{1}dz\,
  P_\ell(z)\,
  T^{(I)}(s,z)\,,
  \qquad
  S_\ell^{(I)}(s)
  =
  1+
  i\sqrt{\frac{s-4}{s}}\,
  f_\ell^{(I)}(s)\,,
\end{equation}
and unitarity puts each one inside the unit disk,
\(|S_\ell^{(I)}(s)|\leq1\) for \(s>4\). Bose symmetry halves the work. The
\(I=0\) and \(I=2\) amplitudes are even under \(z\to-z\) and the \(I=1\)
amplitude is odd, so the even isospins have only even spins and \(I=1\)
only odd spins:
\begin{equation}
  f_\ell^{(0)}=f_\ell^{(2)}=0
  \quad\text{for odd }\ell\,,
  \qquad
  f_\ell^{(1)}=0
  \quad\text{for even }\ell\,.
\end{equation}
The pion problem is thus three copies of the scalar problem, \(I=0,1,2\),
coupled by crossing.

\subsection{Chiral symmetry, Adler zeros, and threshold data}

What makes pions special is what chiral symmetry says about them at low
energy. Consider first two-flavour QCD with massless quarks, \(m_u=m_d=0\).
The Lagrangian then has an exact \(SU(2)_L\times SU(2)_R\) symmetry, broken
spontaneously to \(SU(2)_V\), and the three pions are exactly massless
Goldstone bosons. Goldstone bosons decouple at zero momentum: the amplitude
vanishes when the pion momenta go to zero,
\begin{equation}
  \lim_{p_i\to0}
  T\bigl(\pi^a(p_1)\pi^b(p_2)\to
  \pi^c(p_3)\pi^d(p_4)\bigr)
  =0\,.
\end{equation}

In the real world the light quarks have small masses, and the pions become
pseudo-Goldstone bosons with \(m_\pi^2\propto m_u+m_d\). Well below the
hadronic scale their interactions are described by chiral effective field
theory, whose leading-order Lagrangian is
\begin{equation}
  \mathcal{L}_2
  =
  \frac{f_\pi^2}{4}
  \operatorname{Tr}
  \left(
    \partial_\mu U \partial^\mu U^\dagger
  \right)
  +
  \frac{f_\pi^2m_\pi^2}{4}
  \operatorname{Tr}
  \left(
    U+U^\dagger-2
  \right),
  \qquad
  U=
  \exp\left(
    \frac{i\tau^a\pi^a}{f_\pi}
  \right).
  \label{eq:chiral_lagrangian}
\end{equation}
Expanding \(U\) to fourth order in the pion fields gives Weinberg's
tree-level amplitude,
\begin{equation}
  A_{\rm LO}(s|t,u)
  =
  \frac{s-m_\pi^2}{f_\pi^2}
  =
  \frac{s-1}{f_\pi^2}\,,
  \label{eq:weinberg_pion_amplitude}
\end{equation}
where in the second step we set \(m_\pi=1\). The only parameter is the pion
decay constant \(f_\pi\), so at this order every pion observable is a
prediction.

\begin{figure}[tb]
  \centering
  \begin{tikzpicture}[>=Stealth,x=1.5cm,y=0.75cm]
    \fill[blue!7] (0,-3.3) rectangle (4,4.3);
    \node[font=\small,blue!50!black] at (1.3,-2.8) {below threshold};
    \draw[->,gray] (0,0) -- (5.4,0) node[right,black] {\(s\)};
    \draw[->,gray] (0,-3.3) -- (0,4.6) node[above,black,font=\small] {\(16\pi f_\pi^2\,f_\ell^{(I)}(s)\)};
    \foreach \x in {1,2,3,4,5} \draw[gray] (\x,0.08) -- (\x,-0.08) node[below,font=\scriptsize,black] {\(\x\)};
    \foreach \y in {-2,2,4} \draw[gray] (0.05,\y) -- (-0.05,\y) node[left,font=\scriptsize,black] {\(\y\)};
    \draw[dashed,gray] (4,-3.3) -- (4,4.3);
    \draw[very thick,red!70!black,domain=0:2.6] plot (\x,{2*\x-1}) node[right,font=\small] {\(I=0,\ \ell=0\)};
    \draw[very thick,blue!70!black,domain=0:5.3] plot (\x,{2-\x}) node[right,font=\small] {\(I=2,\ \ell=0\)};
    \draw[very thick,green!45!black,domain=0:5.3] plot (\x,{(\x-4)/3}) node[above right,font=\small] {\(I=1,\ \ell=1\)};
    \fill[red!70!black] (0.5,0) circle (2.2pt);
    \fill[blue!70!black] (2,0) circle (2.2pt);
    \fill[green!45!black] (4,0) circle (2.2pt);
    \node[font=\small,red!70!black,above left] at (0.5,0.1) {\(z_0\)};
    \node[font=\small,blue!70!black,above right] at (2,0.1) {\(z_2\)};
    \node[font=\small,green!45!black,below right] at (4,-0.1) {threshold};
  \end{tikzpicture}
  \caption{The tree-level pion partial waves
  \eqref{eq:tree_level_pion_partial_waves}, multiplied by \(16\pi f_\pi^2\), in units
  \(m_\pi=1\). The scalar waves vanish below threshold (shaded), at the Adler zeros
  \(z_0\) and \(z_2\). The \(P\)-wave vanishes at threshold because of the centrifugal
  barrier.}
  \label{fig:s6-adler-zeros}
\end{figure}
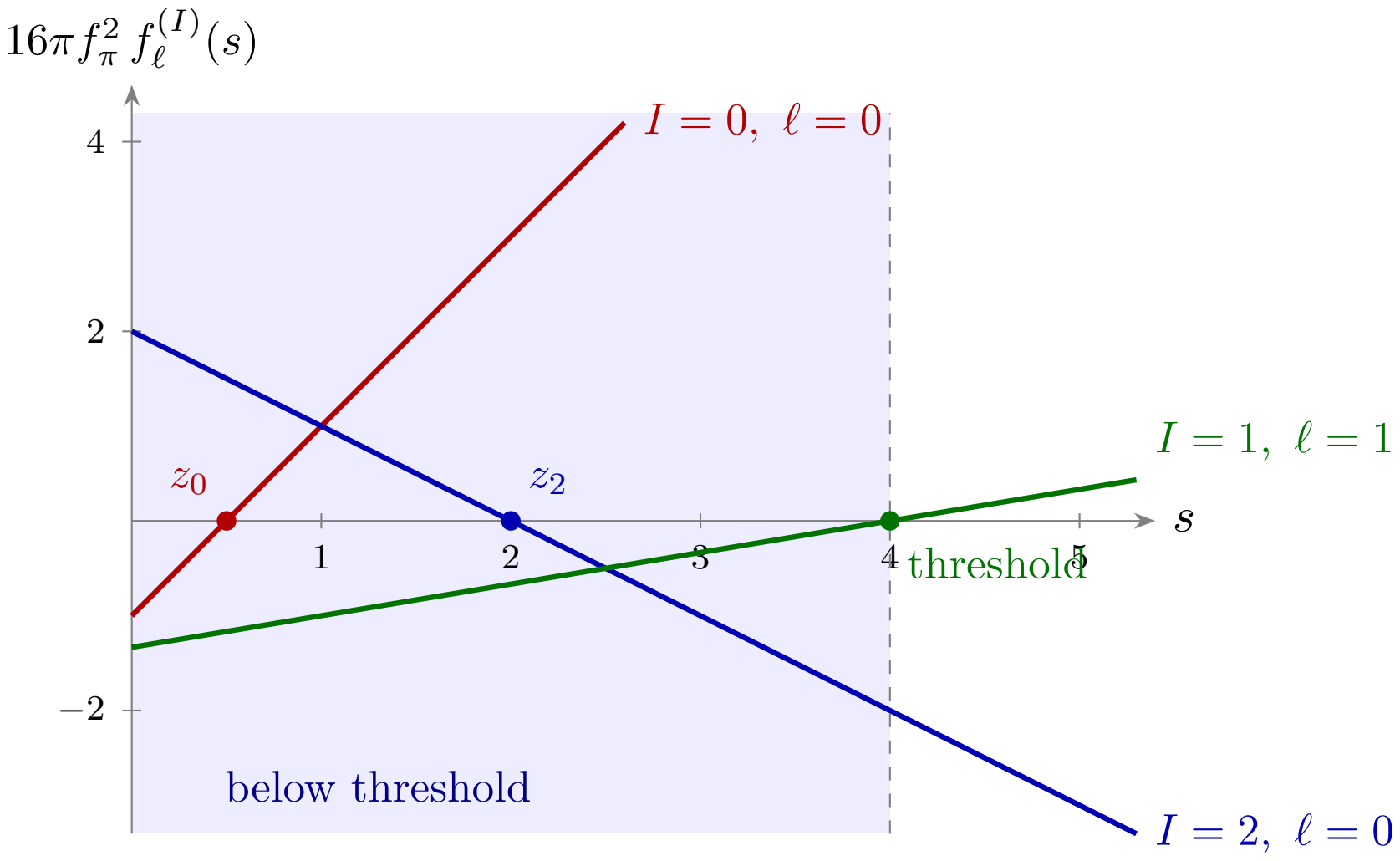

Projected onto the isospin channels and partial waves, this amplitude gives
\begin{align}
  f_0^{(0)}(s)
  &=
  \frac{2s-1}{16\pi f_\pi^2}\,,
  \nonumber\\
  f_0^{(2)}(s)
  &=
  \frac{2-s}{16\pi f_\pi^2}\,,
  \nonumber\\
  f_1^{(1)}(s)
  &=
  \frac{s-4}{48\pi f_\pi^2}\,.
  \label{eq:tree_level_pion_partial_waves}
\end{align}
As Figure~\ref{fig:s6-adler-zeros} shows, the two scalar waves vanish below
threshold,
\begin{equation}
  f_0^{(0)}(z_0)=0,
  \qquad
  f_0^{(2)}(z_2)=0,
  \qquad
  z_0=\frac12,
  \qquad
  z_2=2.
  \label{eq:tree_level_adler_zeros}
\end{equation}
These are the tree-level \emph{Adler zeros}: what remains, at non-zero pion
mass, of the vanishing of soft-pion amplitudes in the massless theory. The amplitude itself
vanishes at \(s=t=u=1\), where \(A\propto s-1\) is zero in every channel. This point is off shell,
since momentum conservation requires \(s+t+u=4\), and we cannot use it. The zeros of the partial
waves are on shell, and we can impose them on the ansatz. The
\(P\)-wave vanishes too, but for a different reason,
\begin{equation}
  f_1^{(1)}(4)=0\,.
  \label{eq:p_wave_threshold_zero}
\end{equation}
This zero is kinematical. Bose symmetry allows only odd angular momenta in the
\(I=1\) channel, and a wave with \(\ell\geq1\) is suppressed at threshold
by the centrifugal barrier.

Near threshold, each partial wave is characterized by two numbers, a
scattering length \(a_\ell^{(I)}\) and a slope
\(b_\ell^{(I)}\), defined by\footnote{The scattering length is the one of
\eqref{eq:effective_range_general}, with the same sign. The slope is another way to write
the effective range \(r_e\): expanding \eqref{eq:s_wave_effective_range} for an elastic
S-wave, \(b_0=\frac12(a_0-2a_0^3-a_0^2r_e)\).}
\begin{equation}
  \operatorname{Re}f_\ell^{(I)}(s)
  =
  2k^{2\ell}
  \left[
    a_\ell^{(I)}
    +
    b_\ell^{(I)}k^2
    +
    \mathcal{O}(k^4)
  \right],
  \qquad
  k^2=\frac{s}{4}-1\,.
  \label{eq:pion_threshold_expansion}
\end{equation}
Expanding \eqref{eq:tree_level_pion_partial_waves} around threshold gives
the leading-order chiral predictions. With \(f_\pi\simeq92\)~MeV, that is
\(f_\pi\simeq0.66\) in units of the pion mass, they are
\begin{align}
  a_0^{(0)}
  &=
  \frac{7}{32\pi f_\pi^2}\simeq0.16,
  &
  b_0^{(0)}
  &=
  \frac{1}{4\pi f_\pi^2}\simeq0.18,
  \nonumber\\
  a_0^{(2)}
  &=
  -\frac{1}{16\pi f_\pi^2}\simeq-0.046,
  &
  b_0^{(2)}
  &=
  -\frac{1}{8\pi f_\pi^2}\simeq-0.091,
  \nonumber\\
  a_1^{(1)}
  &=
  \frac{1}{24\pi f_\pi^2}\simeq0.030,
  &
  b_1^{(1)}
  &=
  0\,.
  \label{eq:weinberg_threshold_parameters}
\end{align}
The isoscalar wave is attractive and the \(I=2\) wave repulsive, and all six
numbers are fixed by \(f_\pi\) alone.

\begin{table}[t]
  \centering
  \begin{tabular}{c|cc}
    \hline
    \((I,\ell)\) &
    \(a_\ell^{(I)}\) &
    \(b_\ell^{(I)}\)
    \\
    \hline
    \((0,0)\) &
    \(0.2196\pm0.0034\) &
    \(0.276\pm0.006\)
    \\
    \((2,0)\) &
    \(-0.0444\pm0.0012\) &
    \(-0.0803\pm0.0012\)
    \\
    \((1,1)\) &
    \(0.038\pm0.002\) &
    \((0.57\pm0.01)\times10^{-2}\)
    \\
    \hline
  \end{tabular}
  \caption{Phenomenological determinations of the leading threshold
  parameters of pion scattering, in units of the pion mass. See
  \cite{Guerrieri:2018uew,Guerrieri:2024jkn}.}
  \label{tab:pion_threshold_data}
\end{table}

How good are these predictions? Table~\ref{tab:pion_threshold_data} lists
representative phenomenological values, dimensionless in units of the pion
mass. Leading-order chiral perturbation theory gets the signs and the rough
sizes right, and it is already remarkably accurate in the repulsive \(I=2\)
channel. In the scalar-isoscalar channel, by contrast, the physical
scattering length is significantly larger than the tree-level value. This
is the first sign that pions interact strongly in the \(I=0\) channel, the
channel of the \(\sigma\).

Beyond tree level the \(P\)-wave zero stays at threshold. The Adler zeros survive, but
their positions \(z_0\) and \(z_2\) receive loop corrections and depend on the
non-perturbative dynamics. The fit of Section~\ref{sec:bootstrap-fit} finds
\(z_0\simeq0.37\) and \(z_2\simeq2.04\). In the bootstrap we therefore treat them as low-energy
parameters.

\begin{exercise}{Weinberg's low-energy pion amplitude}{weinberg_pion_exercise}
\begin{enumerate}[leftmargin=2em]
\item Expand \(U\) in \eqref{eq:chiral_lagrangian} to fourth order in the pion
fields and derive the amplitude \eqref{eq:weinberg_pion_amplitude}.
\item Project it on isospin and spin, and find the partial waves
\eqref{eq:tree_level_pion_partial_waves} and the threshold parameters
\eqref{eq:weinberg_threshold_parameters}.
\item The scalar waves vanish at the Adler zeros \(z_0=\frac12\) and \(z_2=2\).
Estimate where the zeros are in nature, using the measured \(a\) and \(b\) of
Table~\ref{tab:pion_threshold_data} and neglecting higher orders in \(k^2\). Compare with the values of the
fit, \(z_0\simeq0.37\) and \(z_2\simeq2.04\). Can you trust the expansion?
\end{enumerate}
\end{exercise}

\subsection{The pion lake, peninsula, and kink}

We first proceed as for the single scalar, and ask which scattering lengths are possible.
Crossing, analyticity and unitarity give \(a_0^{(0)}\gtrsim-1.7\), and no upper bound, because a
state can sit arbitrarily close to the threshold. The measured value, \(0.22\), lies somewhere
in the middle of the allowed region, and nothing singles it out. To find QCD we must use what is
special about pions.

Chiral symmetry puts the Adler zeros at \((z_0,z_2)=(\frac12,2)\) at tree level. The
tree-level amplitude, however, has no resonances, while pions have the \(\rho\). Where can
the two zeros be, if the amplitude is unitary and contains the \(\rho\)?

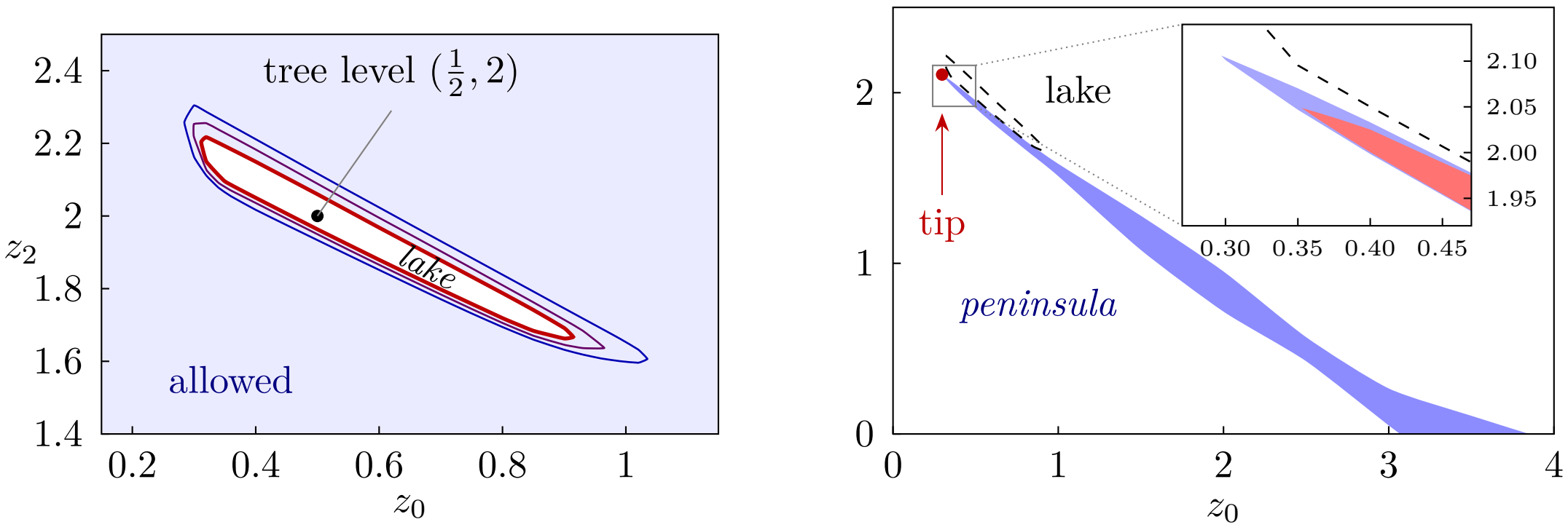
\begin{figure}[t!]
  \centering
\begin{tikzpicture}[>=Stealth,font=\small]
\begin{scope}[x=5.6cm,y=3.3cm,shift={(0,-1.4)}]
\fill[blue!8] (0.15,1.4) rectangle (1.15,2.5);
\fill[white] plot[smooth cycle,tension=0.2] coordinates {(0.3116,2.2030) (0.3200,2.1498) (0.3500,2.0953) (0.4000,2.0501) (0.5000,1.9633) (0.6000,1.8794) (0.7000,1.7979) (0.8000,1.7189) (0.8500,1.6840) (0.9000,1.6628) (0.9146,1.6671) (0.9000,1.6918) (0.8500,1.7414) (0.8000,1.7877) (0.7000,1.8781) (0.6000,1.9680) (0.5000,2.0598) (0.4000,2.1494) (0.3500,2.1924) (0.3200,2.2169)};
\draw[blue!70!black,line width=0.5pt] plot[smooth cycle,tension=0.2] coordinates {(0.2843,2.2572) (0.3000,2.1627) (0.3200,2.1111) (0.3400,2.0774) (0.3600,2.0542) (0.4000,2.0169) (0.4500,1.9750) (0.5000,1.9336) (0.5500,1.8924) (0.6000,1.8516) (0.6500,1.8111) (0.7000,1.7709) (0.7500,1.7318) (0.8000,1.6943) (0.8500,1.6597) (0.9000,1.6318) (0.9300,1.6186) (0.9600,1.6078) (0.9900,1.6005) (1.0200,1.5960) (1.0348,1.6066) (1.0200,1.6324) (0.9900,1.6626) (0.9600,1.6905) (0.9300,1.7181) (0.9000,1.7458) (0.8500,1.7922) (0.8000,1.8384) (0.7500,1.8846) (0.7000,1.9307) (0.6500,1.9770) (0.6000,2.0236) (0.5500,2.0699) (0.5000,2.1168) (0.4500,2.1641) (0.4000,2.2113) (0.3600,2.2490) (0.3400,2.2678) (0.3200,2.2866) (0.3000,2.3043)};
\draw[violet!80!black,line width=0.5pt] plot[smooth cycle,tension=0.2] coordinates {(0.2991,2.2356) (0.3000,2.2168) (0.3200,2.1271) (0.3400,2.0909) (0.3600,2.0700) (0.4000,2.0358) (0.4500,1.9926) (0.5000,1.9498) (0.5500,1.9073) (0.6000,1.8657) (0.6500,1.8247) (0.7000,1.7841) (0.7500,1.7442) (0.8000,1.7056) (0.8500,1.6704) (0.9000,1.6455) (0.9300,1.6364) (0.9649,1.6368) (0.9300,1.6844) (0.9000,1.7145) (0.8500,1.7625) (0.8000,1.8095) (0.7500,1.8564) (0.7000,1.9030) (0.6500,1.9493) (0.6000,1.9951) (0.5500,2.0417) (0.5000,2.0888) (0.4500,2.1360) (0.4000,2.1829) (0.3600,2.2195) (0.3400,2.2375) (0.3200,2.2554) (0.3000,2.2534)};
\draw[red!75!black,line width=1pt] plot[smooth cycle,tension=0.2] coordinates {(0.3116,2.2030) (0.3200,2.1498) (0.3500,2.0953) (0.4000,2.0501) (0.5000,1.9633) (0.6000,1.8794) (0.7000,1.7979) (0.8000,1.7189) (0.8500,1.6840) (0.9000,1.6628) (0.9146,1.6671) (0.9000,1.6918) (0.8500,1.7414) (0.8000,1.7877) (0.7000,1.8781) (0.6000,1.9680) (0.5000,2.0598) (0.4000,2.1494) (0.3500,2.1924) (0.3200,2.2169)};
\draw (0.15,1.4) rectangle (1.15,2.5);
\draw (0.2,1.4) -- ++(0,2pt) node[below=3pt] {\(0.2\)};
\draw (0.4,1.4) -- ++(0,2pt) node[below=3pt] {\(0.4\)};
\draw (0.6,1.4) -- ++(0,2pt) node[below=3pt] {\(0.6\)};
\draw (0.8,1.4) -- ++(0,2pt) node[below=3pt] {\(0.8\)};
\draw (1,1.4) -- ++(0,2pt) node[below=3pt] {\(1\)};
\draw (0.15,1.4) -- ++(2pt,0) node[left=3pt] {\(1.4\)};
\draw (0.15,1.6) -- ++(2pt,0) node[left=3pt] {\(1.6\)};
\draw (0.15,1.8) -- ++(2pt,0) node[left=3pt] {\(1.8\)};
\draw (0.15,2) -- ++(2pt,0) node[left=3pt] {\(2\)};
\draw (0.15,2.2) -- ++(2pt,0) node[left=3pt] {\(2.2\)};
\draw (0.15,2.4) -- ++(2pt,0) node[left=3pt] {\(2.4\)};
\fill (0.5,2) circle (1.6pt); \draw[gray,thin] (0.5,2.0) -- (0.62,2.29) node[above,black] {tree level \((\frac12,2)\)};
\node at (0.65,1.2) {\(z_0\)}; \node at (0.02,1.9) {\(z_2\)}; \node[blue!50!black] at (0.36,1.55) {allowed}; \node[font=\footnotesize,rotate=-27] at (0.68,1.862) {\emph{lake}};
\end{scope}
\begin{scope}[x=1.5cm,y=1.55cm,shift={(5.35,0)}]
\begin{scope}\clip (0,0) rectangle (4,2.5); \fill[blue!45] plot[smooth,tension=0.4] coordinates {(0.2970,2.1060) (0.3000,2.1039) (0.3500,2.0702) (0.4000,2.0331) (0.5000,1.9541) (0.6000,1.8752) (0.8000,1.7190) (1.0000,1.5831) (1.5000,1.2788) (2.0000,0.9524) (2.5000,0.5672) (3.0000,0.2666) (3.5000,0.1064) (3.8500,0.0000)} -- plot[smooth,tension=0.4] coordinates {(3.0700,0.0000) (3.0000,0.0497) (2.5000,0.4264) (2.0000,0.7170) (1.5000,1.0782) (1.0000,1.5110) (0.8000,1.6672) (0.6000,1.8244) (0.5000,1.9087) (0.4000,1.9985) (0.3500,2.0468) (0.3000,2.1010) (0.2970,2.1060)} -- cycle;\end{scope}
\draw[dashed,line width=0.5pt] plot[smooth cycle,tension=0.35] coordinates {(0.3116,2.2030) (0.3200,2.1498) (0.3500,2.0953) (0.4000,2.0501) (0.5000,1.9633) (0.6000,1.8794) (0.7000,1.7979) (0.8000,1.7189) (0.8500,1.6840) (0.9000,1.6628) (0.9146,1.6671) (0.9000,1.6918) (0.8500,1.7414) (0.8000,1.7877) (0.7000,1.8781) (0.6000,1.9680) (0.5000,2.0598) (0.4000,2.1494) (0.3500,2.1924) (0.3200,2.2169)};
\draw (0,0) rectangle (4,2.5);
\draw (0,0) -- ++(0,2pt) node[below=3pt] {\(0\)};
\draw (1,0) -- ++(0,2pt) node[below=3pt] {\(1\)};
\draw (2,0) -- ++(0,2pt) node[below=3pt] {\(2\)};
\draw (3,0) -- ++(0,2pt) node[below=3pt] {\(3\)};
\draw (4,0) -- ++(0,2pt) node[below=3pt] {\(4\)};
\draw (0,0) -- ++(2pt,0) node[left=3pt] {\(0\)};
\draw (0,1) -- ++(2pt,0) node[left=3pt] {\(1\)};
\draw (0,2) -- ++(2pt,0) node[left=3pt] {\(2\)};
\fill[red!75!black] (0.297,2.106) circle (1.6pt); \node at (2,-0.45) {\(z_0\)}; \node[blue!50!black,anchor=east] at (1.45,0.75) {\emph{peninsula}}; \node at (1.12,2.02) {lake}; \draw[red!75!black,->] (0.297,1.4) node[below] {tip} -- (0.297,1.88);
\draw[gray,thin] (0.24,1.92) rectangle (0.5,2.16); \draw[gray,thin,densely dotted] (0.5,2.16) -- (1.750,2.400) (0.5,1.92) -- (1.750,1.220);
\fill[white] (1.75,1.22) rectangle ++(1.75,1.18);\begin{scope}\clip (1.75,1.22) rectangle ++(1.75,1.18);
\fill[blue!35] plot coordinates {(1.9862,2.2176) (2.0125,2.2065) (2.4500,2.0256) (2.8875,1.8267) (3.7625,1.4030) (4.6375,0.9795) (6.3875,0.1417) (8.1375,-0.5872) (12.5125,-2.2192) (16.8875,-3.9700) (21.2625,-6.0357) (25.6375,-7.6480) (30.0125,-8.5074)} -- plot coordinates {(25.6375,-8.8114) (21.2625,-6.7910) (16.8875,-5.2325) (12.5125,-3.2953) (8.1375,-0.9739) (6.3875,-0.1359) (4.6375,0.7071) (3.7625,1.1595) (2.8875,1.6410) (2.4500,1.8999) (2.0125,2.1908) (1.9862,2.2176)} -- cycle;
\fill[red!55] plot coordinates {(2.4718,1.9111) (2.4937,1.9049) (2.5375,1.8926) (2.5812,1.8801) (2.7125,1.8407) (2.8875,1.7844) (3.7625,1.3975) (4.6375,0.9657) (5.5125,0.5323) (6.8250,-0.0898) (8.1375,-0.6534) (10.3250,-1.5048) (12.5125,-2.3159) (14.7000,-3.1541) (16.8875,-4.0466) (19.0750,-5.0115) (21.2625,-6.0502) (23.4500,-6.9479) (25.6375,-7.6579) (27.8250,-8.0985) (30.0125,-8.5232) (32.2000,-8.9305)} -- plot coordinates {(25.6375,-8.7641) (23.4500,-7.7090) (21.2625,-6.8331) (19.0750,-6.0723) (16.8875,-5.2263) (14.7000,-4.3145) (12.5125,-3.2867) (10.3250,-2.1591) (8.1375,-0.9711) (6.8250,-0.3386) (5.5125,0.2787) (4.6375,0.7080) (3.7625,1.1618) (2.8875,1.6516) (2.7125,1.7569) (2.5812,1.8390) (2.5375,1.8673) (2.4937,1.8965) (2.4718,1.9111)} -- cycle;
\draw[dashed,line width=0.5pt] plot coordinates {(2.1140,2.7377) (2.1875,2.4525) (2.4500,2.1603) (2.8875,1.9177) (3.7625,1.4522) (4.6375,1.0025) (5.5125,0.5651) (6.3875,0.1413) (6.8250,-0.0460) (7.2625,-0.1597)};
\end{scope}\draw (1.75,1.22) rectangle ++(1.75,1.18);
\draw (2.012,1.220) -- ++(0,2pt) node[below=2pt,font=\tiny] {\(0.30\)};
\draw (2.450,1.220) -- ++(0,2pt) node[below=2pt,font=\tiny] {\(0.35\)};
\draw (2.888,1.220) -- ++(0,2pt) node[below=2pt,font=\tiny] {\(0.40\)};
\draw (3.325,1.220) -- ++(0,2pt) node[below=2pt,font=\tiny] {\(0.45\)};
\draw (3.500,1.381) -- ++(-2pt,0) node[right=2pt,font=\tiny] {\(1.95\)};
\draw (3.500,1.649) -- ++(-2pt,0) node[right=2pt,font=\tiny] {\(2.00\)};
\draw (3.500,1.917) -- ++(-2pt,0) node[right=2pt,font=\tiny] {\(2.05\)};
\draw (3.500,2.185) -- ++(-2pt,0) node[right=2pt,font=\tiny] {\(2.10\)};
\end{scope}\end{tikzpicture}
  \caption{Left: the pion lake (white), excluded once the \(\rho\) is imposed, for a single
  map with \(N=10\) and \(14\) (blue, violet) and for five maps \(\rho_\mu\) (red,
  Section~\ref{sec:primal}). Right: the pion peninsula, the strip that remains with
  the measured scattering lengths; the dashed contour is the lake. It is computed with
  five maps. The inset zooms on the tip, with five maps
  (blue) and with a single one at \(N=20\) (red). Both plots
  repeat the computation of \cite{Guerrieri:2018uew} with \texttt{scone}.}
  \label{fig:s6-lake-peninsula}
\end{figure}

We know how to ask this question from Section~\ref{sec:sheets}: a resonance is a zero of
the partial-wave S-matrix at a complex energy. The \(\rho\) has spin one and isospin one,
and decays almost only into two pions, so we impose
\begin{equation}
  S_1^{(1)}(m_\rho^2)=0\,,
  \qquad
  m_\rho\simeq5.5+0.5\,i\,,
\end{equation}
two linear equations for the coefficients of the ansatz. The rest is the primal
problem of Section~\ref{sec:primal}. Fix the isoscalar
zero, \(f_0^{(0)}(z_0)=0\). Over all amplitudes that satisfy the bootstrap
constraints and contain the \(\rho\), find the largest and smallest possible
value of the isospin-two wave \(f_0^{(2)}\) at a trial point \(z\). A
second zero at \(z=z_2\) is possible only if this interval contains zero.
For some values of \(z_2\) every allowed amplitude has
\(f_0^{(2)}(z_2)<0\), and the second zero is impossible. Repeating the test
for each \(z_0\) carves an excluded region out of the \((z_0,z_2)\) plane,
the \emph{pion lake} \cite{Guerrieri:2018uew} shown on the left of
Figure~\ref{fig:s6-lake-peninsula}.\footnote{Islands, lakes,
peninsulas, kinks: whatever the S-matrix bootstrap's final contribution to
physics turns out to be, its contribution to cartography is already
secure.}

The lake says that the two Adler zeros cannot be chosen independently once
the amplitude must contain a resonance as strong as the \(\rho\). The
leading-order chiral values \((z_0,z_2)=(\tfrac12,2)\) lie inside the lake,
in the excluded region. The tree-level amplitude is too close to a weakly
coupled theory to coexist with a resonance as prominent as the physical
\(\rho\): the strong \(\rho\) forces the zeros to move.

Now give the amplitude also the three measured scattering lengths of
Table~\ref{tab:pion_threshold_data}. The allowed region shrinks to a thin strip, the
\emph{pion peninsula}, shown on the right of Figure~\ref{fig:s6-lake-peninsula}. It ends
at a tip, close to \(z_0\approx0.30\) and \(z_2\approx2.10\), beyond which our ansatz finds
no amplitude. At the tip the two shores meet, and a single amplitude is left. What does it
look like?

Two things come out that we did not put in. The slopes at threshold are
\(b_0^{(0)}\approx0.24\) and \(b_0^{(2)}\approx-0.083\), close to the measured ones. And the
scalar-isoscalar wave has a zero at \(\sqrt s\approx2.6+2.1\,i\): this is the \(\sigma\), which
the fit of Section~\ref{sec:bootstrap-fit} finds at \(3.0+2.1\,i\) \cite{Guerrieri:2024jkn}.

\begin{figure}[t!]
  \centering
\begin{tikzpicture}[>=Stealth,font=\small]
\begin{scope}[shift={(0,0)}]
\draw (0,0) rectangle (2.8,3.4);
\draw (0.436,0) -- ++(0,2pt) node[below=3pt,font=\scriptsize] {\(0.4\)};
\draw (1.164,0) -- ++(0,2pt) node[below=3pt,font=\scriptsize] {\(0.6\)};
\draw (1.891,0) -- ++(0,2pt) node[below=3pt,font=\scriptsize] {\(0.8\)};
\draw (2.618,0) -- ++(0,2pt) node[below=3pt,font=\scriptsize] {\(1.0\)};
\draw (0,0.000) -- ++(2pt,0) node[left=3pt,font=\scriptsize] {\(0^\circ\)};
\draw (0,1.133) -- ++(2pt,0) node[left=3pt,font=\scriptsize] {\(90^\circ\)};
\draw (0,2.267) -- ++(2pt,0) node[left=3pt,font=\scriptsize] {\(180^\circ\)};
\draw (0,3.400) -- ++(2pt,0) node[left=3pt,font=\scriptsize] {\(270^\circ\)};
\begin{scope}\clip (0,0) rectangle (2.8,3.4);
\draw[black!60] (0.022,0.010) -- (0.022,0.048); \fill[black!75] (0.022,0.029) circle (0.9pt);
\draw[black!60] (0.056,0.046) -- (0.056,0.069); \fill[black!75] (0.056,0.058) circle (0.9pt);
\draw[black!60] (0.090,0.067) -- (0.090,0.085); \fill[black!75] (0.090,0.076) circle (0.9pt);
\draw[black!60] (0.122,0.084) -- (0.122,0.100); \fill[black!75] (0.122,0.092) circle (0.9pt);
\draw[black!60] (0.153,0.098) -- (0.153,0.111); \fill[black!75] (0.153,0.105) circle (0.9pt);
\draw[black!60] (0.184,0.113) -- (0.184,0.126); \fill[black!75] (0.184,0.120) circle (0.9pt);
\draw[black!60] (0.219,0.142) -- (0.219,0.156); \fill[black!75] (0.219,0.149) circle (0.9pt);
\draw[black!60] (0.258,0.156) -- (0.258,0.168); \fill[black!75] (0.258,0.162) circle (0.9pt);
\draw[black!60] (0.307,0.190) -- (0.307,0.201); \fill[black!75] (0.307,0.195) circle (0.9pt);
\draw[black!60] (0.356,0.143) -- (0.356,0.310); \fill[black!75] (0.356,0.227) circle (0.9pt);
\draw[black!60] (0.400,0.219) -- (0.400,0.229); \fill[black!75] (0.400,0.224) circle (0.9pt);
\draw[black!60] (0.618,0.201) -- (0.618,0.411); \fill[black!75] (0.618,0.306) circle (0.9pt);
\draw[black!60] (0.753,0.385) -- (0.753,0.428); \fill[black!75] (0.753,0.407) circle (0.9pt);
\draw[black!60] (1.976,1.033) -- (1.976,1.184); \fill[black!75] (1.976,1.108) circle (0.9pt);
\draw[black!60] (2.050,1.070) -- (2.050,1.247); \fill[black!75] (2.050,1.159) circle (0.9pt);
\draw[black!60] (2.124,1.108) -- (2.124,1.259); \fill[black!75] (2.124,1.184) circle (0.9pt);
\draw[black!60] (2.198,1.033) -- (2.198,1.259); \fill[black!75] (2.198,1.146) circle (0.9pt);
\draw[black!60] (2.346,1.171) -- (2.346,1.322); \fill[black!75] (2.346,1.247) circle (0.9pt);
\draw[black!60] (2.353,1.196) -- (2.353,1.398); \fill[black!75] (2.353,1.297) circle (0.9pt);
\draw[black!60] (2.416,1.253) -- (2.416,1.580); \fill[black!75] (2.416,1.417) circle (0.9pt);
\draw[black!60] (2.438,1.272) -- (2.438,1.473); \fill[black!75] (2.438,1.373) circle (0.9pt);
\draw[black!60] (2.501,1.385) -- (2.501,1.788); \fill[black!75] (2.501,1.587) circle (0.9pt);
\draw[black!60] (2.549,1.511) -- (2.549,1.864); \fill[black!75] (2.549,1.687) circle (0.9pt);
\draw[black!60] (2.567,1.549) -- (2.567,2.002); \fill[black!75] (2.567,1.776) circle (0.9pt);
\draw[black!60] (2.646,2.481) -- (2.646,2.682); \fill[black!75] (2.646,2.581) circle (0.9pt);
\draw[black!60] (2.682,3.037) -- (2.682,3.139); \fill[black!75] (2.682,3.088) circle (0.9pt);
\draw[black!60] (2.722,2.550) -- (2.722,3.117); \fill[black!75] (2.722,2.833) circle (0.9pt);
\draw[black!60] (2.792,2.935) -- (2.792,3.241); \fill[black!75] (2.792,3.088) circle (0.9pt);
\draw[red!75!black,very thick] plot coordinates {(-0.000,0.012) (0.000,0.013) (0.000,0.013) (0.001,0.014) (0.001,0.015) (0.001,0.015) (0.002,0.016) (0.003,0.017) (0.003,0.018) (0.004,0.019) (0.005,0.020) (0.005,0.021) (0.006,0.022) (0.007,0.023) (0.007,0.023) (0.008,0.024) (0.009,0.025) (0.009,0.025) (0.010,0.026) (0.011,0.027) (0.012,0.028) (0.013,0.029) (0.014,0.030) (0.015,0.031) (0.016,0.032) (0.017,0.033) (0.018,0.034) (0.019,0.035) (0.021,0.036) (0.022,0.037) (0.023,0.038) (0.024,0.039) (0.025,0.040) (0.026,0.040) (0.027,0.041) (0.028,0.042) (0.030,0.043) (0.032,0.044) (0.032,0.045) (0.033,0.045) (0.036,0.047) (0.038,0.049) (0.038,0.049) (0.039,0.049) (0.041,0.050) (0.043,0.052) (0.045,0.053) (0.045,0.053) (0.048,0.055) (0.051,0.056) (0.052,0.057) (0.052,0.057) (0.054,0.058) (0.057,0.060) (0.058,0.060) (0.059,0.061) (0.062,0.063) (0.065,0.064) (0.067,0.065) (0.068,0.066) (0.069,0.067) (0.070,0.067) (0.072,0.069) (0.075,0.070) (0.078,0.071) (0.081,0.073) (0.083,0.074) (0.083,0.074) (0.085,0.075) (0.087,0.076) (0.090,0.078) (0.092,0.079) (0.096,0.081) (0.098,0.082) (0.100,0.083) (0.102,0.084) (0.104,0.085) (0.107,0.086) (0.109,0.087) (0.110,0.088) (0.112,0.089) (0.115,0.091) (0.121,0.093) (0.128,0.097) (0.133,0.100) (0.134,0.100) (0.136,0.101) (0.139,0.102) (0.144,0.105) (0.148,0.107) (0.153,0.109) (0.157,0.111) (0.159,0.112) (0.163,0.114) (0.169,0.117) (0.173,0.119) (0.179,0.121) (0.181,0.122) (0.185,0.124) (0.185,0.124) (0.191,0.127) (0.197,0.130) (0.201,0.132) (0.206,0.134) (0.210,0.136) (0.214,0.138) (0.221,0.141) (0.225,0.143) (0.230,0.145) (0.234,0.147) (0.235,0.148) (0.238,0.149) (0.242,0.150) (0.248,0.153) (0.253,0.155) (0.256,0.157) (0.261,0.159) (0.262,0.160) (0.267,0.162) (0.269,0.163) (0.275,0.166) (0.283,0.169) (0.286,0.171) (0.291,0.173) (0.298,0.176) (0.301,0.177) (0.305,0.179) (0.311,0.182) (0.312,0.182) (0.314,0.183) (0.317,0.185) (0.324,0.188) (0.330,0.191) (0.334,0.192) (0.337,0.194) (0.341,0.195) (0.347,0.198) (0.356,0.202) (0.362,0.205) (0.365,0.206) (0.369,0.208) (0.376,0.211) (0.383,0.214) (0.388,0.216) (0.391,0.218) (0.401,0.222) (0.406,0.225) (0.412,0.227) (0.413,0.228) (0.421,0.231) (0.427,0.234) (0.431,0.236) (0.438,0.239) (0.440,0.239) (0.446,0.242) (0.450,0.244) (0.457,0.247) (0.464,0.250) (0.465,0.250) (0.471,0.253) (0.478,0.256) (0.486,0.259) (0.489,0.261) (0.490,0.261) (0.493,0.262) (0.503,0.267) (0.515,0.272) (0.516,0.272) (0.523,0.275) (0.529,0.278) (0.539,0.282) (0.540,0.282) (0.549,0.286) (0.557,0.289) (0.565,0.293) (0.567,0.293) (0.584,0.301) (0.591,0.303) (0.599,0.307) (0.607,0.310) (0.616,0.313) (0.621,0.315) (0.635,0.321) (0.641,0.323) (0.646,0.325) (0.657,0.329) (0.667,0.333) (0.669,0.334) (0.680,0.338) (0.691,0.342) (0.692,0.343) (0.701,0.346) (0.718,0.352) (0.718,0.352) (0.736,0.359) (0.743,0.361) (0.748,0.363) (0.767,0.370) (0.768,0.370) (0.785,0.376) (0.794,0.379) (0.798,0.380) (0.808,0.384) (0.815,0.386) (0.819,0.388) (0.824,0.389) (0.835,0.393) (0.844,0.396) (0.848,0.397) (0.861,0.401) (0.870,0.404) (0.874,0.405) (0.886,0.409) (0.894,0.411) (0.895,0.412) (0.903,0.414) (0.921,0.419) (0.922,0.420) (0.945,0.426) (0.946,0.427) (0.958,0.430) (0.971,0.434) (0.971,0.434) (0.985,0.437) (0.997,0.440) (1.005,0.443) (1.022,0.447) (1.023,0.447) (1.037,0.451) (1.047,0.453) (1.055,0.455) (1.070,0.459) (1.073,0.459) (1.089,0.463) (1.098,0.465) (1.103,0.467) (1.122,0.471) (1.124,0.471) (1.143,0.475) (1.149,0.476) (1.153,0.477) (1.162,0.479) (1.173,0.481) (1.174,0.482) (1.186,0.484) (1.200,0.487) (1.201,0.487) (1.219,0.490) (1.225,0.491) (1.235,0.493) (1.247,0.495) (1.250,0.496) (1.259,0.497) (1.267,0.499) (1.276,0.500) (1.276,0.500) (1.288,0.502) (1.301,0.504) (1.313,0.506) (1.327,0.508) (1.344,0.511) (1.352,0.512) (1.368,0.514) (1.377,0.515) (1.385,0.516) (1.403,0.519) (1.404,0.519) (1.419,0.521) (1.428,0.522) (1.429,0.522) (1.439,0.523) (1.450,0.525) (1.453,0.525) (1.463,0.526) (1.479,0.528) (1.483,0.528) (1.501,0.530) (1.504,0.530) (1.513,0.531) (1.529,0.533) (1.530,0.533) (1.553,0.535) (1.555,0.535) (1.574,0.537) (1.580,0.537) (1.583,0.537) (1.602,0.539) (1.606,0.539) (1.629,0.541) (1.631,0.541) (1.646,0.542) (1.656,0.543) (1.657,0.543) (1.664,0.543) (1.682,0.544) (1.684,0.545) (1.707,0.546) (1.709,0.546) (1.730,0.547) (1.733,0.547) (1.745,0.548) (1.758,0.548) (1.760,0.548) (1.777,0.549) (1.783,0.549) (1.788,0.550) (1.808,0.550) (1.809,0.550) (1.829,0.551) (1.834,0.551) (1.851,0.552) (1.859,0.552) (1.871,0.552) (1.885,0.552) (1.895,0.553) (1.910,0.553) (1.919,0.553) (1.933,0.553) (1.936,0.553) (1.950,0.553) (1.961,0.554) (1.971,0.554) (1.986,0.554) (1.994,0.554) (2.010,0.554) (2.012,0.554) (2.027,0.554) (2.037,0.554) (2.045,0.554) (2.063,0.554) (2.073,0.554) (2.088,0.554) (2.100,0.553) (2.113,0.553) (2.128,0.553) (2.139,0.553) (2.153,0.553) (2.164,0.553) (2.167,0.553) (2.188,0.552) (2.189,0.552) (2.203,0.552) (2.215,0.552) (2.230,0.551) (2.240,0.551) (2.256,0.550) (2.264,0.550) (2.266,0.550) (2.280,0.550) (2.291,0.549) (2.298,0.549) (2.314,0.549) (2.316,0.549) (2.334,0.548) (2.342,0.548) (2.352,0.547) (2.367,0.547) (2.372,0.547) (2.392,0.546) (2.400,0.545) (2.418,0.545) (2.424,0.544) (2.440,0.544) (2.443,0.543) (2.459,0.543) (2.469,0.542) (2.478,0.542) (2.494,0.541) (2.497,0.541) (2.517,0.540) (2.519,0.540) (2.545,0.538) (2.548,0.538) (2.570,0.537) (2.578,0.537) (2.595,0.536) (2.601,0.535) (2.621,0.534) (2.627,0.534) (2.642,0.533) (2.646,0.533) (2.667,0.531) (2.672,0.531) (2.693,0.530) (2.697,0.529) (2.705,0.529) (2.715,0.528) (2.722,0.528) (2.743,0.526) (2.748,0.526) (2.770,0.525) (2.773,0.524) (2.781,0.524) (2.798,0.523) (2.801,0.522) (2.823,0.521) (2.824,0.521) (2.836,0.520) (2.849,0.519) (2.867,0.518) (2.875,0.517) (2.897,0.516) (2.900,0.515) (2.904,0.515)};
\end{scope}
\node[anchor=north west,font=\scriptsize] at (0.0,3.4) {\(I=0,\,\ell=0\)};
\node[font=\scriptsize] at (1.4,-0.72) {\(\sqrt s\) (GeV)};
\end{scope}
\begin{scope}[shift={(3.9,0)}]
\draw (0,0) rectangle (2.8,3.4);
\draw (0.436,0) -- ++(0,2pt) node[below=3pt,font=\scriptsize] {\(0.4\)};
\draw (1.164,0) -- ++(0,2pt) node[below=3pt,font=\scriptsize] {\(0.6\)};
\draw (1.891,0) -- ++(0,2pt) node[below=3pt,font=\scriptsize] {\(0.8\)};
\draw (2.618,0) -- ++(0,2pt) node[below=3pt,font=\scriptsize] {\(1.0\)};
\draw (0,0.000) -- ++(2pt,0) node[left=3pt,font=\scriptsize] {\(0^\circ\)};
\draw (0,0.850) -- ++(2pt,0) node[left=3pt,font=\scriptsize] {\(45^\circ\)};
\draw (0,1.700) -- ++(2pt,0) node[left=3pt,font=\scriptsize] {\(90^\circ\)};
\draw (0,2.550) -- ++(2pt,0) node[left=3pt,font=\scriptsize] {\(135^\circ\)};
\draw (0,3.400) -- ++(2pt,0) node[left=3pt,font=\scriptsize] {\(180^\circ\)};
\begin{scope}\clip (0,0) rectangle (2.8,3.4);
\draw[black!60] (0.831,0.162) -- (0.831,0.189); \fill[black!75] (0.831,0.176) circle (0.9pt);
\draw[black!60] (0.903,0.185) -- (0.903,0.208); \fill[black!75] (0.903,0.196) circle (0.9pt);
\draw[black!60] (0.976,0.176) -- (0.976,0.202); \fill[black!75] (0.976,0.189) circle (0.9pt);
\draw[black!60] (0.976,0.232) -- (0.976,0.263); \fill[black!75] (0.976,0.247) circle (0.9pt);
\draw[black!60] (1.048,0.242) -- (1.048,0.268); \fill[black!75] (1.048,0.255) circle (0.9pt);
\draw[black!60] (1.121,0.317) -- (1.121,0.348); \fill[black!75] (1.121,0.332) circle (0.9pt);
\draw[black!60] (1.193,0.351) -- (1.193,0.382); \fill[black!75] (1.193,0.366) circle (0.9pt);
\draw[black!60] (1.248,0.344) -- (1.248,0.374); \fill[black!75] (1.248,0.359) circle (0.9pt);
\draw[black!60] (1.266,0.380) -- (1.266,0.410); \fill[black!75] (1.266,0.395) circle (0.9pt);
\draw[black!60] (1.338,0.468) -- (1.338,0.495); \fill[black!75] (1.338,0.482) circle (0.9pt);
\draw[black!60] (1.393,0.548) -- (1.393,0.586); \fill[black!75] (1.393,0.567) circle (0.9pt);
\draw[black!60] (1.411,0.593) -- (1.411,0.620); \fill[black!75] (1.411,0.606) circle (0.9pt);
\draw[black!60] (1.483,0.699) -- (1.483,0.718); \fill[black!75] (1.483,0.708) circle (0.9pt);
\draw[black!60] (1.483,0.718) -- (1.483,0.756); \fill[black!75] (1.483,0.737) circle (0.9pt);
\draw[black!60] (1.556,0.854) -- (1.556,0.888); \fill[black!75] (1.556,0.871) circle (0.9pt);
\draw[black!60] (1.556,0.888) -- (1.556,0.926); \fill[black!75] (1.556,0.907) circle (0.9pt);
\draw[black!60] (1.628,1.067) -- (1.628,1.116); \fill[black!75] (1.628,1.092) circle (0.9pt);
\draw[black!60] (1.628,1.105) -- (1.628,1.162); \fill[black!75] (1.628,1.133) circle (0.9pt);
\draw[black!60] (1.683,1.294) -- (1.683,1.351); \fill[black!75] (1.683,1.322) circle (0.9pt);
\draw[black!60] (1.701,1.335) -- (1.701,1.422); \fill[black!75] (1.701,1.379) circle (0.9pt);
\draw[black!60] (1.719,1.424) -- (1.719,1.485); \fill[black!75] (1.719,1.454) circle (0.9pt);
\draw[black!60] (1.755,1.575) -- (1.755,1.636); \fill[black!75] (1.755,1.606) circle (0.9pt);
\draw[black!60] (1.791,1.708) -- (1.791,1.768); \fill[black!75] (1.791,1.738) circle (0.9pt);
\draw[black!60] (1.828,1.842) -- (1.828,1.898); \fill[black!75] (1.828,1.870) circle (0.9pt);
\draw[black!60] (1.846,2.104) -- (1.846,2.176); \fill[black!75] (1.846,2.140) circle (0.9pt);
\draw[black!60] (1.864,1.955) -- (1.864,2.012); \fill[black!75] (1.864,1.983) circle (0.9pt);
\draw[black!60] (1.918,2.127) -- (1.918,2.180); \fill[black!75] (1.918,2.153) circle (0.9pt);
\draw[black!60] (1.918,2.210) -- (1.918,2.252); \fill[black!75] (1.918,2.231) circle (0.9pt);
\draw[black!60] (1.991,2.320) -- (1.991,2.365); \fill[black!75] (1.991,2.342) circle (0.9pt);
\draw[black!60] (1.991,2.382) -- (1.991,2.408); \fill[black!75] (1.991,2.395) circle (0.9pt);
\draw[black!60] (2.063,2.454) -- (2.063,2.495); \fill[black!75] (2.063,2.474) circle (0.9pt);
\draw[black!60] (2.063,2.582) -- (2.063,2.624); \fill[black!75] (2.063,2.603) circle (0.9pt);
\draw[black!60] (2.136,2.550) -- (2.136,2.588); \fill[black!75] (2.136,2.569) circle (0.9pt);
\draw[black!60] (2.136,2.590) -- (2.136,2.631); \fill[black!75] (2.136,2.610) circle (0.9pt);
\draw[black!60] (2.208,2.667) -- (2.208,2.697); \fill[black!75] (2.208,2.682) circle (0.9pt);
\draw[black!60] (2.208,2.728) -- (2.208,2.758); \fill[black!75] (2.208,2.743) circle (0.9pt);
\draw[black!60] (2.281,2.724) -- (2.281,2.754); \fill[black!75] (2.281,2.739) circle (0.9pt);
\draw[black!60] (2.281,2.779) -- (2.281,2.816); \fill[black!75] (2.281,2.797) circle (0.9pt);
\draw[black!60] (2.371,2.816) -- (2.371,2.850); \fill[black!75] (2.371,2.833) circle (0.9pt);
\draw[black!60] (2.480,2.871) -- (2.480,2.909); \fill[black!75] (2.480,2.890) circle (0.9pt);
\draw[black!60] (2.607,2.924) -- (2.607,2.969); \fill[black!75] (2.607,2.947) circle (0.9pt);
\draw[black!60] (2.752,2.954) -- (2.752,3.015); \fill[black!75] (2.752,2.984) circle (0.9pt);
\draw[blue!70!black,very thick] plot coordinates {(-0.000,0.000) (0.000,0.000) (0.000,0.000) (0.001,0.000) (0.001,0.000) (0.001,0.000) (0.002,0.000) (0.003,0.000) (0.003,0.000) (0.004,0.000) (0.005,0.000) (0.005,0.000) (0.006,0.000) (0.007,0.000) (0.007,0.000) (0.008,0.000) (0.009,0.000) (0.009,0.000) (0.010,0.000) (0.011,0.000) (0.012,0.000) (0.013,0.000) (0.014,0.000) (0.015,0.000) (0.016,0.000) (0.017,0.000) (0.018,0.000) (0.019,0.000) (0.021,0.000) (0.022,0.000) (0.023,0.001) (0.024,0.001) (0.025,0.001) (0.026,0.001) (0.027,0.001) (0.028,0.001) (0.030,0.001) (0.032,0.001) (0.032,0.001) (0.033,0.001) (0.036,0.001) (0.038,0.001) (0.038,0.001) (0.039,0.001) (0.041,0.001) (0.043,0.001) (0.045,0.001) (0.045,0.001) (0.048,0.001) (0.051,0.002) (0.052,0.002) (0.052,0.002) (0.054,0.002) (0.057,0.002) (0.058,0.002) (0.059,0.002) (0.062,0.002) (0.065,0.002) (0.067,0.002) (0.068,0.002) (0.069,0.002) (0.070,0.002) (0.072,0.003) (0.075,0.003) (0.078,0.003) (0.081,0.003) (0.083,0.003) (0.083,0.003) (0.085,0.003) (0.087,0.003) (0.090,0.003) (0.092,0.004) (0.096,0.004) (0.098,0.004) (0.100,0.004) (0.102,0.004) (0.104,0.004) (0.107,0.004) (0.109,0.005) (0.110,0.005) (0.112,0.005) (0.115,0.005) (0.121,0.005) (0.128,0.006) (0.133,0.006) (0.134,0.006) (0.136,0.006) (0.139,0.007) (0.144,0.007) (0.148,0.007) (0.153,0.008) (0.157,0.008) (0.159,0.008) (0.163,0.008) (0.169,0.009) (0.173,0.009) (0.179,0.010) (0.181,0.010) (0.185,0.010) (0.185,0.010) (0.191,0.011) (0.197,0.011) (0.201,0.012) (0.206,0.012) (0.210,0.012) (0.214,0.013) (0.221,0.013) (0.225,0.014) (0.230,0.014) (0.234,0.015) (0.235,0.015) (0.238,0.015) (0.242,0.015) (0.248,0.016) (0.253,0.016) (0.256,0.017) (0.261,0.017) (0.262,0.017) (0.267,0.018) (0.269,0.018) (0.275,0.019) (0.283,0.020) (0.286,0.020) (0.291,0.021) (0.298,0.021) (0.301,0.022) (0.305,0.022) (0.311,0.023) (0.312,0.023) (0.314,0.023) (0.317,0.024) (0.324,0.024) (0.330,0.025) (0.334,0.026) (0.337,0.026) (0.341,0.026) (0.347,0.027) (0.356,0.028) (0.362,0.029) (0.365,0.030) (0.369,0.030) (0.376,0.031) (0.383,0.032) (0.388,0.033) (0.391,0.033) (0.401,0.035) (0.406,0.035) (0.412,0.036) (0.413,0.036) (0.421,0.037) (0.427,0.038) (0.431,0.039) (0.438,0.040) (0.440,0.040) (0.446,0.041) (0.450,0.042) (0.457,0.043) (0.464,0.044) (0.465,0.044) (0.471,0.045) (0.478,0.047) (0.486,0.048) (0.489,0.048) (0.490,0.048) (0.493,0.049) (0.503,0.051) (0.515,0.053) (0.516,0.053) (0.523,0.054) (0.529,0.056) (0.539,0.057) (0.540,0.058) (0.549,0.059) (0.557,0.061) (0.565,0.062) (0.567,0.063) (0.584,0.066) (0.591,0.068) (0.599,0.069) (0.607,0.071) (0.616,0.073) (0.621,0.074) (0.635,0.077) (0.641,0.079) (0.646,0.080) (0.657,0.083) (0.667,0.085) (0.669,0.085) (0.680,0.088) (0.691,0.091) (0.692,0.091) (0.701,0.093) (0.718,0.098) (0.718,0.098) (0.736,0.103) (0.743,0.105) (0.748,0.106) (0.767,0.112) (0.768,0.112) (0.785,0.117) (0.794,0.120) (0.798,0.121) (0.808,0.125) (0.815,0.127) (0.819,0.128) (0.824,0.130) (0.835,0.133) (0.844,0.137) (0.848,0.138) (0.861,0.143) (0.870,0.146) (0.874,0.147) (0.886,0.152) (0.894,0.155) (0.895,0.155) (0.903,0.159) (0.921,0.166) (0.922,0.166) (0.945,0.176) (0.946,0.176) (0.958,0.182) (0.971,0.188) (0.971,0.188) (0.985,0.194) (0.997,0.200) (1.005,0.204) (1.022,0.213) (1.023,0.214) (1.037,0.221) (1.047,0.227) (1.055,0.231) (1.070,0.240) (1.073,0.241) (1.089,0.251) (1.098,0.256) (1.103,0.260) (1.122,0.271) (1.124,0.273) (1.143,0.286) (1.149,0.290) (1.153,0.293) (1.162,0.299) (1.173,0.307) (1.174,0.308) (1.186,0.317) (1.200,0.328) (1.201,0.329) (1.219,0.344) (1.225,0.349) (1.235,0.358) (1.247,0.369) (1.250,0.372) (1.259,0.381) (1.267,0.389) (1.276,0.398) (1.276,0.398) (1.288,0.411) (1.301,0.426) (1.313,0.440) (1.327,0.457) (1.344,0.480) (1.352,0.491) (1.368,0.514) (1.377,0.528) (1.385,0.540) (1.403,0.569) (1.404,0.571) (1.419,0.597) (1.428,0.613) (1.429,0.614) (1.439,0.634) (1.450,0.655) (1.453,0.661) (1.463,0.680) (1.479,0.713) (1.483,0.722) (1.501,0.762) (1.504,0.769) (1.513,0.789) (1.529,0.827) (1.530,0.829) (1.553,0.888) (1.555,0.893) (1.574,0.944) (1.580,0.962) (1.583,0.968) (1.602,1.024) (1.606,1.035) (1.629,1.104) (1.631,1.112) (1.646,1.161) (1.656,1.194) (1.657,1.194) (1.664,1.219) (1.682,1.280) (1.684,1.287) (1.707,1.369) (1.709,1.377) (1.730,1.452) (1.733,1.461) (1.745,1.507) (1.758,1.556) (1.760,1.562) (1.777,1.625) (1.783,1.650) (1.788,1.668) (1.808,1.743) (1.809,1.745) (1.829,1.821) (1.834,1.838) (1.851,1.899) (1.859,1.928) (1.871,1.968) (1.885,2.015) (1.895,2.047) (1.910,2.099) (1.919,2.126) (1.933,2.169) (1.936,2.178) (1.950,2.220) (1.961,2.253) (1.971,2.283) (1.986,2.325) (1.994,2.346) (2.010,2.387) (2.012,2.392) (2.027,2.430) (2.037,2.456) (2.045,2.476) (2.063,2.516) (2.073,2.541) (2.088,2.573) (2.100,2.599) (2.113,2.626) (2.128,2.655) (2.139,2.677) (2.153,2.704) (2.164,2.724) (2.167,2.729) (2.188,2.765) (2.189,2.768) (2.203,2.792) (2.215,2.810) (2.230,2.834) (2.240,2.849) (2.256,2.871) (2.264,2.882) (2.266,2.885) (2.280,2.904) (2.291,2.918) (2.298,2.927) (2.314,2.946) (2.316,2.949) (2.334,2.969) (2.342,2.977) (2.352,2.987) (2.367,3.002) (2.372,3.007) (2.392,3.025) (2.400,3.032) (2.418,3.046) (2.424,3.051) (2.440,3.063) (2.443,3.065) (2.459,3.076) (2.469,3.082) (2.478,3.088) (2.494,3.097) (2.497,3.099) (2.517,3.110) (2.519,3.111) (2.545,3.124) (2.548,3.126) (2.570,3.136) (2.578,3.140) (2.595,3.148) (2.601,3.151) (2.621,3.160) (2.627,3.163) (2.642,3.170) (2.646,3.172) (2.667,3.182) (2.672,3.184) (2.693,3.195) (2.697,3.197) (2.705,3.202) (2.715,3.207) (2.722,3.211) (2.743,3.223) (2.748,3.225) (2.770,3.239) (2.773,3.240) (2.781,3.245) (2.798,3.256) (2.801,3.258) (2.823,3.272) (2.824,3.273) (2.836,3.281) (2.849,3.290) (2.867,3.303) (2.875,3.308) (2.897,3.324) (2.900,3.327) (2.904,3.330)};
\end{scope}
\node[anchor=north west,font=\scriptsize] at (0.0,3.4) {\(I=1,\,\ell=1\)};
\node[font=\scriptsize] at (1.4,-0.72) {\(\sqrt s\) (GeV)};
\end{scope}
\begin{scope}[shift={(7.8,0)}]
\draw (0,0) rectangle (2.8,3.4);
\draw (0.346,0) -- ++(0,2pt) node[below=3pt,font=\scriptsize] {\(0.4\)};
\draw (0.924,0) -- ++(0,2pt) node[below=3pt,font=\scriptsize] {\(0.6\)};
\draw (1.501,0) -- ++(0,2pt) node[below=3pt,font=\scriptsize] {\(0.8\)};
\draw (2.078,0) -- ++(0,2pt) node[below=3pt,font=\scriptsize] {\(1.0\)};
\draw (2.656,0) -- ++(0,2pt) node[below=3pt,font=\scriptsize] {\(1.2\)};
\draw (0,0.000) -- ++(2pt,0) node[left=3pt,font=\scriptsize] {\(-60^\circ\)};
\draw (0,1.133) -- ++(2pt,0) node[left=3pt,font=\scriptsize] {\(-40^\circ\)};
\draw (0,2.267) -- ++(2pt,0) node[left=3pt,font=\scriptsize] {\(-20^\circ\)};
\draw (0,3.400) -- ++(2pt,0) node[left=3pt,font=\scriptsize] {\(0^\circ\)};
\begin{scope}\clip (0,0) rectangle (2.8,3.4);
\draw[black!60] (0.002,3.344) -- (0.002,3.419); \fill[black!75] (0.002,3.382) circle (0.9pt);
\draw[black!60] (0.199,3.088) -- (0.199,3.283); \fill[black!75] (0.199,3.186) circle (0.9pt);
\draw[black!60] (0.346,3.097) -- (0.346,3.195); \fill[black!75] (0.346,3.146) circle (0.9pt);
\draw[black!60] (0.487,2.880) -- (0.487,3.011); \fill[black!75] (0.487,2.946) circle (0.9pt);
\draw[black!60] (0.622,2.928) -- (0.622,2.970); \fill[black!75] (0.622,2.949) circle (0.9pt);
\draw[black!60] (0.659,2.918) -- (0.659,3.066); \fill[black!75] (0.659,2.992) circle (0.9pt);
\draw[black!60] (0.775,2.696) -- (0.775,2.981); \fill[black!75] (0.775,2.838) circle (0.9pt);
\draw[black!60] (0.879,2.750) -- (0.879,2.806); \fill[black!75] (0.879,2.778) circle (0.9pt);
\draw[black!60] (0.918,2.720) -- (0.918,2.901); \fill[black!75] (0.918,2.811) circle (0.9pt);
\draw[black!60] (1.062,2.552) -- (1.062,2.728); \fill[black!75] (1.062,2.640) circle (0.9pt);
\draw[black!60] (1.149,2.459) -- (1.149,2.607); \fill[black!75] (1.149,2.533) circle (0.9pt);
\draw[black!60] (1.350,2.483) -- (1.350,2.664); \fill[black!75] (1.350,2.573) circle (0.9pt);
\draw[black!60] (1.379,2.204) -- (1.379,2.397); \fill[black!75] (1.379,2.301) circle (0.9pt);
\draw[black!60] (1.595,2.108) -- (1.595,2.346); \fill[black!75] (1.595,2.227) circle (0.9pt);
\draw[black!60] (1.638,2.387) -- (1.638,2.621); \fill[black!75] (1.638,2.504) circle (0.9pt);
\draw[black!60] (1.796,2.051) -- (1.796,2.323); \fill[black!75] (1.796,2.187) circle (0.9pt);
\draw[black!60] (1.926,2.118) -- (1.926,2.351); \fill[black!75] (1.926,2.234) circle (0.9pt);
\draw[black!60] (2.012,1.949) -- (2.012,2.210); \fill[black!75] (2.012,2.080) circle (0.9pt);
\draw[black!60] (2.213,1.978) -- (2.213,2.277); \fill[black!75] (2.213,2.127) circle (0.9pt);
\draw[black!60] (2.271,1.541) -- (2.271,1.847); \fill[black!75] (2.271,1.694) circle (0.9pt);
\draw[black!60] (2.501,1.916) -- (2.501,2.202); \fill[black!75] (2.501,2.059) circle (0.9pt);
\draw[black!60] (2.616,1.349) -- (2.616,1.893); \fill[black!75] (2.616,1.621) circle (0.9pt);
\draw[black!60] (2.789,1.705) -- (2.789,2.062); \fill[black!75] (2.789,1.884) circle (0.9pt);
\draw[green!40!black,very thick] plot coordinates {(-0.000,3.390) (0.000,3.389) (0.000,3.388) (0.000,3.388) (0.001,3.387) (0.001,3.387) (0.002,3.386) (0.002,3.385) (0.003,3.384) (0.003,3.383) (0.004,3.382) (0.004,3.381) (0.005,3.380) (0.006,3.380) (0.006,3.380) (0.006,3.379) (0.007,3.378) (0.007,3.378) (0.008,3.377) (0.008,3.376) (0.009,3.375) (0.010,3.374) (0.011,3.373) (0.012,3.372) (0.013,3.371) (0.013,3.370) (0.014,3.370) (0.015,3.369) (0.016,3.368) (0.017,3.367) (0.018,3.366) (0.019,3.365) (0.020,3.364) (0.021,3.363) (0.022,3.362) (0.022,3.362) (0.024,3.361) (0.025,3.359) (0.026,3.359) (0.027,3.358) (0.029,3.356) (0.030,3.355) (0.030,3.355) (0.031,3.355) (0.032,3.353) (0.034,3.352) (0.035,3.351) (0.036,3.350) (0.038,3.349) (0.040,3.347) (0.041,3.346) (0.042,3.346) (0.043,3.345) (0.045,3.343) (0.046,3.343) (0.047,3.342) (0.049,3.340) (0.052,3.338) (0.053,3.337) (0.054,3.336) (0.055,3.336) (0.056,3.335) (0.057,3.334) (0.059,3.332) (0.062,3.331) (0.064,3.329) (0.066,3.328) (0.066,3.328) (0.067,3.327) (0.069,3.325) (0.071,3.324) (0.073,3.322) (0.076,3.320) (0.078,3.319) (0.079,3.318) (0.081,3.316) (0.082,3.316) (0.085,3.314) (0.086,3.313) (0.087,3.312) (0.089,3.311) (0.092,3.309) (0.096,3.306) (0.101,3.302) (0.106,3.299) (0.106,3.298) (0.108,3.297) (0.110,3.295) (0.114,3.293) (0.117,3.290) (0.121,3.288) (0.125,3.285) (0.126,3.284) (0.129,3.282) (0.134,3.279) (0.138,3.276) (0.142,3.273) (0.144,3.271) (0.147,3.270) (0.147,3.269) (0.152,3.266) (0.156,3.263) (0.159,3.260) (0.164,3.257) (0.167,3.255) (0.170,3.253) (0.176,3.249) (0.179,3.246) (0.183,3.243) (0.186,3.241) (0.187,3.240) (0.189,3.239) (0.192,3.237) (0.197,3.233) (0.200,3.230) (0.203,3.229) (0.207,3.226) (0.208,3.225) (0.212,3.222) (0.213,3.221) (0.219,3.217) (0.224,3.213) (0.227,3.211) (0.231,3.208) (0.237,3.204) (0.239,3.202) (0.242,3.200) (0.246,3.197) (0.247,3.196) (0.249,3.194) (0.252,3.193) (0.257,3.189) (0.262,3.185) (0.265,3.183) (0.267,3.181) (0.271,3.179) (0.276,3.175) (0.282,3.170) (0.288,3.166) (0.289,3.164) (0.293,3.162) (0.298,3.158) (0.304,3.154) (0.308,3.151) (0.310,3.149) (0.318,3.143) (0.322,3.139) (0.327,3.136) (0.328,3.135) (0.334,3.131) (0.339,3.127) (0.342,3.124) (0.348,3.120) (0.349,3.119) (0.354,3.115) (0.357,3.113) (0.362,3.109) (0.368,3.104) (0.369,3.104) (0.374,3.100) (0.380,3.095) (0.386,3.091) (0.388,3.089) (0.389,3.089) (0.391,3.087) (0.399,3.080) (0.408,3.073) (0.409,3.073) (0.415,3.068) (0.420,3.064) (0.428,3.058) (0.429,3.057) (0.436,3.052) (0.442,3.047) (0.449,3.042) (0.450,3.041) (0.464,3.030) (0.469,3.026) (0.476,3.020) (0.482,3.015) (0.489,3.010) (0.493,3.007) (0.504,2.998) (0.509,2.994) (0.513,2.991) (0.522,2.984) (0.529,2.978) (0.531,2.976) (0.540,2.969) (0.549,2.963) (0.549,2.962) (0.556,2.956) (0.570,2.946) (0.570,2.945) (0.584,2.934) (0.590,2.929) (0.594,2.926) (0.609,2.914) (0.610,2.913) (0.623,2.902) (0.630,2.897) (0.633,2.894) (0.642,2.887) (0.647,2.883) (0.650,2.881) (0.654,2.877) (0.663,2.870) (0.670,2.864) (0.673,2.862) (0.683,2.854) (0.690,2.848) (0.694,2.845) (0.703,2.838) (0.709,2.832) (0.711,2.831) (0.717,2.826) (0.731,2.815) (0.732,2.814) (0.750,2.799) (0.751,2.798) (0.761,2.790) (0.771,2.782) (0.771,2.782) (0.782,2.773) (0.791,2.765) (0.797,2.760) (0.811,2.749) (0.812,2.748) (0.823,2.739) (0.831,2.732) (0.837,2.727) (0.850,2.717) (0.852,2.715) (0.864,2.705) (0.872,2.699) (0.876,2.695) (0.890,2.683) (0.892,2.682) (0.908,2.669) (0.912,2.665) (0.915,2.663) (0.922,2.657) (0.931,2.650) (0.932,2.649) (0.942,2.641) (0.952,2.632) (0.953,2.631) (0.968,2.619) (0.972,2.615) (0.980,2.609) (0.990,2.601) (0.993,2.599) (1.000,2.593) (1.006,2.587) (1.013,2.582) (1.013,2.582) (1.023,2.574) (1.033,2.565) (1.042,2.557) (1.053,2.548) (1.067,2.536) (1.073,2.532) (1.086,2.521) (1.093,2.515) (1.099,2.510) (1.114,2.498) (1.115,2.497) (1.127,2.487) (1.134,2.481) (1.134,2.481) (1.142,2.474) (1.151,2.466) (1.154,2.464) (1.161,2.458) (1.174,2.448) (1.177,2.445) (1.192,2.433) (1.194,2.431) (1.201,2.425) (1.213,2.415) (1.214,2.414) (1.233,2.398) (1.234,2.397) (1.249,2.385) (1.255,2.380) (1.256,2.379) (1.272,2.366) (1.275,2.364) (1.293,2.348) (1.295,2.347) (1.307,2.337) (1.315,2.330) (1.315,2.330) (1.321,2.325) (1.335,2.313) (1.337,2.312) (1.355,2.296) (1.357,2.295) (1.373,2.281) (1.375,2.280) (1.385,2.271) (1.396,2.263) (1.397,2.262) (1.410,2.250) (1.416,2.246) (1.419,2.243) (1.435,2.230) (1.436,2.229) (1.452,2.216) (1.456,2.212) (1.469,2.201) (1.476,2.196) (1.485,2.188) (1.496,2.179) (1.504,2.173) (1.516,2.162) (1.523,2.156) (1.534,2.147) (1.537,2.145) (1.548,2.136) (1.557,2.129) (1.565,2.122) (1.577,2.112) (1.583,2.107) (1.595,2.097) (1.597,2.095) (1.609,2.085) (1.617,2.079) (1.624,2.073) (1.637,2.062) (1.646,2.055) (1.657,2.045) (1.667,2.037) (1.678,2.028) (1.689,2.019) (1.698,2.012) (1.709,2.002) (1.718,1.995) (1.720,1.993) (1.736,1.980) (1.738,1.978) (1.749,1.969) (1.758,1.962) (1.770,1.952) (1.778,1.945) (1.791,1.935) (1.797,1.930) (1.798,1.929) (1.810,1.919) (1.819,1.912) (1.825,1.907) (1.837,1.897) (1.839,1.895) (1.853,1.884) (1.859,1.879) (1.867,1.872) (1.879,1.862) (1.883,1.859) (1.899,1.846) (1.905,1.841) (1.919,1.829) (1.924,1.825) (1.937,1.815) (1.939,1.813) (1.952,1.803) (1.960,1.796) (1.967,1.790) (1.980,1.780) (1.982,1.777) (1.998,1.765) (2.000,1.763) (2.020,1.747) (2.023,1.745) (2.040,1.730) (2.047,1.725) (2.060,1.714) (2.065,1.710) (2.080,1.697) (2.085,1.694) (2.097,1.684) (2.101,1.681) (2.117,1.668) (2.121,1.665) (2.138,1.651) (2.141,1.648) (2.148,1.643) (2.155,1.636) (2.161,1.632) (2.177,1.619) (2.181,1.616) (2.199,1.601) (2.201,1.599) (2.208,1.594) (2.221,1.583) (2.223,1.581) (2.241,1.567) (2.242,1.567) (2.252,1.559) (2.262,1.550) (2.275,1.539) (2.282,1.534) (2.299,1.520) (2.302,1.518) (2.305,1.515) (2.312,1.510) (2.322,1.502) (2.332,1.494) (2.342,1.485) (2.353,1.477) (2.360,1.471) (2.362,1.469) (2.372,1.462) (2.383,1.453) (2.390,1.447) (2.403,1.437) (2.406,1.434) (2.416,1.426) (2.423,1.421) (2.443,1.405) (2.443,1.405) (2.463,1.389) (2.472,1.381) (2.482,1.373) (2.483,1.372) (2.503,1.356) (2.507,1.354) (2.524,1.340) (2.532,1.333) (2.544,1.324) (2.546,1.323) (2.560,1.311) (2.564,1.308) (2.572,1.302) (2.581,1.294) (2.584,1.292) (2.592,1.286) (2.604,1.276) (2.621,1.263) (2.624,1.260) (2.644,1.244) (2.653,1.238) (2.665,1.228) (2.666,1.227) (2.685,1.213) (2.688,1.210) (2.705,1.197) (2.717,1.187) (2.725,1.181) (2.731,1.176) (2.745,1.165) (2.751,1.160) (2.765,1.149) (2.781,1.137) (2.785,1.133) (2.806,1.117) (2.806,1.117) (2.823,1.104) (2.826,1.102) (2.846,1.086) (2.846,1.086) (2.866,1.070) (2.866,1.070) (2.882,1.058) (2.886,1.054)};
\end{scope}
\node[anchor=north east,font=\scriptsize] at (2.8,3.4) {\(I=2,\,\ell=0\)};
\node[font=\scriptsize] at (1.4,-0.72) {\(\sqrt s\) (GeV)};
\end{scope}
\begin{scope}[shift={(11.7,0)}]
\draw (0,0) rectangle (2.8,3.4);
\draw (0.365,0) -- ++(0,2pt) node[below=3pt,font=\scriptsize] {\(0.4\)};
\draw (0.974,0) -- ++(0,2pt) node[below=3pt,font=\scriptsize] {\(0.6\)};
\draw (1.583,0) -- ++(0,2pt) node[below=3pt,font=\scriptsize] {\(0.8\)};
\draw (2.191,0) -- ++(0,2pt) node[below=3pt,font=\scriptsize] {\(1.0\)};
\draw (0,0.000) -- ++(2pt,0) node[left=3pt,font=\scriptsize] {\(0^\circ\)};
\draw (0,0.850) -- ++(2pt,0) node[left=3pt,font=\scriptsize] {\(15^\circ\)};
\draw (0,1.700) -- ++(2pt,0) node[left=3pt,font=\scriptsize] {\(30^\circ\)};
\draw (0,2.550) -- ++(2pt,0) node[left=3pt,font=\scriptsize] {\(45^\circ\)};
\draw (0,3.400) -- ++(2pt,0) node[left=3pt,font=\scriptsize] {\(60^\circ\)};
\begin{scope}\clip (0,0) rectangle (2.8,3.4);
\draw[black!60] (0.695,0.015) -- (0.695,0.019); \fill[black!75] (0.695,0.017) circle (0.9pt);
\draw[black!60] (0.756,0.020) -- (0.756,0.025); \fill[black!75] (0.756,0.023) circle (0.9pt);
\draw[black!60] (0.817,0.026) -- (0.817,0.031); \fill[black!75] (0.817,0.028) circle (0.9pt);
\draw[black!60] (0.877,0.031) -- (0.877,0.037); \fill[black!75] (0.877,0.034) circle (0.9pt);
\draw[black!60] (0.938,0.041) -- (0.938,0.050); \fill[black!75] (0.938,0.045) circle (0.9pt);
\draw[black!60] (0.999,0.051) -- (0.999,0.062); \fill[black!75] (0.999,0.057) circle (0.9pt);
\draw[black!60] (1.059,0.056) -- (1.059,0.069); \fill[black!75] (1.059,0.062) circle (0.9pt);
\draw[black!60] (1.120,0.066) -- (1.120,0.081); \fill[black!75] (1.120,0.074) circle (0.9pt);
\draw[black!60] (1.181,0.077) -- (1.181,0.093); \fill[black!75] (1.181,0.085) circle (0.9pt);
\draw[black!60] (1.241,0.092) -- (1.241,0.112); \fill[black!75] (1.241,0.102) circle (0.9pt);
\draw[black!60] (1.302,0.102) -- (1.302,0.125); \fill[black!75] (1.302,0.113) circle (0.9pt);
\draw[black!60] (1.363,0.117) -- (1.363,0.143); \fill[black!75] (1.363,0.130) circle (0.9pt);
\draw[black!60] (1.423,0.138) -- (1.423,0.168); \fill[black!75] (1.423,0.153) circle (0.9pt);
\draw[black!60] (1.484,0.153) -- (1.484,0.187); \fill[black!75] (1.484,0.170) circle (0.9pt);
\draw[black!60] (1.545,0.173) -- (1.545,0.212); \fill[black!75] (1.545,0.193) circle (0.9pt);
\draw[black!60] (1.605,0.194) -- (1.605,0.237); \fill[black!75] (1.605,0.215) circle (0.9pt);
\draw[black!60] (1.666,0.219) -- (1.666,0.268); \fill[black!75] (1.666,0.244) circle (0.9pt);
\draw[black!60] (1.727,0.245) -- (1.727,0.299); \fill[black!75] (1.727,0.272) circle (0.9pt);
\draw[black!60] (1.788,0.270) -- (1.788,0.330); \fill[black!75] (1.788,0.300) circle (0.9pt);
\draw[black!60] (1.848,0.301) -- (1.848,0.368); \fill[black!75] (1.848,0.334) circle (0.9pt);
\draw[black!60] (1.909,0.193) -- (1.909,0.306); \fill[black!75] (1.909,0.249) circle (0.9pt);
\draw[black!60] (1.909,0.331) -- (1.909,0.405); \fill[black!75] (1.909,0.368) circle (0.9pt);
\draw[black!60] (1.970,0.367) -- (1.970,0.449); \fill[black!75] (1.970,0.408) circle (0.9pt);
\draw[black!60] (1.985,0.295) -- (1.985,0.431); \fill[black!75] (1.985,0.363) circle (0.9pt);
\draw[black!60] (2.030,0.398) -- (2.030,0.486); \fill[black!75] (2.030,0.442) circle (0.9pt);
\draw[black!60] (2.076,0.425) -- (2.076,0.584); \fill[black!75] (2.076,0.504) circle (0.9pt);
\draw[black!60] (2.091,0.439) -- (2.091,0.536); \fill[black!75] (2.091,0.487) circle (0.9pt);
\draw[black!60] (2.182,0.567) -- (2.182,0.793); \fill[black!75] (2.182,0.680) circle (0.9pt);
\draw[black!60] (2.303,0.935) -- (2.303,1.218); \fill[black!75] (2.303,1.077) circle (0.9pt);
\draw[black!60] (2.410,1.303) -- (2.410,1.757); \fill[black!75] (2.410,1.530) circle (0.9pt);
\draw[black!60] (2.501,1.700) -- (2.501,2.153); \fill[black!75] (2.501,1.927) circle (0.9pt);
\draw[black!60] (2.592,1.983) -- (2.592,2.550); \fill[black!75] (2.592,2.267) circle (0.9pt);
\draw[black!60] (2.637,2.097) -- (2.637,2.890); \fill[black!75] (2.637,2.493) circle (0.9pt);
\draw[violet!80!black,very thick] plot coordinates {(-0.000,0.000) (0.000,0.000) (0.000,0.000) (0.001,0.000) (0.001,0.000) (0.001,0.000) (0.002,0.000) (0.002,0.000) (0.003,0.000) (0.004,0.000) (0.004,0.000) (0.005,0.000) (0.005,0.000) (0.006,0.000) (0.006,0.000) (0.007,0.000) (0.007,0.000) (0.008,0.000) (0.008,0.000) (0.009,0.000) (0.010,0.000) (0.011,0.000) (0.011,0.000) (0.013,0.000) (0.014,0.000) (0.014,0.000) (0.015,0.000) (0.016,0.000) (0.017,0.000) (0.018,0.000) (0.019,0.000) (0.020,0.000) (0.021,0.000) (0.022,0.000) (0.023,0.000) (0.024,0.000) (0.025,0.000) (0.027,0.000) (0.027,0.000) (0.028,0.000) (0.031,0.000) (0.032,0.000) (0.032,0.000) (0.032,0.000) (0.034,0.000) (0.036,0.000) (0.037,0.000) (0.038,0.000) (0.040,0.000) (0.043,0.000) (0.043,0.000) (0.044,0.000) (0.045,0.000) (0.047,0.000) (0.048,0.000) (0.050,0.000) (0.052,0.000) (0.054,0.000) (0.056,0.000) (0.057,0.000) (0.058,0.000) (0.059,0.000) (0.060,0.000) (0.063,0.000) (0.065,0.000) (0.067,0.000) (0.069,0.000) (0.070,0.000) (0.071,0.000) (0.073,0.000) (0.075,0.000) (0.077,0.000) (0.080,0.000) (0.082,0.000) (0.084,0.000) (0.086,0.000) (0.087,0.000) (0.089,0.000) (0.091,0.000) (0.092,0.000) (0.094,0.000) (0.097,0.000) (0.101,0.000) (0.107,0.000) (0.112,0.000) (0.112,0.000) (0.114,0.000) (0.116,0.000) (0.120,0.000) (0.124,0.000) (0.128,0.000) (0.131,0.000) (0.133,0.000) (0.136,0.000) (0.141,0.000) (0.145,0.000) (0.149,0.000) (0.152,0.000) (0.155,0.000) (0.155,0.000) (0.160,0.000) (0.165,0.000) (0.168,0.001) (0.173,0.001) (0.176,0.001) (0.179,0.001) (0.185,0.001) (0.189,0.001) (0.193,0.001) (0.196,0.001) (0.197,0.001) (0.199,0.001) (0.202,0.001) (0.207,0.001) (0.211,0.001) (0.214,0.001) (0.218,0.001) (0.219,0.001) (0.223,0.001) (0.225,0.001) (0.230,0.001) (0.237,0.001) (0.240,0.001) (0.243,0.001) (0.250,0.001) (0.252,0.001) (0.255,0.001) (0.260,0.002) (0.261,0.002) (0.263,0.002) (0.265,0.002) (0.271,0.002) (0.276,0.002) (0.279,0.002) (0.282,0.002) (0.285,0.002) (0.291,0.002) (0.298,0.002) (0.303,0.002) (0.305,0.002) (0.309,0.002) (0.314,0.003) (0.320,0.003) (0.324,0.003) (0.327,0.003) (0.335,0.003) (0.340,0.003) (0.345,0.003) (0.346,0.003) (0.352,0.003) (0.357,0.003) (0.361,0.004) (0.367,0.004) (0.368,0.004) (0.373,0.004) (0.377,0.004) (0.382,0.004) (0.388,0.004) (0.389,0.004) (0.394,0.004) (0.400,0.005) (0.406,0.005) (0.409,0.005) (0.410,0.005) (0.413,0.005) (0.421,0.005) (0.431,0.006) (0.431,0.006) (0.437,0.006) (0.443,0.006) (0.451,0.006) (0.452,0.006) (0.460,0.007) (0.466,0.007) (0.473,0.007) (0.475,0.007) (0.489,0.008) (0.494,0.008) (0.502,0.008) (0.508,0.009) (0.516,0.009) (0.520,0.009) (0.531,0.010) (0.537,0.010) (0.541,0.010) (0.550,0.010) (0.558,0.011) (0.560,0.011) (0.569,0.011) (0.578,0.012) (0.579,0.012) (0.587,0.012) (0.601,0.013) (0.601,0.013) (0.616,0.014) (0.622,0.014) (0.626,0.015) (0.642,0.016) (0.643,0.016) (0.657,0.017) (0.664,0.017) (0.668,0.017) (0.677,0.018) (0.682,0.018) (0.686,0.018) (0.690,0.019) (0.699,0.019) (0.707,0.020) (0.709,0.020) (0.721,0.021) (0.728,0.022) (0.731,0.022) (0.741,0.023) (0.748,0.023) (0.749,0.023) (0.756,0.024) (0.770,0.025) (0.771,0.025) (0.791,0.027) (0.792,0.027) (0.802,0.028) (0.813,0.029) (0.813,0.029) (0.824,0.030) (0.834,0.031) (0.841,0.031) (0.855,0.033) (0.856,0.033) (0.868,0.034) (0.877,0.035) (0.883,0.036) (0.896,0.037) (0.898,0.037) (0.911,0.039) (0.919,0.040) (0.924,0.040) (0.939,0.042) (0.940,0.042) (0.957,0.044) (0.962,0.045) (0.965,0.045) (0.972,0.046) (0.982,0.047) (0.983,0.048) (0.993,0.049) (1.004,0.050) (1.005,0.050) (1.020,0.052) (1.025,0.053) (1.033,0.054) (1.044,0.056) (1.047,0.056) (1.054,0.057) (1.061,0.058) (1.068,0.059) (1.068,0.059) (1.078,0.061) (1.089,0.062) (1.099,0.064) (1.110,0.066) (1.125,0.068) (1.132,0.069) (1.145,0.071) (1.153,0.073) (1.159,0.074) (1.174,0.076) (1.175,0.076) (1.188,0.079) (1.195,0.080) (1.196,0.080) (1.205,0.082) (1.214,0.083) (1.216,0.084) (1.224,0.085) (1.238,0.088) (1.241,0.088) (1.256,0.091) (1.259,0.092) (1.266,0.093) (1.279,0.096) (1.280,0.096) (1.300,0.100) (1.301,0.100) (1.317,0.104) (1.323,0.105) (1.325,0.105) (1.341,0.109) (1.344,0.109) (1.363,0.114) (1.365,0.114) (1.378,0.117) (1.386,0.119) (1.386,0.119) (1.393,0.120) (1.408,0.124) (1.409,0.124) (1.429,0.129) (1.431,0.129) (1.448,0.134) (1.450,0.134) (1.460,0.137) (1.471,0.140) (1.473,0.140) (1.487,0.144) (1.493,0.145) (1.497,0.146) (1.513,0.150) (1.514,0.151) (1.531,0.155) (1.535,0.156) (1.549,0.160) (1.556,0.162) (1.566,0.165) (1.578,0.168) (1.586,0.171) (1.599,0.174) (1.606,0.176) (1.618,0.180) (1.620,0.181) (1.632,0.184) (1.641,0.187) (1.650,0.190) (1.663,0.194) (1.669,0.196) (1.682,0.200) (1.684,0.200) (1.696,0.204) (1.705,0.207) (1.712,0.209) (1.726,0.214) (1.735,0.217) (1.747,0.221) (1.758,0.224) (1.769,0.228) (1.781,0.232) (1.790,0.236) (1.802,0.240) (1.811,0.243) (1.813,0.244) (1.831,0.250) (1.832,0.251) (1.844,0.255) (1.854,0.258) (1.867,0.263) (1.875,0.266) (1.888,0.271) (1.895,0.274) (1.896,0.274) (1.908,0.279) (1.917,0.282) (1.924,0.285) (1.936,0.290) (1.939,0.291) (1.954,0.297) (1.960,0.299) (1.969,0.303) (1.981,0.308) (1.986,0.310) (2.002,0.317) (2.009,0.319) (2.024,0.325) (2.028,0.327) (2.042,0.333) (2.045,0.334) (2.058,0.340) (2.066,0.343) (2.074,0.347) (2.087,0.353) (2.090,0.354) (2.106,0.361) (2.109,0.362) (2.130,0.372) (2.133,0.373) (2.151,0.381) (2.158,0.384) (2.172,0.391) (2.177,0.393) (2.193,0.401) (2.198,0.403) (2.211,0.409) (2.215,0.411) (2.232,0.419) (2.236,0.421) (2.254,0.430) (2.257,0.431) (2.264,0.435) (2.273,0.439) (2.278,0.442) (2.296,0.450) (2.300,0.452) (2.319,0.462) (2.321,0.463) (2.328,0.466) (2.342,0.473) (2.344,0.475) (2.363,0.484) (2.363,0.484) (2.374,0.490) (2.385,0.495) (2.399,0.503) (2.406,0.506) (2.424,0.516) (2.427,0.518) (2.431,0.519) (2.437,0.523) (2.448,0.529) (2.459,0.534) (2.470,0.540) (2.481,0.546) (2.488,0.551) (2.491,0.552) (2.501,0.557) (2.512,0.563) (2.520,0.568) (2.533,0.575) (2.537,0.577) (2.548,0.583) (2.555,0.587) (2.576,0.599) (2.576,0.599) (2.597,0.611) (2.606,0.616) (2.617,0.622) (2.618,0.623) (2.640,0.635) (2.643,0.637) (2.661,0.647) (2.670,0.653) (2.682,0.660) (2.684,0.661) (2.700,0.670) (2.703,0.672) (2.711,0.677) (2.722,0.683) (2.724,0.685) (2.733,0.690) (2.746,0.697) (2.764,0.708) (2.767,0.710) (2.788,0.723) (2.797,0.728) (2.809,0.735) (2.811,0.736) (2.831,0.748) (2.835,0.750) (2.852,0.761) (2.864,0.769) (2.873,0.774) (2.879,0.778)};
\end{scope}
\node[anchor=north west,font=\scriptsize] at (0.0,3.4) {\(I=0,\,\ell=2\)};
\node[font=\scriptsize] at (1.4,-0.72) {\(\sqrt s\) (GeV)};
\end{scope}
\end{tikzpicture}
  \caption{Phase shifts of the amplitude at the tip of the peninsula, \(z_0=0.30\),
  against the experimental and lattice data compiled in \cite{Guerrieri:2024jkn}. The input is the zero of the \(\rho\), the
  three scattering lengths and \(z_0\). No phase shift is fitted.}
  \label{fig:s6-tip-phases}
\end{figure}
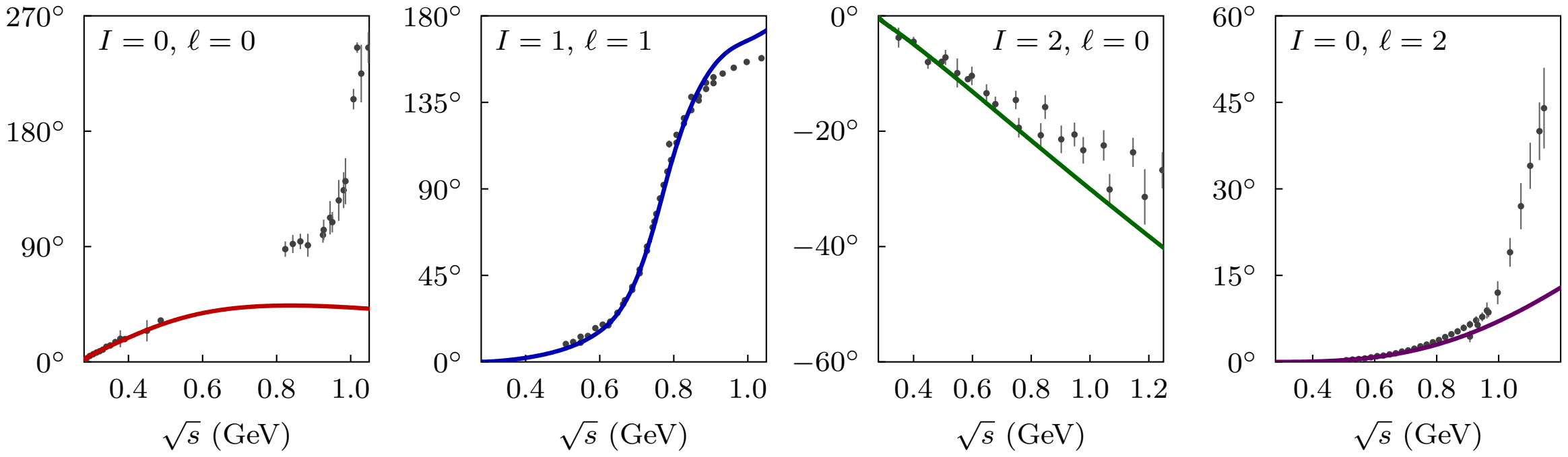

Figure~\ref{fig:s6-tip-phases} compares its phase shifts with the data. The \(P\)-wave follows
them through the \(\rho\), which we imposed. The
D-wave, for which we gave no input, is right up to \(1\)~GeV, where the data start to rise
towards the \(f_2(1270)\). The isospin-two wave is right up to \(0.7\)~GeV, and then too
repulsive. The isoscalar wave is right up to \(0.5\)~GeV, and then stops growing, while the
data go on to the \(f_0(980)\). The tip is not QCD, but it is close to it at low energy,
and the comparison tells us what is missing: the \(f_0\) and the \(f_2\).

The tip was at \(z_0\approx0.36\) in \cite{Guerrieri:2018uew}, which used a single map with \(N\) up to \(20\). With
that ansatz the tip still moves as \(N\) grows, and the \(\rho\) is not well resolved: at its peak we find
\(|S_1^{(1)}|\approx0.4\), while the physical \(\rho\) is elastic. With five maps
\(|S_1^{(1)}|\approx0.8\), and the tip moves to smaller \(z_0\). We have not checked how far it goes with a larger
ansatz.

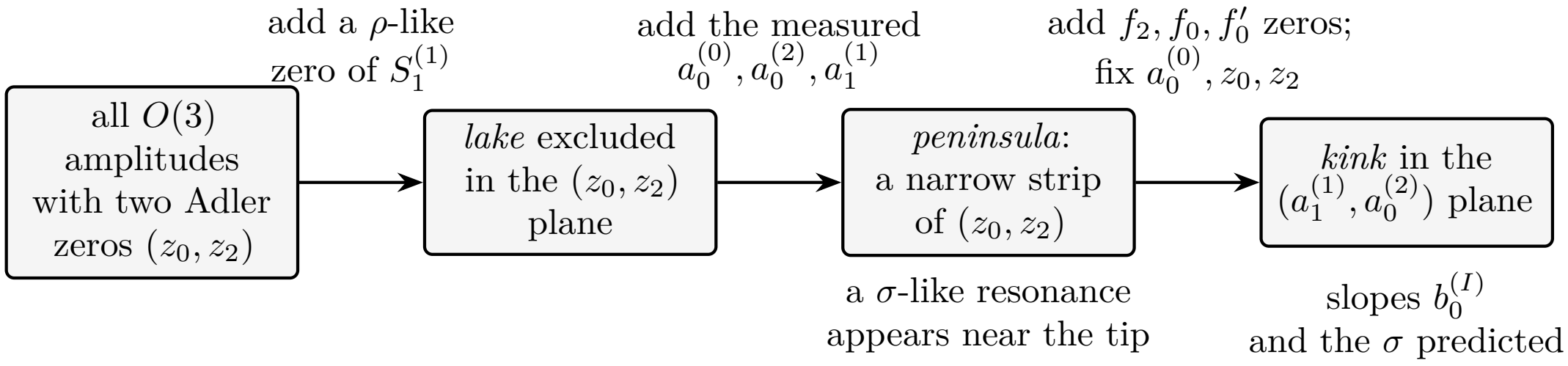
\begin{figure}[t!]
  \centering
  \begin{tikzpicture}[scale=0.92,transform shape,>=Stealth,
      st/.style={draw,thick,rounded corners=2pt,align=center,font=\small,minimum height=1.25cm,text width=2.6cm,fill=gray!8},
      inp/.style={font=\small,align=center,text width=3.6cm}]
    \node[st] (a) at (0,0) {all \(O(3)\) amplitudes\\with two Adler zeros \((z_0,z_2)\)};
    \node[st] (b) at (4.1,0) {\emph{lake} excluded\\in the \((z_0,z_2)\) plane};
    \node[st] (c) at (8.2,0) {\emph{peninsula}:\\a narrow strip of \((z_0,z_2)\)};
    \node[st] (d) at (12.3,0) {\emph{kink} in the\\\((a_1^{(1)},a_0^{(2)})\) plane};
    \draw[->,thick] (a) -- (b); \draw[->,thick] (b) -- (c); \draw[->,thick] (c) -- (d);
    \node[inp] at (2.05,1.3) {add a \(\rho\)-like\\zero of \(S_1^{(1)}\)};
    \node[inp] at (6.15,1.3) {add the measured\\\(a_0^{(0)},a_0^{(2)},a_1^{(1)}\)};
    \node[inp] at (10.25,1.3) {add \(f_2,f_0,f_0'\) zeros;\\fix \(a_0^{(0)},z_0,z_2\)};
    \node[inp,text width=3.6cm] at (8.2,-1.3) {a \(\sigma\)-like resonance\\appears near the tip};
    \node[inp,text width=3.6cm] at (12.3,-1.3) {slopes \(b_0^{(I)}\)\\and the \(\sigma\) predicted};
  \end{tikzpicture}
  \caption{From all consistent pion amplitudes to one that looks like QCD
  \cite{Guerrieri:2018uew,Guerrieri:2024jkn}. Each arrow adds the physical input written
  above it; below each box is what comes out without being put in.}
  \label{fig:s6-selection-chain}
\end{figure}

The next step \cite{Guerrieri:2024jkn} is to give the amplitude the missing
resonances. Besides the \(\rho\), impose the zeros of the \(f_2\), the \(f_0\) and the
\(f_0'\) at complex positions that mimic the physical resonances, and fix
a point of the peninsula, \(a_0^{(0)}=0.22\),
\(z_0=0.36\) and \(z_2=2.04\). Then map the allowed region of the two
remaining scattering lengths, \((a_1^{(1)},a_0^{(2)})\). As for the scalar
island, the boundary is traced by maximizing a linear combination,
\begin{equation}
  \mathrm{Obj}_{\theta}
  =
  a_1^{(1)}\cos\theta
  +
  a_0^{(2)}\sin\theta\,,
  \label{eq:kink-objective}
\end{equation}
for all angles \(\theta\). The boundary develops a sharp kink, at
\((a_1^{(1)},a_0^{(2)})\approx(0.038,-0.044)\), on top of the measured
values of Table~\ref{tab:pion_threshold_data}.
Figure~\ref{fig:s6-selection-chain} summarizes the steps.

\begin{figure}[tb]
  \centering
  \includegraphics[width=0.66\linewidth]{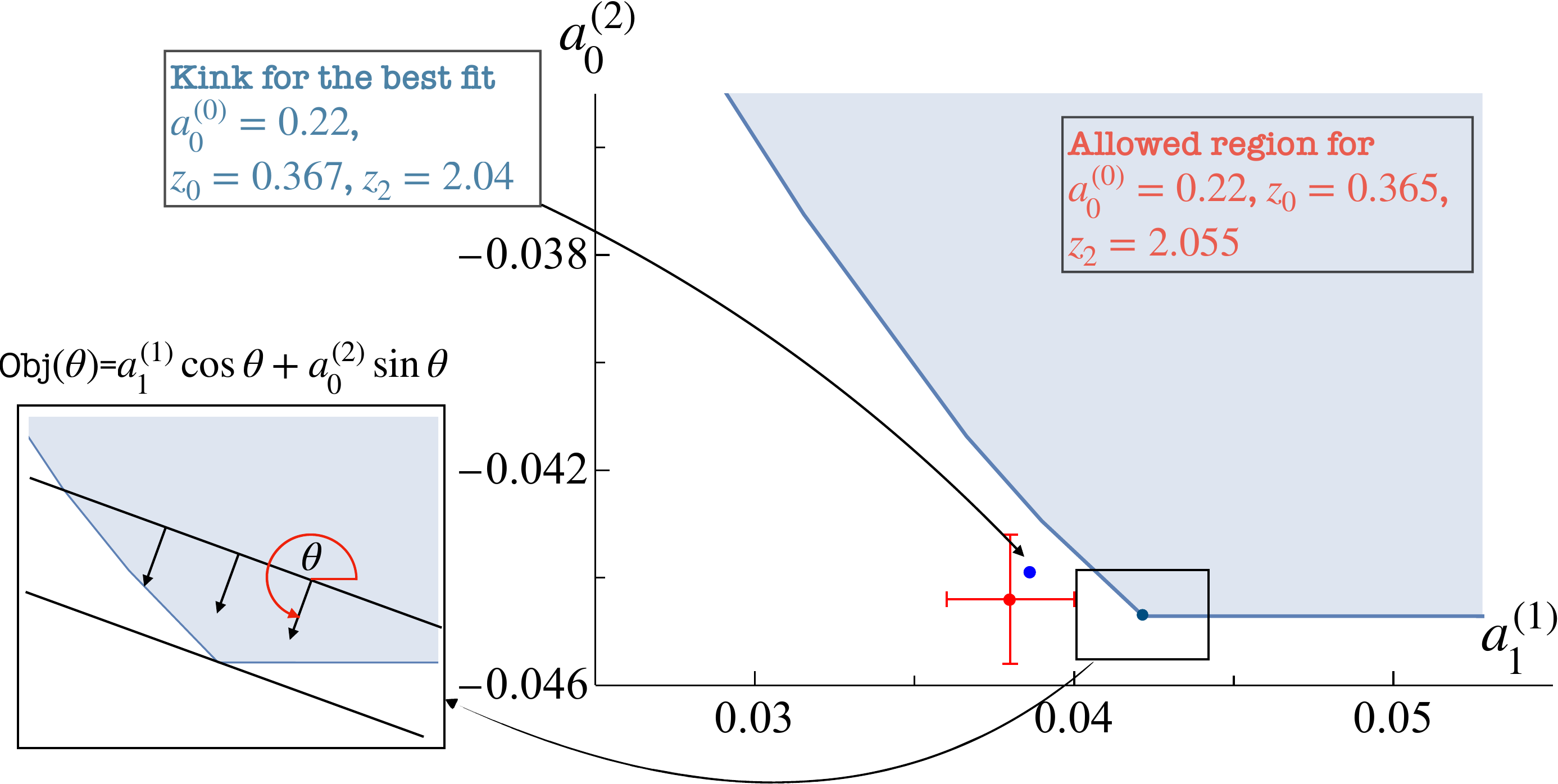}
  \caption{The allowed region (blue) of the two scattering lengths, at fixed \(a_0^{(0)}\), \(z_0\) and \(z_2\),
  and its kink. The red cross is the measured value, and the dot next to it is the kink for the parameters of the
  best fit. Bottom left: the objective \eqref{eq:kink-objective}. From \cite{Guerrieri:2024jkn}.}
  \label{fig:s6-kink}
\end{figure}

The kink, shown in Figure~\ref{fig:s6-kink}, selects one extremal amplitude, whose slopes and \(\sigma\) again
agree with the physical ones \cite{Guerrieri:2018uew,Guerrieri:2024jkn}.

\subsection{From bootstrap geometry to a global fit}\label{sec:bootstrap-fit}

Can one consistent amplitude describe all the \(\pi\pi\) data? The Bootstrap Fit
\cite{Guerrieri:2024jkn} answers in two steps. The inner one is the kink problem
\eqref{eq:kink-objective}, at fixed values of twelve real parameters,
\begin{equation}
  \Theta=
  \left\{\theta,\;a_0^{(0)},\;z_0,\;z_2,\;
  m_\rho^2,\;m_{f_0}^2,\;m_{f_0'}^2,\;m_{f_2}^2\right\},
\end{equation}
where each \(m^2\) is complex. It is convex, and gives one extremal amplitude. The outer
step varies \(\Theta\) to fit the measured phase shifts,
\begin{equation}
  \chi^2(\Theta)
  =
  \sum_i
  \left[
  \frac{\delta_i^{\mathrm{exp}}-\delta_i^{\Theta}}{\Delta\delta_i^{\mathrm{exp}}}
  \right]^2.
\end{equation}
It is not convex, and needs a search over \(\Theta\), with a full bootstrap problem at each
point. The amplitude knows nothing about kaons, so above the \(K\bar K\) threshold unitarity
is tightened by hand to \(|S_\ell^{(I)}|\leq\eta_\ell^{(I)}\), with the elasticity taken from
an analysis of the data \cite{Garcia-Martin:2011iqs}. An ordinary fit can describe the
data with a function that violates crossing or unitarity somewhere else. Here the data
choose only among consistent amplitudes.

\begin{figure}[tb]
  \centering
  \includegraphics[width=0.72\linewidth]{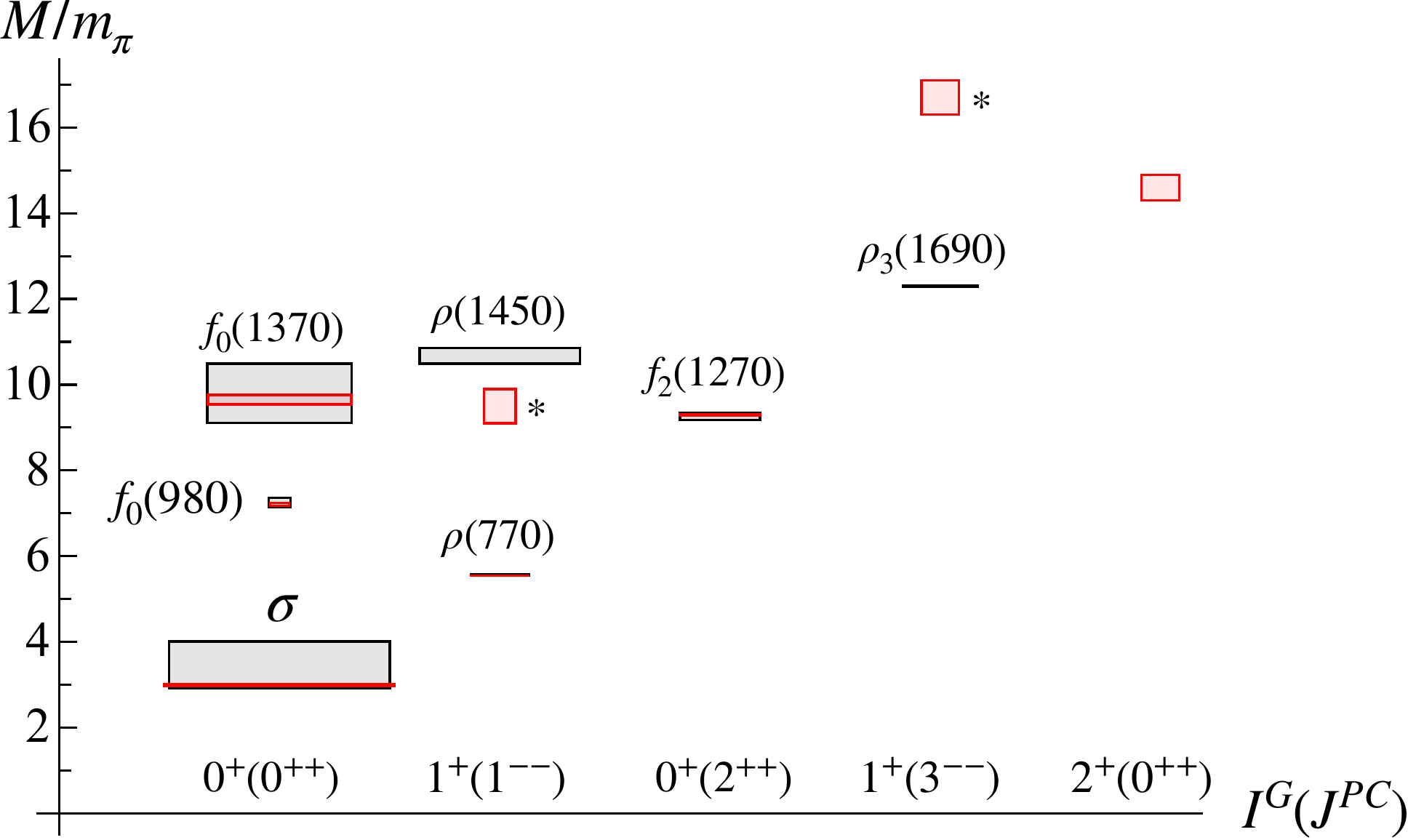}
  \caption{The spectrum of the Bootstrap Fit (red) against experiment (grey), by isospin
  and spin. The height of a box is the uncertainty on the mass, its width is
  \(\Gamma/2\). The states with an asterisk are not yet converged. From
  \cite{Guerrieri:2024jkn}.}
  \label{fig:s6-fit-spectrum}
\end{figure}

The best amplitude can be continued to complex energies, where we look for its zeros.
Figure~\ref{fig:s6-fit-spectrum} shows the resulting spectrum. The \(\rho(770)\), the two
\(f_0\) and the \(f_2\) were assumed, and the fit found their positions. The other states come out by
themselves: the \(\sigma\), a second \(\rho\), a state of spin three, and one in the
isospin-two \(S\) wave, which has no counterpart in the tables. This last one has a zero
at \(\sqrt{s}\approx(14.6+2.4i)\,m_\pi\), that is a mass of about \(2\)~GeV and a width of about
\(600\)~MeV. A quark and an antiquark carry isospin at most one, so it is a genuine
tetraquark \cite{Jaffe:1976ig,tHooft:2008rus}. The prediction has one known weakness: above
\(1.4\)~GeV the inelasticity of this wave is unknown, and could move the zero. The state
would appear in pairs of like-sign pions, for example in the decay
\(B^+\to\pi^+\pi^+\pi^-\) studied at LHCb \cite{LHCb:2019sus}.

\begin{furtherreading}{Tetraquark trivia}
Why would a tetraquark be heavy? A rough answer uses diquarks.\footnote{This explanation comes from a discussion at a
blackboard at CERN with Luciano Maiani, whom I thank.} Gluon exchange
attracts two quarks in the antisymmetric colour \(\bar3\), and in the lightest
diquark, an \(S\) wave with spin zero, Fermi statistics makes the flavour
antisymmetric as well. Labelling a state by (colour, flavour), a diquark and an
antidiquark give \((\bar3,\bar3)\otimes(3,3)=(1,1\oplus8)\), a nonet. This is
Jaffe's picture of the light scalar mesons \cite{Jaffe:1976ig,tHooft:2008rus},
and it has isospin at most one. Isospin two needs diquarks in the symmetric
flavour \(6\), \((\bar3,6)\otimes(3,\bar6)=(1,1\oplus8\oplus27)\), and these must
be excited, in spin or in orbital motion. If each excitation costs a few hundred
MeV, the state lands around \(1.5\)~GeV. This estimate is almost a joke next to a
bootstrap calculation, but it puts the tetraquark well above the light scalars,
in the same region as the \(2\)~GeV of the fit.
\end{furtherreading}

In sum, scattering lengths, Adler zeros and resonance positions are not
independent data: crossing and unitarity tie them together. A \(\rho\) as
strong as the physical one moves the Adler zeros away from their tree-level
values, and the measured scattering lengths then produce a \(\sigma\) without
asking for it.
\section{Regge theory and bounds on the cross-section}
\label{sec:cross-section-bootstrap}

We now turn to the highest energies. We first recall what experiments see and how Regge
theory describes it, and we collect four points that do not quite fit. We then use only
analyticity, crossing and unitarity to derive a bound on the total cross-section that holds
at every energy. The amplitude with the largest cross-section turns out to be the spin-two
cusp \(C\) of Figure~\ref{fig:island}.

\subsection{Regge theory and what experiments see}
\label{sec:regge-data}

The exchange of a particle of spin \(J\) in the \(t\)-channel gives an amplitude that grows like
\(s^J\) at fixed \(t\). By the optical theorem,
\begin{equation}
  \sigma_{\rm tot}(s)
  =
  \frac{\im T(s,0)}{\sqrt{s(s-4)}}\,,
  \label{eq:optical_theorem}
\end{equation}
the total cross-section would grow like \(s^{J-1}\), and for \(J\geq2\) this violates the
Froissart--Martin bound \(\sigma_{\rm tot}\lesssim\log^2s\) of
Section~\ref{sec:regge-boundedness}. Regge theory solves the problem by making the spin a
function of \(t\). An infinite family of exchanges adds up to one term,
\begin{equation}
  T(s,t)
  \sim
  \beta(t)\,s^{\alpha(t)},
  \qquad
  s\to\infty,
  \quad
  t\ \text{fixed},
\end{equation}
and the bound only requires \(\alpha(0)\leq1\).

\begin{figure}[tb]
  \centering
  \begin{tikzpicture}[>=Stealth,xscale=1.7,yscale=0.95]
    \draw[->,gray] (-0.6,0) -- (4.9,0) node[right,black] {\(t=M^2\ [\mathrm{GeV}^2]\)};
    \draw[->,gray] (0,-0.3) -- (0,5.0) node[above,black] {\(J\)};
    \foreach \x in {1,2,3,4} {
      \draw[gray] (\x,-0.06) -- (\x,0.06);
      \node[below,font=\small] at (\x,0) {\(\x\)};
    }
    \foreach \y in {1,2,3,4} {
      \draw[gray] (-0.04,\y) -- (0.04,\y);
      \node[left,font=\small] at (0,\y) {\(\y\)};
    }
    \draw[thick,red!70!black] (-0.6,0.01) -- (4.75,4.825);
    \node[red!70!black,font=\small,rotate=27] at (1.0,2.55)
      {\(\alpha(t)\simeq0.55+0.9\,t\)};
    \node[circle,fill,inner sep=1.3pt,label={[font=\small]right:\(\rho(770)\)}] at (0.601,1) {};
    \node[circle,fill,inner sep=1.3pt,label={[font=\small]right:\(f_2(1270)\)}] at (1.627,2) {};
    \node[circle,fill,inner sep=1.3pt,label={[font=\small]right:\(\rho_3(1690)\)}] at (2.852,3) {};
    \node[circle,fill,inner sep=1.3pt,label={[font=\small]right:\(f_4(2050)\)}] at (4.072,4) {};
    \draw[thick,blue!60,dashed] (-0.6,0.93) -- (4.75,2.27);
    \node[blue!60,font=\small,anchor=west] at (3.3,1.55)
      {pomeron: \(1.08+0.25\,t\)};
    \node[circle,fill=red!70!black,inner sep=1pt] at (0,0.55) {};
    \node[circle,fill=blue!60,inner sep=1pt] at (0,1.08) {};
  \end{tikzpicture}
  \caption{Chew--Frautschi plot: spin against mass squared. The solid line is the
  trajectory of the \(\rho\) and the \(f_2\), the dashed one the pomeron, on which no
  particle has been firmly identified.}
  \label{fig:s7-chew-frautschi}
\end{figure}
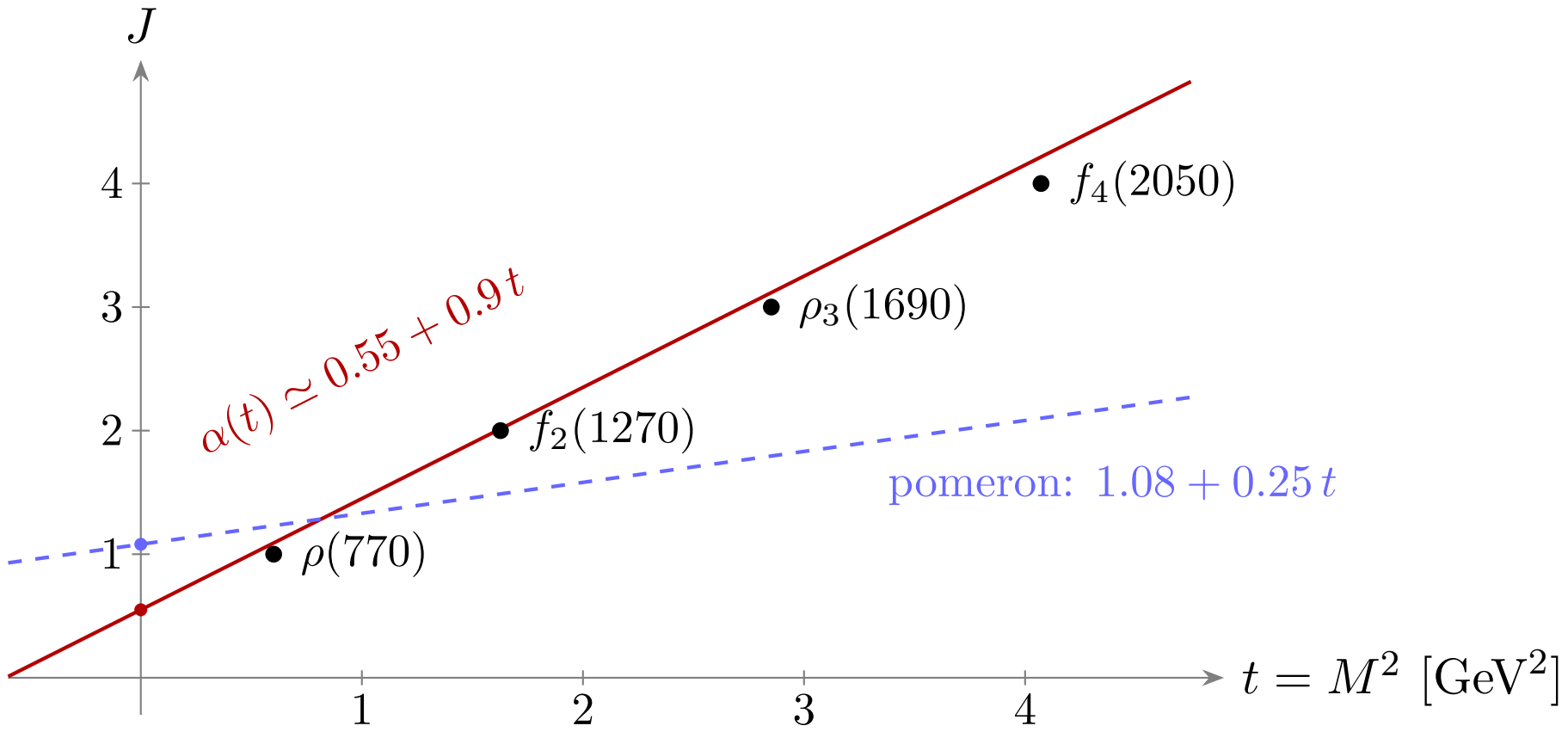

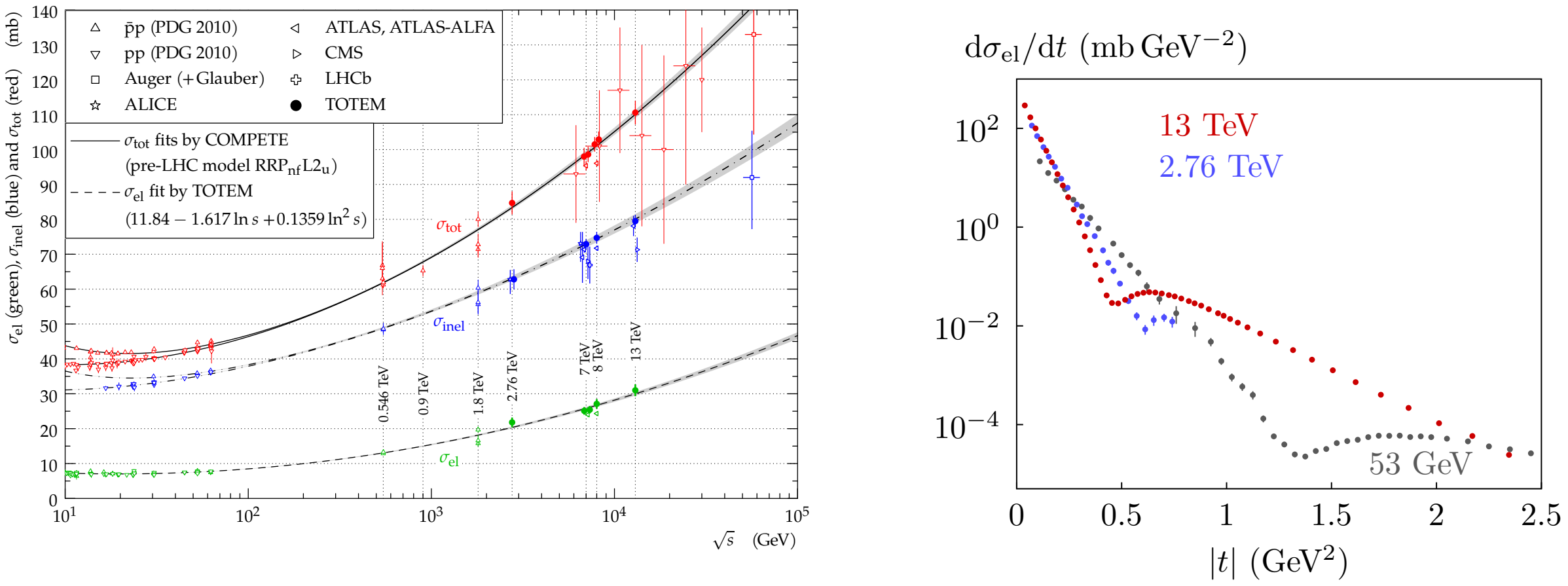
\begin{figure}[tb]
  \centering
  \raisebox{0.35cm}{\includegraphics[width=0.52\linewidth]{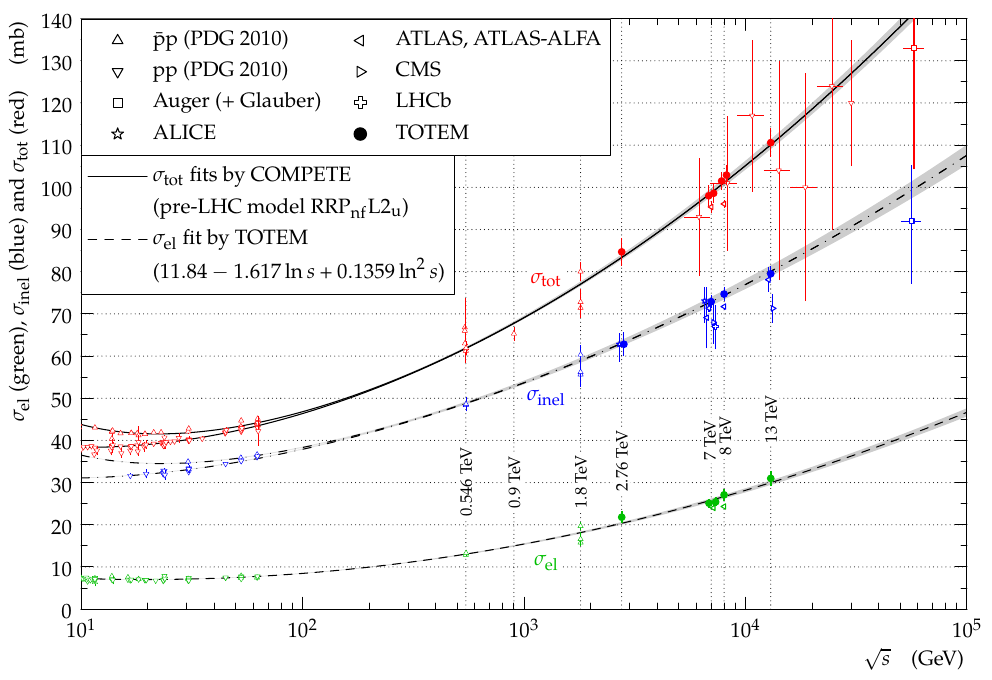}}\hfill
  \scalebox{0.93}{%
\begin{tikzpicture}[>=Stealth,font=\small]
\draw (0,0) rectangle (5.7,4.45);
\draw (0.000,0) -- ++(0,2pt) node[below=3pt] {\(0\)};
\draw (1.140,0) -- ++(0,2pt) node[below=3pt] {\(0.5\)};
\draw (2.280,0) -- ++(0,2pt) node[below=3pt] {\(1\)};
\draw (3.420,0) -- ++(0,2pt) node[below=3pt] {\(1.5\)};
\draw (4.560,0) -- ++(0,2pt) node[below=3pt] {\(2\)};
\draw (5.700,0) -- ++(0,2pt) node[below=3pt] {\(2.5\)};
\draw (0,0.697) -- ++(2pt,0) node[left=3pt] {\(10^{-4}\)};
\draw (0,1.769) -- ++(2pt,0) node[left=3pt] {\(10^{-2}\)};
\draw (0,2.842) -- ++(2pt,0) node[left=3pt] {\(10^{0}\)};
\draw (0,3.914) -- ++(2pt,0) node[left=3pt] {\(10^{2}\)};
\begin{scope}\clip (0,0) rectangle (5.7,4.45);
\draw[black!65] (0.251,3.546) -- (0.251,3.565); \fill[black!65] (0.251,3.556) circle (0.9pt);
\draw[black!65] (0.342,3.423) -- (0.342,3.434); \fill[black!65] (0.342,3.429) circle (0.9pt);
\draw[black!65] (0.433,3.340) -- (0.433,3.354); \fill[black!65] (0.433,3.347) circle (0.9pt);
\draw[black!65] (0.524,3.242) -- (0.524,3.261); \fill[black!65] (0.524,3.252) circle (0.9pt);
\draw[black!65] (0.616,3.120) -- (0.616,3.157); \fill[black!65] (0.616,3.139) circle (0.9pt);
\draw[black!65] (0.707,3.052) -- (0.707,3.077); \fill[black!65] (0.707,3.065) circle (0.9pt);
\draw[black!65] (0.798,2.906) -- (0.798,2.971); \fill[black!65] (0.798,2.941) circle (0.9pt);
\draw[black!65] (0.889,2.809) -- (0.889,2.845); \fill[black!65] (0.889,2.827) circle (0.9pt);
\draw[black!65] (1.049,2.648) -- (1.049,2.677); \fill[black!65] (1.049,2.663) circle (0.9pt);
\draw[black!65] (1.140,2.519) -- (1.140,2.555); \fill[black!65] (1.140,2.538) circle (0.9pt);
\draw[black!65] (1.231,2.397) -- (1.231,2.457); \fill[black!65] (1.231,2.429) circle (0.9pt);
\draw[black!65] (1.322,2.308) -- (1.322,2.379); \fill[black!65] (1.322,2.346) circle (0.9pt);
\draw[black!65] (1.414,2.144) -- (1.414,2.242); \fill[black!65] (1.414,2.198) circle (0.9pt);
\draw[black!65] (1.550,2.001) -- (1.550,2.109); \fill[black!65] (1.550,2.061) circle (0.9pt);
\draw[black!65] (1.733,1.791) -- (1.733,1.983); \fill[black!65] (1.733,1.906) circle (0.9pt);
\draw[black!65] (1.938,1.650) -- (1.938,1.812); \fill[black!65] (1.938,1.745) circle (0.9pt);
\draw[black!65] (2.109,1.547) -- (2.109,1.637); \fill[black!65] (2.109,1.596) circle (0.9pt);
\draw[black!65] (2.223,1.346) -- (2.223,1.421); \fill[black!65] (2.223,1.386) circle (0.9pt);
\draw[black!65] (2.337,1.166) -- (2.337,1.251); \fill[black!65] (2.337,1.213) circle (0.9pt);
\draw[black!65] (2.451,1.063) -- (2.451,1.148); \fill[black!65] (2.451,1.109) circle (0.9pt);
\draw[black!65] (2.565,0.969) -- (2.565,1.059); \fill[black!65] (2.565,1.018) circle (0.9pt);
\draw[black!65] (2.679,0.721) -- (2.679,0.796); \fill[black!65] (2.679,0.762) circle (0.9pt);
\draw[black!65] (2.793,0.544) -- (2.793,0.591); \fill[black!65] (2.793,0.569) circle (0.9pt);
\draw[black!65] (2.907,0.454) -- (2.907,0.506); \fill[black!65] (2.907,0.481) circle (0.9pt);
\draw[black!65] (3.021,0.343) -- (3.021,0.400); \fill[black!65] (3.021,0.373) circle (0.9pt);
\draw[black!65] (3.135,0.325) -- (3.135,0.372); \fill[black!65] (3.135,0.350) circle (0.9pt);
\draw[black!65] (3.249,0.382) -- (3.249,0.434); \fill[black!65] (3.249,0.410) circle (0.9pt);
\draw[black!65] (3.363,0.410) -- (3.363,0.452); \fill[black!65] (3.363,0.432) circle (0.9pt);
\draw[black!65] (3.477,0.476) -- (3.477,0.513); \fill[black!65] (3.477,0.496) circle (0.9pt);
\draw[black!65] (3.591,0.498) -- (3.591,0.536); \fill[black!65] (3.591,0.518) circle (0.9pt);
\draw[black!65] (3.705,0.513) -- (3.705,0.550); \fill[black!65] (3.705,0.532) circle (0.9pt);
\draw[black!65] (3.819,0.542) -- (3.819,0.579); \fill[black!65] (3.819,0.561) circle (0.9pt);
\draw[black!65] (3.933,0.557) -- (3.933,0.594); \fill[black!65] (3.933,0.576) circle (0.9pt);
\draw[black!65] (4.047,0.558) -- (4.047,0.591); \fill[black!65] (4.047,0.575) circle (0.9pt);
\draw[black!65] (4.161,0.560) -- (4.161,0.593); \fill[black!65] (4.161,0.577) circle (0.9pt);
\draw[black!65] (4.275,0.545) -- (4.275,0.577); \fill[black!65] (4.275,0.562) circle (0.9pt);
\draw[black!65] (4.389,0.552) -- (4.389,0.585); \fill[black!65] (4.389,0.569) circle (0.9pt);
\draw[black!65] (4.503,0.544) -- (4.503,0.577); \fill[black!65] (4.503,0.561) circle (0.9pt);
\draw[black!65] (4.674,0.530) -- (4.674,0.558); \fill[black!65] (4.674,0.544) circle (0.9pt);
\draw[black!65] (4.902,0.500) -- (4.902,0.528); \fill[black!65] (4.902,0.515) circle (0.9pt);
\draw[black!65] (5.130,0.445) -- (5.130,0.473); \fill[black!65] (5.130,0.460) circle (0.9pt);
\draw[black!65] (5.358,0.414) -- (5.358,0.442); \fill[black!65] (5.358,0.429) circle (0.9pt);
\draw[black!65] (5.586,0.371) -- (5.586,0.399); \fill[black!65] (5.586,0.385) circle (0.9pt);
\draw[blue!70] (0.165,3.938) -- (0.165,3.950); \fill[blue!70] (0.165,3.944) circle (0.9pt);
\draw[blue!70] (0.222,3.826) -- (0.222,3.835); \fill[blue!70] (0.222,3.830) circle (0.9pt);
\draw[blue!70] (0.291,3.704) -- (0.291,3.715); \fill[blue!70] (0.291,3.710) circle (0.9pt);
\draw[blue!70] (0.348,3.601) -- (0.348,3.613); \fill[blue!70] (0.348,3.607) circle (0.9pt);
\draw[blue!70] (0.416,3.490) -- (0.416,3.504); \fill[blue!70] (0.416,3.497) circle (0.9pt);
\draw[blue!70] (0.484,3.359) -- (0.484,3.377); \fill[blue!70] (0.484,3.368) circle (0.9pt);
\draw[blue!70] (0.553,3.258) -- (0.553,3.280); \fill[blue!70] (0.553,3.269) circle (0.9pt);
\draw[blue!70] (0.653,3.080) -- (0.653,3.094); \fill[blue!70] (0.653,3.087) circle (0.9pt);
\draw[blue!70] (0.710,2.950) -- (0.710,2.968); \fill[blue!70] (0.710,2.960) circle (0.9pt);
\draw[blue!70] (0.767,2.862) -- (0.767,2.885); \fill[blue!70] (0.767,2.874) circle (0.9pt);
\draw[blue!70] (0.848,2.734) -- (0.848,2.753); \fill[blue!70] (0.848,2.744) circle (0.9pt);
\draw[blue!70] (0.938,2.557) -- (0.938,2.619); \fill[blue!70] (0.938,2.590) circle (0.9pt);
\draw[blue!70] (0.995,2.423) -- (0.995,2.483); \fill[blue!70] (0.995,2.455) circle (0.9pt);
\draw[blue!70] (1.052,2.332) -- (1.052,2.397); \fill[blue!70] (1.052,2.367) circle (0.9pt);
\draw[blue!70] (1.122,2.210) -- (1.122,2.245); \fill[blue!70] (1.122,2.228) circle (0.9pt);
\draw[blue!70] (1.213,2.007) -- (1.213,2.068); \fill[blue!70] (1.213,2.039) circle (0.9pt);
\draw[blue!70] (1.304,1.830) -- (1.304,1.916); \fill[blue!70] (1.304,1.877) circle (0.9pt);
\draw[blue!70] (1.396,1.673) -- (1.396,1.778); \fill[blue!70] (1.396,1.731) circle (0.9pt);
\draw[blue!70] (1.489,1.769) -- (1.489,1.882); \fill[blue!70] (1.489,1.832) circle (0.9pt);
\draw[blue!70] (1.601,1.814) -- (1.601,1.900); \fill[blue!70] (1.601,1.861) circle (0.9pt);
\draw[blue!70] (1.690,1.750) -- (1.690,1.867); \fill[blue!70] (1.690,1.816) circle (0.9pt);
\draw[red!80!black] (0.088,4.162) -- (0.088,4.163); \fill[red!80!black] (0.088,4.163) circle (0.9pt);
\draw[red!80!black] (0.148,4.033) -- (0.148,4.034); \fill[red!80!black] (0.148,4.034) circle (0.9pt);
\draw[red!80!black] (0.205,3.914) -- (0.205,3.914); \fill[red!80!black] (0.205,3.914) circle (0.9pt);
\draw[red!80!black] (0.263,3.793) -- (0.263,3.793); \fill[red!80!black] (0.263,3.793) circle (0.9pt);
\draw[red!80!black] (0.322,3.671) -- (0.322,3.672); \fill[red!80!black] (0.322,3.671) circle (0.9pt);
\draw[red!80!black] (0.382,3.546) -- (0.382,3.547); \fill[red!80!black] (0.382,3.546) circle (0.9pt);
\draw[red!80!black] (0.443,3.417) -- (0.443,3.418); \fill[red!80!black] (0.443,3.417) circle (0.9pt);
\draw[red!80!black] (0.501,3.293) -- (0.501,3.294); \fill[red!80!black] (0.501,3.294) circle (0.9pt);
\draw[red!80!black] (0.559,3.166) -- (0.559,3.167); \fill[red!80!black] (0.559,3.166) circle (0.9pt);
\draw[red!80!black] (0.619,3.033) -- (0.619,3.033); \fill[red!80!black] (0.619,3.033) circle (0.9pt);
\draw[red!80!black] (0.679,2.892) -- (0.679,2.893); \fill[red!80!black] (0.679,2.892) circle (0.9pt);
\draw[red!80!black] (0.740,2.740) -- (0.740,2.741); \fill[red!80!black] (0.740,2.741) circle (0.9pt);
\draw[red!80!black] (0.797,2.590) -- (0.797,2.592); \fill[red!80!black] (0.797,2.591) circle (0.9pt);
\draw[red!80!black] (0.855,2.429) -- (0.855,2.431); \fill[red!80!black] (0.855,2.430) circle (0.9pt);
\draw[red!80!black] (0.914,2.265) -- (0.914,2.267); \fill[red!80!black] (0.914,2.266) circle (0.9pt);
\draw[red!80!black] (0.977,2.099) -- (0.977,2.101); \fill[red!80!black] (0.977,2.100) circle (0.9pt);
\draw[red!80!black] (1.035,2.017) -- (1.035,2.019); \fill[red!80!black] (1.035,2.018) circle (0.9pt);
\draw[red!80!black] (1.103,2.012) -- (1.103,2.014); \fill[red!80!black] (1.103,2.013) circle (0.9pt);
\draw[red!80!black] (1.178,2.051) -- (1.178,2.053); \fill[red!80!black] (1.178,2.052) circle (0.9pt);
\draw[red!80!black] (1.247,2.089) -- (1.247,2.091); \fill[red!80!black] (1.247,2.090) circle (0.9pt);
\draw[red!80!black] (1.313,2.115) -- (1.313,2.118); \fill[red!80!black] (1.313,2.116) circle (0.9pt);
\draw[red!80!black] (1.377,2.128) -- (1.377,2.130); \fill[red!80!black] (1.377,2.129) circle (0.9pt);
\draw[red!80!black] (1.440,2.135) -- (1.440,2.137); \fill[red!80!black] (1.440,2.136) circle (0.9pt);
\draw[red!80!black] (1.506,2.130) -- (1.506,2.133); \fill[red!80!black] (1.506,2.131) circle (0.9pt);
\draw[red!80!black] (1.576,2.120) -- (1.576,2.122); \fill[red!80!black] (1.576,2.121) circle (0.9pt);
\draw[red!80!black] (1.653,2.102) -- (1.653,2.105); \fill[red!80!black] (1.653,2.103) circle (0.9pt);
\draw[red!80!black] (1.717,2.088) -- (1.717,2.090); \fill[red!80!black] (1.717,2.089) circle (0.9pt);
\draw[red!80!black] (1.788,2.064) -- (1.788,2.067); \fill[red!80!black] (1.788,2.066) circle (0.9pt);
\draw[red!80!black] (1.870,2.037) -- (1.870,2.040); \fill[red!80!black] (1.870,2.038) circle (0.9pt);
\draw[red!80!black] (1.933,2.013) -- (1.933,2.015); \fill[red!80!black] (1.933,2.014) circle (0.9pt);
\draw[red!80!black] (2.004,1.988) -- (2.004,1.990); \fill[red!80!black] (2.004,1.989) circle (0.9pt);
\draw[red!80!black] (2.087,1.949) -- (2.087,1.952); \fill[red!80!black] (2.087,1.950) circle (0.9pt);
\draw[red!80!black] (2.187,1.905) -- (2.187,1.907); \fill[red!80!black] (2.187,1.906) circle (0.9pt);
\draw[red!80!black] (2.248,1.877) -- (2.248,1.880); \fill[red!80!black] (2.248,1.879) circle (0.9pt);
\draw[red!80!black] (2.318,1.843) -- (2.318,1.845); \fill[red!80!black] (2.318,1.844) circle (0.9pt);
\draw[red!80!black] (2.402,1.803) -- (2.402,1.805); \fill[red!80!black] (2.402,1.804) circle (0.9pt);
\draw[red!80!black] (2.507,1.752) -- (2.507,1.754); \fill[red!80!black] (2.507,1.753) circle (0.9pt);
\draw[red!80!black] (2.645,1.685) -- (2.645,1.688); \fill[red!80!black] (2.645,1.686) circle (0.9pt);
\draw[red!80!black] (2.815,1.596) -- (2.815,1.599); \fill[red!80!black] (2.815,1.598) circle (0.9pt);
\draw[red!80!black] (3.002,1.505) -- (3.002,1.508); \fill[red!80!black] (3.002,1.506) circle (0.9pt);
\draw[red!80!black] (3.208,1.400) -- (3.208,1.404); \fill[red!80!black] (3.208,1.402) circle (0.9pt);
\draw[red!80!black] (3.434,1.284) -- (3.434,1.289); \fill[red!80!black] (3.434,1.287) circle (0.9pt);
\draw[red!80!black] (3.682,1.155) -- (3.682,1.161); \fill[red!80!black] (3.682,1.158) circle (0.9pt);
\draw[red!80!black] (3.956,1.017) -- (3.956,1.026); \fill[red!80!black] (3.956,1.021) circle (0.9pt);
\draw[red!80!black] (4.257,0.872) -- (4.257,0.883); \fill[red!80!black] (4.257,0.878) circle (0.9pt);
\draw[red!80!black] (4.588,0.704) -- (4.588,0.720); \fill[red!80!black] (4.588,0.712) circle (0.9pt);
\draw[red!80!black] (4.950,0.562) -- (4.950,0.583); \fill[red!80!black] (4.950,0.573) circle (0.9pt);
\draw[red!80!black] (5.348,0.352) -- (5.348,0.383); \fill[red!80!black] (5.348,0.368) circle (0.9pt);
\end{scope}
\node[black!65,anchor=west] at (3.69,0.28) {53 GeV}; \node[blue!70,anchor=west] at (1.41,3.51) {2.76 TeV}; \node[red!80!black,anchor=west] at (1.41,3.96) {13 TeV};
\node at (2.85,-0.8) {\(|t|\) (GeV\(^2\))}; \node[anchor=south west] at (-0.7,4.47) {\(\mathrm d\sigma_{\rm el}/\mathrm dt\) (mb\,GeV\(^{-2}\))};\end{tikzpicture}}
  \caption{Left: the total (red), inelastic (blue) and elastic (green) cross-sections of
  \(pp\) and \(p\bar p\), from \cite{TOTEM:2017asr}. Right: the elastic \(pp\) cross-section measured at
  \(53\)~GeV \cite{AMES-BOLOGNA-CERN-DORTMUND-HEIDELBERG-WARSAW:1984yby,Nagy:1978iw}, and at
  \(2.76\) and \(13\)~TeV \cite{TOTEM:2018psk,TOTEM:2018hki}. As the energy grows the cone becomes
  steeper, and the first minimum moves towards \(t=0\).}
  \label{fig:s7-data}
\end{figure}

The data show this structure. Figure~\ref{fig:s7-chew-frautschi} plots the spin of the mesons
against their mass squared, a \emph{Chew--Frautschi plot}. The \(\rho(770)\), \(f_2(1270)\),
\(\rho_3(1690)\) and \(f_4(2050)\) fall close to one straight line,
\begin{equation}
  \alpha(t)\simeq0.55+0.9\,\mathrm{GeV}^{-2}\,t\,,
\end{equation}
which is in fact two trajectories that nearly coincide, the one of the \(\rho\) and the one of
the \(f_2\). With this intercept the cross-section falls like \(s^{-0.45}\), as it does at low
energy. Above \(\sqrt s\approx10\,\mathrm{GeV}\), however, it rises, roughly like \(s^{0.08}\)
\cite{Donnachie:1992ny}, as shown on the left of Figure~\ref{fig:s7-data}.
The exchange responsible is the \emph{pomeron}, a trajectory with
\(\alpha_P(0)\simeq1.08\) and \(\alpha_P'\simeq0.25\,\mathrm{GeV}^{-2}\)
\cite{Jaroszkiewicz:1974ep}. It carries the quantum
numbers of the vacuum, and no particle has been firmly identified on it.

The slope of a trajectory can be measured in the angular distribution. With
\(\alpha(t)=\alpha(0)+\alpha't\), the elastic cross-section near the forward direction
behaves as
\begin{equation}
  \frac{\dd\sigma_{\rm el}}{\dd t}
  \;\propto\;
  \frac{|T(s,t)|^2}{s^2}
  \;\sim\;
  |\beta(t)|^2\,
  s^{2(\alpha(0)-1)}\,
  e^{-2\alpha'|t|\log s}\,,
  \qquad t<0\,.
\end{equation}
It has a peak at \(t=0\), the \emph{diffractive cone}, whose width \(1/(2\alpha'\log s)\)
shrinks as the energy grows. Experiments see the cone shrink, as shown on the right of Figure~\ref{fig:s7-data}, and find a slope much smaller
than the one of the \(\rho\). This is independent evidence for the pomeron.

Four points, however, do not quite fit.
\begin{enumerate}[leftmargin=2em]
\item The intercept of the pomeron is larger than one. Growth like \(s^{0.08}\) violates the
Froissart--Martin bound at some energy, where it must turn into \(\log^2s\) or less. We don't know where.
\item The proton--proton cross-section at \(13\)~TeV is about \(110\)~mb \cite{TOTEM:2017asr},
that is \(0.2\,\mathrm{mb}\,\log^2s\) in units of the pion mass. The bound allows
\(\pi/m_\pi^2\approx63\)~mb in front of \(\log^2s\), way larger.
\item The bound holds for \(s\to\infty\), and says nothing about the energies of an
experiment. At a fixed energy the bootstrap gives no bound: the largest
\(\sigma_{\rm tot}(s)\) is infinite.
\item A linear trajectory cannot saturate the bound \cite{Oehme:1971omw}. With
\(\alpha(t)=1+\alpha't\) and \(\sigma_{\rm tot}\sim\log^2s\) the amplitude is
\(|T|\sim s^{1+\alpha't}\log^2s\), and the elastic cross-section would be
\begin{equation}
  \sigma_{\rm el}\sim\int_{-\infty}^0\dd t\;\log^4s\;e^{2\alpha't\log s}\sim\log^3s\gg\log^2s\,,
\end{equation}
larger than the total one. The cone must shrink faster, and the trajectory must be steep at
\(t=0\), for example \(\alpha(t)=1+r_0\sqrt t\). The data go in this direction. The slope of the
cone in Figure~\ref{fig:s7-data} grows like \(\log s\), as for a linear trajectory, up to
\(\sqrt s\approx3\)~TeV, and faster than that at the LHC \cite{TOTEM:2017asr}.
\end{enumerate}
In the rest of this section we answer the first and the third. For the other two we have only
indications.

\begin{furtherreading}{Regge theory}
The classic reference for complex angular momenta and Regge theory is
Gribov's lecture notes \cite{Gribov:2003nw}. The phenomenology of soft
high-energy hadronic scattering and the Pomeron is reviewed in
\cite{Donnachie:1992ny}.
\end{furtherreading}

\subsection{The impact-parameter representation}
\label{sec:impact-parameter}

To bound the cross-section we write it in partial waves. At high energy many of them
contribute, and it is useful to trade the
spin for a distance, the impact parameter \(b=2J/\sqrt s\). At large \(s\) the sum over
even spins becomes an integral over the transverse plane,
\begin{equation}
  \sum_{J\ \rm even}(2J+1)\,F(J)
  \;\simeq\;
  \frac12\int_0^\infty \dd J\,2J\,F(J)
  =
  \frac{s}{4}\int_0^\infty b\,\dd b\,F\!\left(\tfrac{b\sqrt s}{2}\right),
\end{equation}
where the factor \(\tfrac12\) accounts for the restriction to even spins.

Write \(S(s,b)\) for the partial-wave S-matrix element at
\(J=b\sqrt{s}/2\). It says what happens to the part of the beam that
crosses the target at distance \(b\): \(S=1\) means it goes through
untouched, \(S=0\) that it is completely absorbed. The total cross-section
\eqref{eq:optical_theorem} is linear in \(\im f_J\), that is in \(1-\re S_J\). The elastic
one is the integral of \(|T|^2\) over the scattering angle, and \(T\) is proportional to
\(1-S\) in each wave,
\begin{equation}
  \sigma_{\rm tot}=\frac{16\pi}{s-4}\sum_{J\ \rm even}(2J+1)\bigl[1-\re S_J\bigr]\,,
  \qquad
  \sigma_{\rm el}=\frac{8\pi}{s-4}\sum_{J\ \rm even}(2J+1)\,\bigl|1-S_J\bigr|^2\,.
  \label{eq:sigma-waves}
\end{equation}
At high energy the sums become integrals,
\begin{equation}
  \sigma_{\rm tot}
  \simeq
  2\int \dd^2b\,
  \bigl[1-\re S(s,b)\bigr],
  \qquad
  \sigma_{\rm el}
  \simeq
  \int \dd^2b\,
  \bigl|1-S(s,b)\bigr|^2,
\end{equation}
and \(\sigma_{\rm inel}=\sigma_{\rm tot}-\sigma_{\rm el}
=\int \dd^2b\,[1-|S(s,b)|^2]\), which is non-negative by the disk unitarity
of Section~\ref{sec:disk}. In the same limit the amplitude at momentum
transfer \(t=-q^2\) is the two-dimensional Fourier transform of the profile
\(1-S\),
\begin{equation}
  T(s,t)
  \simeq
  2is\int \dd^2b\;
  e^{i\vec q\cdot\vec b}
  \bigl[1-S(s,b)\bigr].
  \label{eq:eikonal_representation}
\end{equation}
A large interaction region therefore gives a narrow forward peak in
\(t\), as for diffraction by an aperture.

Unitarity, \(|S(s,b)|\leq1\), is now a bound at each point of the transverse plane,
\(1-\re S\leq2\). The cross-section is an area, and it can grow with energy only if the
region that scatters grows. The next subsection asks how fast. The simplest example is the
black disk.

\begin{exercise}{The black disk}{black_disk}
Consider the profile of a perfectly absorptive disk of radius \(R\),
\begin{equation}
  S(s,b)=
  \begin{cases}
    0, & b\leq R,\\[2pt]
    1, & b>R .
  \end{cases}
\end{equation}
\begin{enumerate}[leftmargin=2em]
\item Show that
\begin{equation}
  \sigma_{\rm tot}=2\pi R^2,
  \qquad
  \sigma_{\rm el}=\sigma_{\rm inel}=\pi R^2,
\end{equation}
and comment on the factor of two between \(\sigma_{\rm tot}\) and the
geometric area: why does a purely absorptive disk necessarily also scatter
elastically (shadow scattering)?
\item Using \eqref{eq:eikonal_representation}, show that
\begin{equation}
  T(s,t)
  =
  4\pi i s\,
  \frac{R\,J_1(qR)}{q},
  \qquad
  q=\sqrt{-t},
\end{equation}
and hence
\begin{equation}
  \frac{\dd\sigma_{\rm el}}{\dd t}
  =
  \frac{|T(s,t)|^2}{16\pi s(s-4)}
  \simeq
  \pi R^2\,
  \frac{\bigl[J_1(qR)\bigr]^2}{q^2}.
\end{equation}
\item Show that the forward elastic peak has width \(|t|\sim1/R^2\) and that
the differential cross-section has diffractive minima at
\(qR=j_{1,n}\), the zeros of \(J_1\) (\(j_{1,1}\simeq3.83\)).
\item Suppose \(R(s)=R_0\log s\). Conclude that the total cross-section rises
as \(\log^2s\) while the diffractive cone shrinks. These are precisely the
qualitative features observed in high-energy hadronic scattering.
\end{enumerate}
\end{exercise}

\subsection{A bound at every energy}
\label{sec:froissart-derivation}

We now derive a bound on the cross-section at finite energy \cite{Correia:2026iwr}. We
split the sum over spins at a cutoff \(L\). Unitarity bounds each wave below \(L\).
Analyticity bounds the sum of all the waves above \(L\), in terms of one low-energy
number, the moment \(a_1(t_0)\) of Exercise~\ref{ex:fixed_t_positivity}. We then choose the
best \(L\).

We cannot bound \(\sigma_{\rm tot}(s)\) at each energy, because many narrow resonances of
high spin can make it arbitrarily large at isolated energies. We bound its integral over
the energies up to \(s\) \cite{Yndurain:1972ix,Correia:2025uvc},
\begin{equation}
  \overline{\sigma}_{\rm tot}(s)
  =
  \frac{1}{16\pi}
  \int_4^s \dd s'\,
  \frac{s'-4}{s-4}\,
  \sigma_{\rm tot}(s')
  =
  \frac{1}{s-4}
  \int_4^s \dd s'
  \sum_{\ell\ \rm even}
  (2\ell+1)
  \bigl[1-\re S_\ell(s')\bigr]\,,
  \label{eq:integrated-cross-section}
\end{equation}
where we used \eqref{eq:sigma-waves}.

Consider first the spins below an even cutoff \(L\). Unitarity, \(|S_\ell|\leq1\), gives
\(1-\re S_\ell\leq2\), so they contribute at most
\begin{equation}
  2\sum_{\ell\ {\rm even}<L}(2\ell+1)=L(L-1)\,.
\end{equation}
In terms of the radius \(b=2L/\sqrt s\) this is \(L^2\simeq b^2s/4\), proportional to the
area of a disk.

For the spins above \(L\) we use the first of the moments \eqref{eq:fixed_t_moments}, from
Exercise~\ref{ex:fixed_t_positivity},
\begin{equation}
  a_1(t_0)
  =
  \frac{2}{\pi}
  \int_4^\infty
  \frac{\dd s'\,\im T(s',t_0)}{(s'-s_\star)^3}
  =
  32\int_4^\infty
  \frac{\dd s'}{(s'-s_\star)^3}
  \sum_{\ell\ \rm even}(2\ell+1)\,\im f_\ell(s')\,
  P_\ell\bigl(1+\tfrac{2t_0}{s'-4}\bigr),
  \label{eq:a1_dispersive}
\end{equation}
with \(s_\star=2-\frac{t_0}2\).
Every term is positive for \(0<t_0<4\). We keep only the spins \(\ell\geq L\) and
the energies \(s'<s\), and replace each factor by its smallest value,
\begin{equation}
  \im f_\ell\geq1-\re S_\ell\,,
  \qquad
  P_\ell\bigl(1+\tfrac{2t_0}{s'-4}\bigr)\geq P_L\bigl(1+\tfrac{2t_0}{s-4}\bigr)\,,
  \qquad
  \frac1{(s'-s_\star)^3}\geq\frac1{(s-s_\star)^3}\,.
\end{equation}
This gives
\begin{equation}
  a_1(t_0)
  \;\geq\;
  \frac{32\,P_L\!\left(1+\frac{2t_0}{s-4}\right)}{(s-s_\star)^3}
  \int_4^s \dd s'
  \sum_{\ell\geq L}
  (2\ell+1)
  \bigl[1-\re S_\ell(s')\bigr]\,.
\end{equation}
The integral is what the high spins contribute to \eqref{eq:integrated-cross-section}, up to
the factor \(s-4\). Adding the two pieces we find
\begin{keyresult}
\begin{equation}
  \overline{\sigma}_{\rm tot}(s)
  \;\leq\;
  L(L-1)
  +
  \frac{(s-s_\star)^3}{32\,(s-4)}\,
  \frac{a_1(t_0)}{P_L\!\left(1+\frac{2t_0}{s-4}\right)}\,,
  \label{eq:master_inequality}
\end{equation}
\end{keyresult}
\noindent at every energy, for every even \(L\) and every \(0<t_0<4\). For \(t_0=\frac43\) the only
input is \(a_1(\tfrac43)=64\pi\,c_{1,0}\), the coefficient on the vertical axis of
Figure~\ref{fig:island}.

At large \(s\) it is better to fix the radius \(b\) of the disk than the spin \(L\). At a
lower energy \(s'\) the same disk contains fewer spins, \(L(s')=b\sqrt{s'}/2\), and the low
spins contribute
\begin{equation}
  \frac1{s-4}\int_4^s\dd s'\,L(s')^2
  \simeq
  \frac{b^2s}{8}\,.
\end{equation}
For the high spins, the Legendre polynomial at \(\ell=L(s')\) grows like
\(e^{b\sqrt{t_0}}\) at every energy (Exercise~\ref{ex:froissart}), so that
\begin{equation}
  \overline{\sigma}_{\rm tot}(s)
  \;\lesssim\;
  \frac{b^2s}{8}
  +
  \frac{a_1(t_0)}{32}\,s^2\,e^{-b\sqrt{t_0}}\,.
\end{equation}
The second term is of order \(s^2\), and the exponential must compensate one power of
\(s\). The best choice for \(b\) is therefore
\begin{equation}
  R(s)\simeq\frac{1}{\sqrt{t_0}}\,\log\frac{s}{s_0}\,,
\end{equation}
and the first term dominates. The low-energy number \(a_1(t_0)\) enters only in the scale
\(s_0\). If the cross-section grows smoothly, \eqref{eq:integrated-cross-section} gives
\(\overline{\sigma}_{\rm tot}\simeq\frac{s}{32\pi}\,\sigma_{\rm tot}\), and we find
\begin{equation}
  \sigma_{\rm tot}(s)
  \;\lesssim\;
  \frac{4\pi}{t_0}\log^2\frac{s}{s_0}
  \;\xrightarrow[\ t_0\to4m^2\ ]{}\;
  \frac{\pi}{m^2}\log^2\frac{s}{s_0}\,,
  \label{eq:froissart-bound}
\end{equation}
the Froissart--Martin bound \cite{Froissart:1961ux,Martin:1962rt} with the
Lukaszuk--Martin constant \cite{Lukaszuk:1967zz}.

The number \(a_1(t_0)\) depends on the theory, but it is itself bounded: its maximum over all
amplitudes is a primal problem of the type of Section~\ref{sec:primal} \cite{Correia:2025uvc,Correia:2026iwr}. With
the maximum in \eqref{eq:master_inequality} we have a bound for every theory and at every
energy. This answers the third point of Section~\ref{sec:regge-data}.

\begin{figure}[tb]
  \centering
  \includegraphics[width=0.62\linewidth]{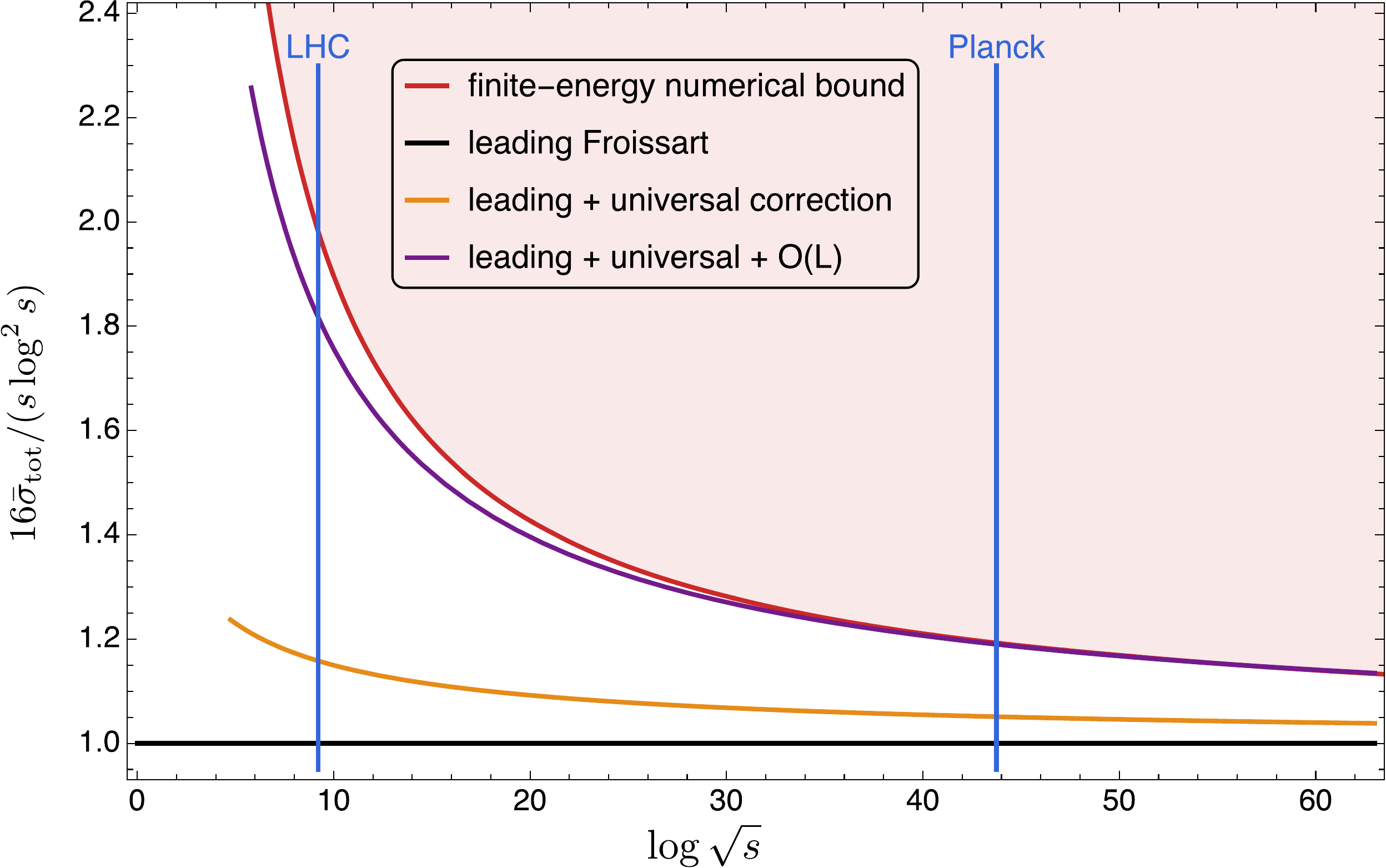}
  \caption{The bound \eqref{eq:master_inequality} on the integrated cross-section at every energy
  (red), divided by its asymptotic form \(\frac{1}{16}s\log^2s\), for \(m=1\)~GeV. This is twice
  \eqref{eq:froissart-bound}, because \(L\) is the same at all energies (Exercise~\ref{ex:froissart}). The other curves add to the asymptotic form the universal
  correction (orange) and the next one, of order \(L=\log s\) (purple). From \cite{Correia:2026iwr}.}
  \label{fig:s7-corrections}
\end{figure}

The maximum grows like \(1/(4-t_0)\) as \(t_0\to4\), because the extremal amplitude has a spin-two
state at threshold.\footnote{Close to threshold a D-wave behaves like \(k^4\), and \(a_1(4)\) is
proportional to its coefficient. With a state at threshold it behaves like \(k^2\), and the coefficient diverges like
\(1/k^2\). Yndur\'ain \cite{Yndurain:1972ix}, who first wrote a bound of this kind, had to
assume that it is finite.} The best \(t_0\) is then at a distance of order \(1/\log s\) from
\(4\), and at large \(s\) we find \cite{Correia:2026iwr}
\begin{equation}
  \sigma_{\rm tot}(s)\;\lesssim\;\pi
  \Bigl[\log^2s+\log s\,\log\log s+\mathcal O(\log s)\Bigr]\,.
\end{equation}
Figure~\ref{fig:s7-corrections} shows that the corrections are large. The bound is twice its
asymptotic form at the energy of the LHC, and still \(20\%\) above it at the Planck scale. This is a
property of the bound, and not of the cross-section of a given theory. We expect, however, that any
cross-section that grows like \(\log^2s\) has a similar expansion, with coefficients of order one.
Then it has the same problem, and at the energies of an experiment the \(\log^2s\) is hidden by
the corrections.

\begin{exercise}{The Froissart bound \((\star)\)}{froissart}
\begin{enumerate}[leftmargin=2em]
\item Use the integral representation
\(P_L(z)=\frac1\pi\int_0^\pi\dd\phi\,(z+\sqrt{z^2-1}\cos\phi)^L\) to show that, at large
\(s\) and fixed \(b=2L/\sqrt s\),
\(P_L\bigl(1+\tfrac{2t_0}{s-4}\bigr)\to I_0(b\sqrt{t_0})\), a Bessel function that
grows like \(e^{b\sqrt{t_0}}\).
\item In \eqref{eq:master_inequality} keep \(L=b\sqrt s/2\) fixed at all energies, and
minimize the right-hand side over \(b\). Show that
\(b\sqrt{t_0}\simeq\log(a_1(t_0)\,t_0\,s)\), up to a term of order \(\log\log s\). What sets
the scale \(s_0\) of the bound? Why is the result weaker than \eqref{eq:froissart-bound} by a
factor of two?
\item Repeat the argument with the higher moments \(a_n(t_0)\) of
\eqref{eq:fixed_t_moments} in place of \(a_1\). How does the bound depend on \(n\)?
\item What happens to the bound if the lightest particle becomes massless? Compare
with the range of the force.
\end{enumerate}
\end{exercise}

\subsection{The Froissart amplitude}
\label{sec:froissart-amplitude}

We now look at the amplitude with the largest cross-section. As the energy \(s\) grows, the
amplitudes that maximize \(\overline{\sigma}_{\rm tot}(s)\) appear to approach a universal one,
the \emph{Froissart amplitude} \cite{Correia:2025uvc}. We have met it before. It is also the
amplitude that maximizes \(a_1(t_0)\), for any \(t_0\), and it sits at the cusp \(C\) of the
scalar island of Figure~\ref{fig:island}, where the two strongly coupled arcs of the boundary
meet \cite{EliasMiro:2026utl}. That the maximizers converge to it at large energy is
supported by numerical evidence, and is a conjecture.

\begin{figure}[t!]
  \centering
  \includegraphics[width=0.6\linewidth]{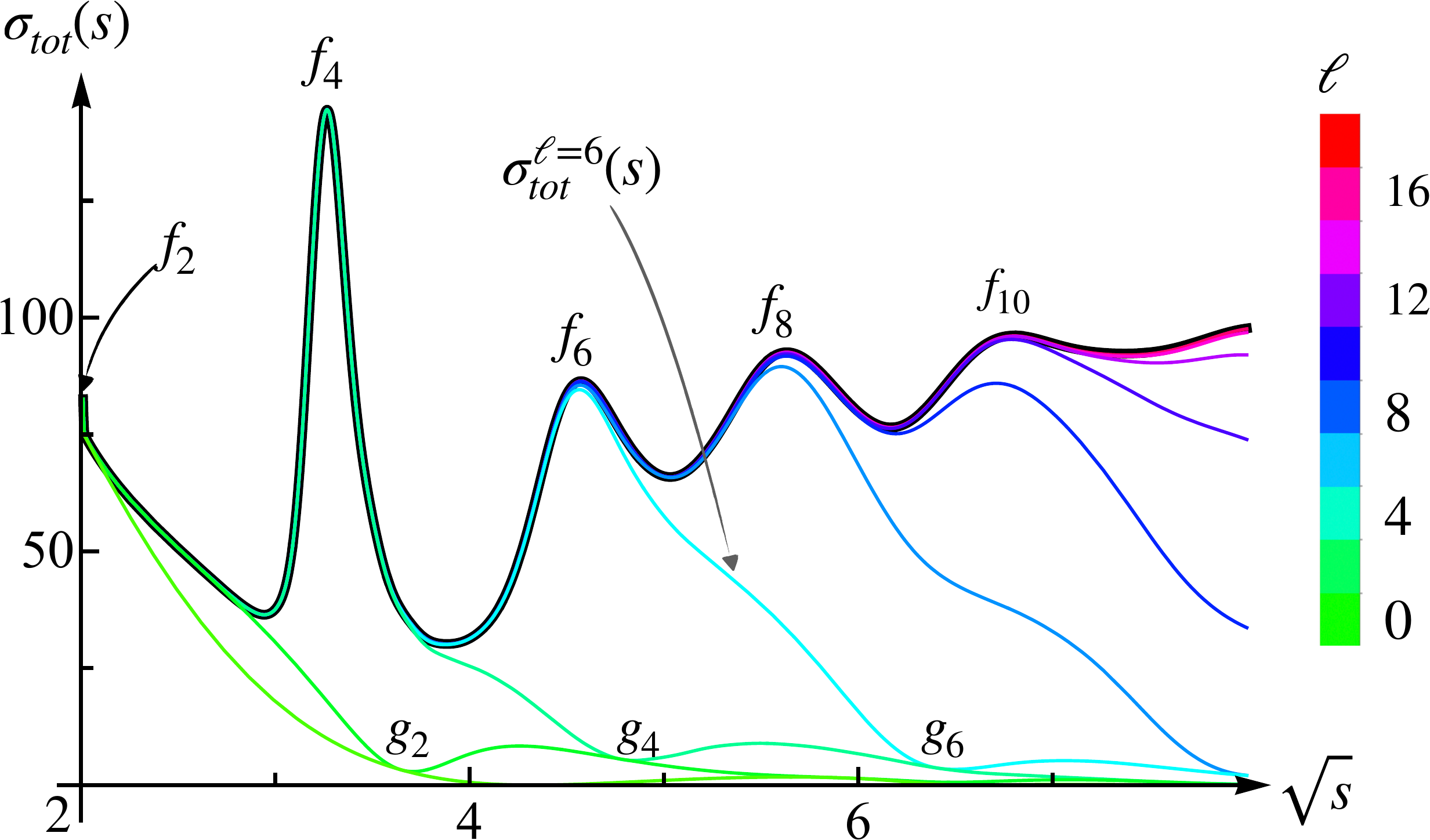}
  \caption{Total cross-section of the Froissart amplitude (black), in units \(m=1\), for
  \(N=20\). The coloured curves are the partial sums up to spin \(\ell\). Each peak
  \(f_\ell\) is a resonance of spin \(\ell\), with \(f_2\) at threshold, and \(g_\ell\) marks
  the minima of the partial sums. From \cite{Correia:2025uvc}.}
  \label{fig:s7-froissart-sigma}
\end{figure}

\begin{figure}[tb]
  \centering
  \includegraphics[width=0.95\linewidth]{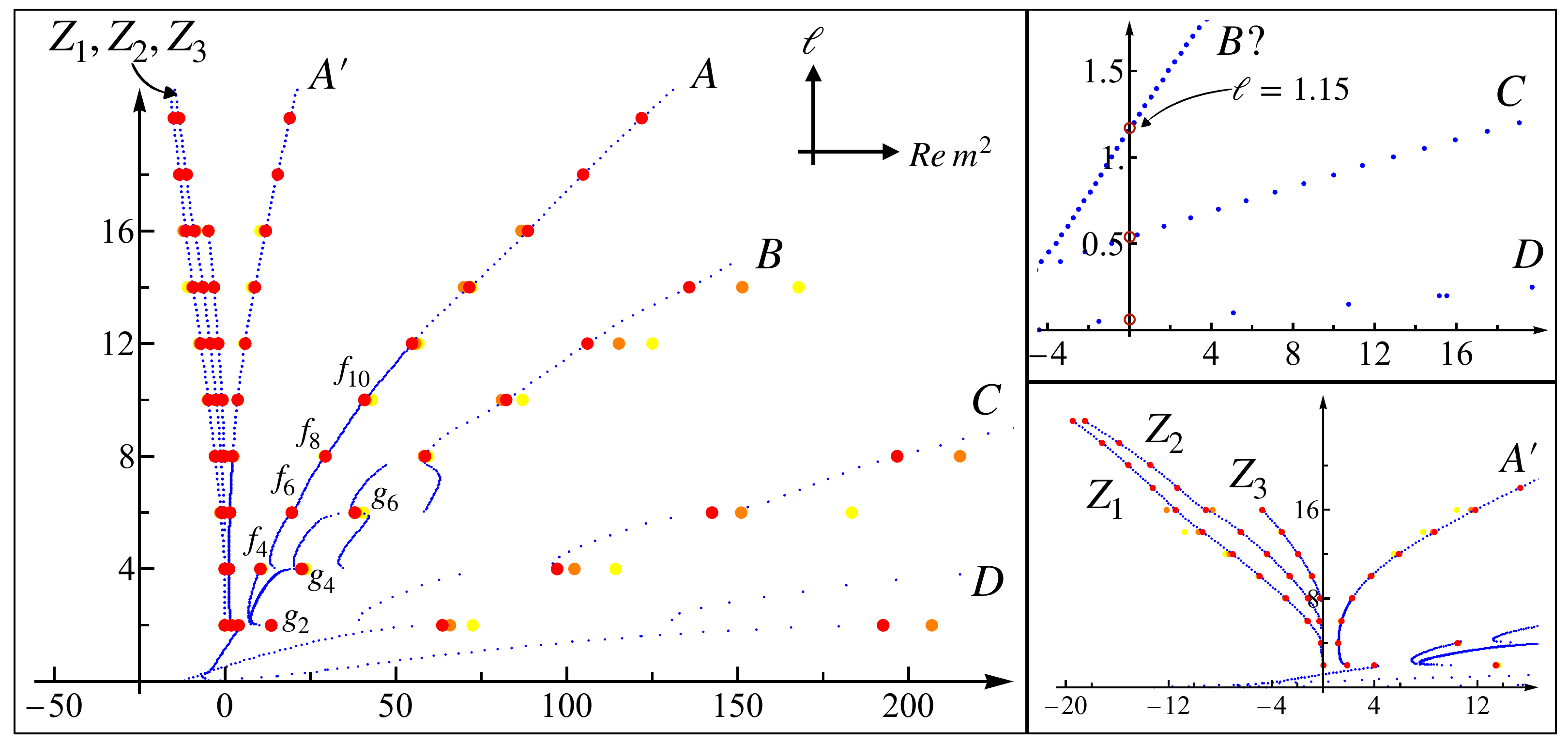}
  \caption{Spectrum of the Froissart amplitude: spin against \(\re m^2\), in units \(m=1\). The
  large dots are the resonances at even spin, for \(N=16,18,20\) (yellow, orange, red), the
  blue ones the continuation to real spin. Upper right: the intercepts of \(B\), \(C\) and
  \(D\). Lower right: the unexpected trajectories \(A'\) and \(Z_i\). From
  \cite{Correia:2025uvc}.}
  \label{fig:s7-trajectories}
\end{figure}

This amplitude of scalars looks strikingly like soft hadronic scattering. Its total
cross-section rises with energy, through a sequence of resonances of increasing spin, shown
in Figure~\ref{fig:s7-froissart-sigma}.
Figure~\ref{fig:s7-trajectories} shows the
spin of all the resonances against their mass squared.\footnote{They are the zeros of \(S_\ell\) in
the solution of the primal problem, as in Section~\ref{sec:sheets}. Between the even spins we use the
Froissart--Gribov formula of Section~\ref{sec:trajectories}.} The peaks \(f_\ell\) of the cross-section are the
leading trajectory \(A\). The trajectories \(B\), \(C\) and \(D\) are its daughters. They are
invisible in the total cross-section, and show up only when we add the spins one by one, as the
minima \(g_\ell\) of the partial sums. Trajectory \(B\), continued to small spin, is close to a
straight line, with intercept \(\alpha(0)\simeq1.1\) and slope \(\alpha'\simeq0.2\) in units \(m=1\).
For \(m\simeq1\)~GeV this is close to the pomeron.\footnote{An intercept above one can hold only in
a transient range of energies, for this amplitude as for the data.}

The figure also contains zeros that we did not expect. The trajectory \(A'\) is very steep, like
the \(\sqrt t\) of the fourth point, and ends in a virtual state. The zeros \(Z_i\) have
\(\re m^2<0\), and leave no trace at physical energies. They are stable as the ansatz grows, and
similar ones appear in supergravity \cite{Guerrieri:2022sod} and in the scattering of glueballs
\cite{Guerrieri:2023qbg}. We do not know
whether they are an artifact of our method or a property of strongly coupled amplitudes, and
whether we should call them particles.

\begin{figure}[tb]
  \centering
  \includegraphics[width=0.6\linewidth]{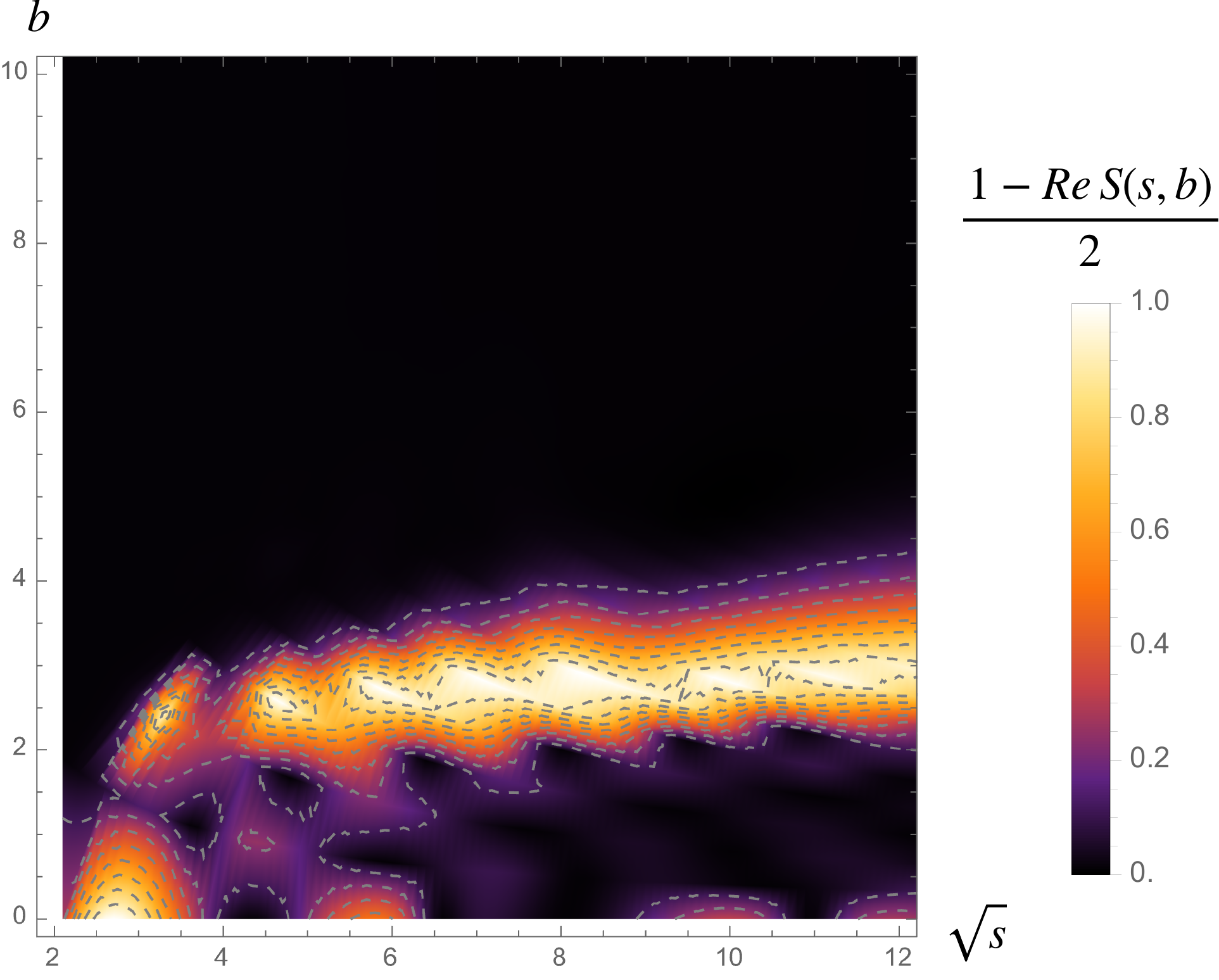}
  \caption{Impact-parameter profile \(\tfrac12[1-\re S(s,b)]\) of the Froissart amplitude,
  in units \(m=1\). A black disk would be bright from \(b=0\) to its radius. Here the
  scattering takes place in a ring: its inner radius stays near \(b\approx2.3\), and the
  outer one grows slowly with energy. From \cite{Correia:2025uvc}.}
  \label{fig:s7-white-ring}
\end{figure}

The elastic cross-section has a diffractive cone, which shrinks as the energy grows. At
larger \(|t|\) it oscillates, with several minima, like the light diffracted by a circular
hole. We found the same minima for the black disk of Exercise~\ref{ex:black_disk}. The
profile in impact parameter, however, is not a disk. The scattering is concentrated in a
ring, and the total cross-section grows because the ring slowly expands with energy, as
shown in Figure~\ref{fig:s7-white-ring}. If the hole of the ring grows as well, the coefficient
of \(\log^2s\) is smaller than the one of the bound. This goes in the direction of the
second point, but we do not know yet.

The comparison with protons is only qualitative, since our particles are identical scalars.
It would be very interesting to repeat this analysis for the scattering of protons.

\section{Outlook}\label{sec:open}

In these lectures we asked only for consistency, and at the cusp \(C\) of the island we found an
amplitude that behaves like soft hadronic scattering. We then added a few numbers about pions, and
we found the \(\sigma\). Strongly interacting theories seem to sit at special points of the space of
amplitudes. If this is true, we can look for them there, without a Lagrangian.

\paragraph{A map of all amplitudes.}
The scalar island is the simplest case. The same map can be drawn for particles of any spin and for any global
symmetry, and the first steps have been made: in two dimensions with
flavour and \(O(N)\) symmetry \cite{Cordova:2018uop,Cordova:2019lot} and with non-invertible symmetries \cite{Copetti:2024rqj,Copetti:2024dcz}, for pions
\cite{Guerrieri:2018uew,Guerrieri:2020bto}, for particles of spin one half \cite{Hebbar:2020ukp}, for photons
\cite{Haring:2022photon}, and for gravitons with maximal supersymmetry
\cite{Guerrieri:2021ivu,Guerrieri:2022sod,Armanini:2026wdp}. We would like to do this systematically, with the same
control that we have for the scalar, and to see which special points appear on the boundary each time.

\paragraph{Which points are theories?}
The island contains all the amplitudes that satisfy our constraints, and we do not know which of them
belong to a physical theory. A theory also has amplitudes with more particles, and they must be consistent
with the two-particle one. The first condition of this kind is
\(P_{2\to2}+P_{2\to4}\leq1\), where we imposed only \(P_{2\to2}\leq1\). It could make the island smaller.
To use it we must know where the amplitudes with more particles are analytic, with their anomalous
thresholds \cite{Homrich:2019cbt,Correia:2022dyp}, and little is known about this.

\paragraph{What is at the cusp?}
Even without knowing the theory, we can study the amplitude at the cusp \(C\). It has steep Regge
trajectories, and a ring in impact parameter that slowly expands with energy. We would like to have a simple
model that reproduces both quantitatively. If the scattering of hadrons has the same features, the
model would teach us something about the strong interactions.

\paragraph{Finding QCD.}
We found the pions with the help of measured numbers. The goal is to use only the parameters of QCD. This is
possible with form factors, which entered the bootstrap in \cite{Karateev:2019ymz}. He and
Kruczenski used them to give the pion amplitude the number of colours and flavours, the quark masses and
the condensates \cite{He:2023qgz,He:2024qpy}, and with their collaborators they have followed how the
pions change as the number of colours \cite{Cordoba:2026wsy} and the quark mass \cite{Evans:2026ome} vary. Different principles to select the physical
amplitude were proposed in \cite{Bose:2020bgh,Bose:2021qzx}.

Another input is lattice QCD. It computes the energy levels of two pions in a box, and L\"uscher's method \cite{Luscher:1990ux} relates them to the
phase shifts. Usually each partial wave is fitted separately, for example with a \(K\)-matrix, which does not
know about crossing. We could instead fit the energy levels directly with a bootstrap amplitude, as we did
with the experimental phase shifts in Section~\ref{sec:bootstrap-fit}. After the pions come the kaons and the
protons, for which we have the data of Figure~\ref{fig:s7-data}.

\paragraph{The same search elsewhere.}
At high energy the longitudinal \(W\) and \(Z\) bosons scatter like the Goldstone bosons of electroweak
symmetry breaking \cite{Lee:1977eg}. This is the problem of massless pions, with \(f_\pi\) replaced by
\(v\simeq246\)~GeV and with the Higgs boson in addition. New strong dynamics would show up there as the
\(\rho\) does for the pions, and the bootstrap can tell which amplitudes are possible above the energies
that we can measure.

The most ambitious target is gravity. We would like to draw the island for the scattering of gravitons,
and see whether there is anything on it besides string theory. With maximal supersymmetry, from eleven to
seven dimensions, the smallest value that the bootstrap allows for the first correction to supergravity
lies just below the one of string theory \cite{Armanini:2026wdp}. In four dimensions the first question
is which observable to bootstrap, because the exchange of massless gravitons makes the amplitude infrared
divergent. We could put the theory in anti-de Sitter space, where the correlation functions at the boundary
are well defined \cite{Paulos:2016fap,Komatsu:2020sag,vanRees:2022zmr} and the divergences are absent
\cite{Caron-Huot:2021enk}. In planar \(\mathcal N=4\) super Yang--Mills theory, the scattering of gravitons
at finite radius has just been computed \cite{Homrich:2026yax}.

\paragraph{Foundations.}
All this rests on analyticity, crossing and the bound on the growth at high energy, which have been derived
from the axioms of quantum field theory only in part (Section~\ref{sec:analyticity}). We would like to know
exactly what follows from the axioms, with proofs that a computer can verify. The first ones, in \(1+1\)
dimensions, are being written with the proof assistant Lean at
\url{https://smatrixbootstrap.com/lean/}.

\section*{Acknowledgments}
\addcontentsline{toc}{section}{Acknowledgments}

I thank the organizers of TASI 2026 for the invitation to deliver these
lectures, and the students for their questions and enthusiasm, which shaped
these notes. I thank my students Sebastiano Bocchia and Elisabetta Scotto for reading and
grading the manuscript. It is the fault of Pedro Vieira, Jo\~ao Penedones and Balt van Rees if ten years ago I started to work on the
non-perturbative S-matrix bootstrap, and I thank them for it. These lectures and their narrative were shaped by the discussions I had with
all my collaborators along the way: Francesca Acanfora, Elisabetta Armanini, Sebastiano Bocchia, Miguel Correia,
Joan Elias Mir\'o, Adwait Gaikwad, Alessandro Georgoudis, Victor Gorbenko, Mehmet As\i m G\"um\"u\c{s}, Kelian
H\"aring, Aditya Hebbar, Alexandre Homrich, Denis Karateev, Harish Murali, Amit Sever, Ning Su and Ahmadullah
Zahed. In the latest stage of the writing I used an AI assistant, Claude
(Anthropic), to revise the text and the accompanying code. A.G. is supported by a Royal Society University
Research Fellowship, URF/R1/241371.

\appendix
\section{Sketches of solutions to the exercises}

This appendix collects the solutions of the exercises proposed in the main text. They indicate the main steps and the expected results, and are
not a substitute for working through the derivations.

\paragraph{Exercise~\ref{ex:one-particle-5}: one-particle states in \(d=5\).}
For a massive particle, one can go to the rest frame
\(p=(m,0,0,0,0)\). The little group is \(SO(4)\), or more precisely
\(\mathrm{Spin}(4)\simeq SU(2)_L\times SU(2)_R\). Massive particles are
therefore labelled by a pair of spins \((j_L,j_R)\).

For a massless particle, choose \(k=(E,0,0,0,E)\). The little group is
\(ISO(3)=SO(3)\ltimes \mathbb{R}^3\). For ordinary finite-spin particles the
translation subgroup acts trivially, so the physical polarizations transform
under \(SO(3)\), or \(\mathrm{Spin}(3)\simeq SU(2)\). Thus ordinary massless
particles in \(d=5\) are labelled by one spin \(j\).

In \(d=4\) the massive little group \(\mathrm{Spin}(3)\) gives one spin instead of
two. The massless one, \(SO(2)\), is abelian: a massless particle has a
single helicity, and not a multiplet of \(2j+1\) polarizations.

\paragraph{Exercise~\ref{ex:causal_signals}: causal and acausal signals.}
(1) \(S_1\) is a phase, and \(S_2\), \(S_3\) are ratios of complex conjugate
numbers. (2) With \(S(t)=\int\frac{\dd\omega}{2\pi}e^{-i\omega t}S(\omega)\), closing
the contour in the upper half-plane for \(t<0\) and in the lower one for \(t>0\),
\begin{equation}
  S_1(t)=\delta(t-a)\,,
  \qquad
  S_2(t)=\delta(t)-2\gamma\,\theta(t)\,e^{-\gamma t}\,,
  \qquad
  S_3(t)=\delta(t)-2\gamma\,\theta(-t)\,e^{\gamma t}\,.
\end{equation}
\(S_1\) is a delay for \(a>0\), which is causal, and an advance for \(a<0\), which
is not. \(S_2\) is causal. \(S_3\) responds before the signal arrives, because of
its pole at \(\omega=i\gamma\) in the upper half-plane. (3) The bound on the growth:
for \(a<0\), \(|S_1(i\kappa)|=e^{\kappa|a|}\) grows exponentially. (4) Take
\(S(\omega)/(1-i\epsilon\omega)^n\) with \(\epsilon>0\). In the upper half-plane
\(|1-i\epsilon\omega|\geq1\), so this function is analytic there, is bounded by one
on the real axis, and decays at infinity for \(n\) large enough. By the maximum
modulus principle it is bounded by one everywhere in the upper half-plane, and
\(\epsilon\to0\) gives the result. For the acausal
candidates, \(|S_1(i\kappa)|=e^{\kappa|a|}>1\) for \(a<0\), and
\(|S_3(i\kappa)|=\bigl|\frac{\kappa+\gamma}{\kappa-\gamma}\bigr|>1\).

\paragraph{Exercise~\ref{ex:tree-level}: tree-level matching.}
In units \(m=1\), the contact vertices give
\begin{equation}
  T_{\rm tree}=-\lambda+\frac{g_2}{\Lambda^4}
  \left[(s-2)^2+(t-2)^2+(u-2)^2\right].
\end{equation}
The \(\phi^4\) vertex contributes \(-\lambda\). In the second one, take all the momenta incoming. The
contraction that puts the particles \(1,2\) in one factor \((\partial\phi)^2\) and \(3,4\) in the other can be done in
\(2\cdot2\cdot2=8\) ways, and gives
\begin{equation}
  8\,\frac{g_2}{2\Lambda^4}\,(p_1\cdot p_2)(p_3\cdot p_4)=\frac{g_2}{\Lambda^4}(s-2)^2\,,
\end{equation}
because \(s=(p_1+p_2)^2=2+2p_1\cdot p_2\), and the same for \(3,4\). The other two pairings give \(t\) and \(u\).
Substituting \(s=\frac43+\bar s\), etc., with \(\bar s+\bar t+\bar u=0\),
\begin{equation}
  \sum_{x=s,t,u}\left(x-2\right)^2
  =
  \sum_{x}\left(\bar x-\tfrac23\right)^2
  =
  \sigma
  -\tfrac43\underbrace{\left(\bar s+\bar t+\bar u\right)}_{=0}
  +3\cdot\tfrac49
  =
  \tfrac43+\sigma .
\end{equation}
Comparing with \(T=32\pi\left[c_{0,0}+c_{1,0}\sigma+\cdots\right]\) gives the
quoted matching.

\paragraph{Exercise~\ref{ex:unitarity_cut_spin_basis}: unitarity cut in the
spin basis.}
(1) In the centre-of-mass frame, with total momentum
\(P=(\sqrt s,\vec 0\,)\),
\begin{equation}
  \frac{1}{2!}
  \int
  \frac{\dd^3k_1}{(2\pi)^32E_1}
  \frac{\dd^3k_2}{(2\pi)^32E_2}
  (2\pi)^4\delta^{(4)}(P-k_1-k_2)
  =
  \frac{1}{2}\cdot
  \frac{1}{32\pi^2}\,
  \frac{2|\vec k|}{\sqrt s}
  \int \dd\Omega_{\hat k}
  =
  \frac{\rho(s)}{64\pi^2}
  \int \dd\Omega_{\hat k},
\end{equation}
using \(2|\vec k|/\sqrt s=\sqrt{(s-4)/s}=\rho(s)\). (2) Inserting the
partial-wave expansions and using \eqref{eq:legendre_addition},
\begin{equation}
  \frac{\rho}{64\pi^2}\,
  (16\pi)^2
  \sum_\ell (2\ell+1)^2\,|f_\ell|^2\,
  \frac{4\pi}{2\ell+1}\,P_\ell(z)
  =
  16\pi\sum_\ell(2\ell+1)\,\rho\,|f_\ell|^2\,P_\ell(z),
\end{equation}
to be matched against
\(2\,\text{Disc}\,T=16\pi\sum_\ell(2\ell+1)\,2\operatorname{Im}f_\ell\,P_\ell(z)\). (3) Each multi-particle state adds a
non-negative term to the right-hand side, for every spin, so that
\(2\operatorname{Im}f_\ell\geq\rho|f_\ell|^2\). With \(S_\ell=1+i\rho f_\ell\) this is
\(|S_\ell|^2=1-2\rho\operatorname{Im}f_\ell+\rho^2|f_\ell|^2\leq1\).

\paragraph{Exercise~\ref{ex:fixed_t_positivity}: fixed-\(t\) positivity.}
(1) At fixed \(t=t_0\), \(u=4-t_0-s\), so \(s\to u\) is the reflection
\(x\to-x\) about \(s_\star=2-\frac{t_0}{2}\); crossing then implies that
\(T(s_\star+x,t_0)\) is even in \(x\). The \(s\)- and \(u\)-channel cuts
begin at \(s=4\) and \(u=4\), i.e.\ at \(x=\pm(4-s_\star)\). The growth at high energy requires
two subtractions, at \(x=0\), and the linear one vanishes because the function is even. Combining the two cuts,
\begin{equation}
  T(s_\star+x,t_0)-T(s_\star,t_0)
  =
  \frac{2x^2}{\pi}
  \int_4^\infty
  \frac{\dd s'\,\im T(s'+i0,t_0)}
  {(s'-s_\star)\left[(s'-s_\star)^2-x^2\right]} .
\end{equation}
(2) Expanding the kernel in a geometric series in
\(x^2/(s'-s_\star)^2\) gives the moment formula for \(a_n(t_0)\),
\(n\geq1\). The constant \(a_0(t_0)\) is the subtraction term: it is not
controlled by the discontinuity, which is why no analogous representation
follows for it. (3) For \(0<t_0<4\) and \(s'\geq4\), the argument of the
Legendre polynomials is \(z=1+\frac{2t_0}{s'-4}>1\), where \(P_\ell(z)>0\);
unitarity gives \(\im f_\ell\geq0\), so every term in the partial-wave sum is
non-negative and \(\im T(s'+i0,t_0)\geq0\). Hence \(a_n(t_0)\geq0\), the
first derivative vanishes at \(s_\star\) by evenness, and
\(\partial_s^2T\geq0\) throughout \(|s-s_\star|<4-s_\star\).

\paragraph{Exercise~\ref{ex:null_constraint}: the first null constraint.}
(1) At fixed \(t\), \(\bar s=x-\frac{\bar t}2\) and \(\bar u=-x-\frac{\bar t}2\), so
\(\sigma=2x^2+\frac32\bar t^2\) and \(\tau=\bar t(\frac{\bar t^2}4-x^2)\). The term
\(c_{2,0}\sigma^2=c_{2,0}(4x^4+6x^2\bar t^2+\dots)\) contributes to \(a_2(\frac43)\)
and to the curvature of \(a_1\), and no other term does. (2) From
\eqref{eq:fixed_t_moments} with \(s_\star=2-t/2\),
\begin{equation}
  a_n(t)=\frac2\pi\int_4^\infty \dd s'\,\frac{\im T(s',t)}{y^{2n+1}}\,,
  \qquad y=s'-2+\frac t2\,.
\end{equation}
The two expressions for \(32\pi c_{2,0}\) agree if and only
if \(\partial_t^2a_1(\tfrac43)=3a_2(\tfrac43)\). With
\(\im T=16\pi\sum_\ell(2\ell+1)\im f_\ell P_\ell(1+\frac{2t}{s'-4})\) this is
\eqref{eq:null-constraint}, up to an overall constant. (3) For \(\ell=0\),
\(\partial_t^2y^{-3}=3y^{-5}\), which cancels the second term: \(N_0=0\). For
general \(\ell\), write \(w=2/(s'-4)\), so that
\(\partial_tP_\ell=wP_\ell'\) and
\begin{equation}
  N_\ell=\Bigl[w^2P_\ell''\,y^{-3}-3wP_\ell'\,y^{-4}\Bigr]_{t=\frac43}\,,
\end{equation}
since the term \(3P_\ell y^{-5}\) again cancels. At \(t=\tfrac43\), the
argument of the Legendre polynomials is \(z=1+\frac{8}{3(s'-4)}\) and
\(y=s'-\tfrac43\). For \(\ell=2\), \(P_2'=3z\) and \(P_2''=3\), which gives
\(N_2=-162/[(s'-4)^2(3s'-4)^3]\). At large \(s'\), \(z\to1\), with
\(P_\ell'(1)=\tfrac12\ell(\ell+1)\) and
\(P_\ell''(1)=\tfrac18(\ell-1)\ell(\ell+1)(\ell+2)\), so
\(N_\ell\simeq[4P_\ell''(1)-6P_\ell'(1)]/s'^5
=\ell(\ell+1)[\ell(\ell+1)-8]/(2s'^5)\), negative only for \(\ell=2\).

\paragraph{Exercise~\ref{ex:one-loop}: one loop from unitarity.}
(1) A constant has only spin zero, \(f_0=-\frac{\lambda}{16\pi}\), so
\(\im f_0=\frac{\rho}{2}\frac{\lambda^2}{(16\pi)^2}\) and
\(\im T=16\pi\im f_0=\frac{\rho\lambda^2}{32\pi}\). The amplitude for two particles
into four is of order \(\lambda^2\), so it enters \(\im T\) only at order
\(\lambda^4\). (2) The imaginary part does not depend on \(t\), so the two integrals
have the same weight and only the sum of the kernels matters. The terms
\(\pm1/(s'-\frac83+t)\) cancel, and
\begin{equation}
  K(s';s,t)+K(s';t,\tfrac43)
  =\frac1{s'-s}+\frac1{s'-t}+\frac1{s'-u}-\frac3{s'-\frac43}\,.
\end{equation}
(3) With \(s'=4/(1-\rho^2)\), \(w^2=(4-s)/s\) and \(w_0^2=2\), its value at
\(s=\frac43\),
\begin{equation}
  f(s)=\frac{3s-4}{s}\int_0^1
  \frac{\rho^2\,\dd\rho}{(\rho^2+w_0^2)(\rho^2+w^2)}
  =w_0\arctan\frac1{w_0}-w\arctan\frac1w\,,
\end{equation}
by partial fractions. (4) The linear terms cancel, because
\(\bar s+\bar t+\bar u=0\), and the quadratic ones give
\begin{equation}
  32\pi c_{1,0}=\frac{\lambda^2}{16\pi^2}\,\frac{f''(\frac43)}{2}
  =\frac{9\lambda^2}{8192\pi^2}\Bigl(14-15\sqrt2\arctan\tfrac{1}{\sqrt2}\Bigr)\,.
\end{equation}
With \(\lambda=-32\pi c_{0,0}\) this is the parabola of the text. (5) At large
\(|s|\), \(f\simeq-\frac12\log(-s)\), once for each channel. The loop has the same
sign as the tree for \(\lambda>0\), and weakens it for \(\lambda<0\), that is for
\(c_{0,0}>0\). The formula holds as long as \(|\lambda|\log s\ll32\pi^2/3\). Beyond,
all orders matter, and for \(\lambda<0\) the classical potential is not even bounded
from below, so one loop says nothing about the full theory at high energy.

\paragraph{Exercise~\ref{ex:first_primal_solution}: a first primal bootstrap
solution.}
(1) For \(4<s<16\), \(1-|S_0|^2\) stays below \(0.04\), and it grows to about
\(0.13\) at \(s\approx60\), while \(1-|S_2|^2\) stays below \(0.01\). We only imposed
\(|S_\ell|\leq1\): the extremal amplitude saturates unitarity by itself. (2) Raising
\(L\) adds constraints, so the maximum cannot increase. Here it stays the same, so
the first solution already satisfies \(|S_4|\leq1\). (3) The maximum drops from
\(2.650\) to \(0.924\): without the threshold state, this small ansatz cannot
produce the large S-wave near threshold. (4) The maximum is already \(2.650\) at
\(N=2\) and \(2.660\) at \(N=4\), while the minimum moves from \(0\) to \(-0.68\) and
\(-2.24\), far from converged. The maximum is a simple amplitude, with one state at
threshold, and the ansatz contains that state. The minimum has no such simple
element, and many terms are needed to build it.

\paragraph{Exercise~\ref{ex:tree_level_virtual_state}: the tree-level
virtual state.}
(1) Only the spin-zero wave survives,
\(f_0=\frac{1}{32\pi}\int_{-1}^{1}\dd z\,32\pi c_{0,0}=2c_{0,0}\), and
\(S_0=1-2c_{0,0}\sqrt{(4-s)/s}\). (2) There is a zero only for \(c_{0,0}>0\), at
\begin{equation}
  m_V^2=\frac{16\,c_{0,0}^2}{1+4c_{0,0}^2}\,.
\end{equation}
A zero on the physical sheet below threshold is a virtual state. (3) As
\(c_{0,0}\to0\) the state becomes massless, and as \(c_{0,0}\) grows it approaches the
threshold. The constant amplitude is a good approximation only at weak coupling.
At large \(c_{0,0}\) it violates the unitarity disk, and the approach to the cusp
\(B\) is non-perturbative. At one loop higher-spin virtual states appear, with a
condition that depends only on \(\lambda^2\), so they exist for both signs
\cite{EliasMiro:2026utl}. (4) The code gives
\begin{center}
\begin{tabular}{ccc}
\hline
\(c_{0,0}\) & zero of \(S_0\) & formula\\
\hline
0.182 & 0.476 & 0.468\\
0.407 & 1.602 & 1.593\\
0.662 & 2.585 & 2.546\\
0.951 & 3.241 & 3.133\\
\hline
\end{tabular}
\end{center}
The formula works well beyond the region where the coupling is small.

\paragraph{Exercise~\ref{ex:two_channel}: a resonance with two decay channels.}
(1) Numerator and denominator differ by the sign of \(g_1k_1\), so
\begin{equation}
  1-|S|^2=\frac{4\,g_1k_1\,g_2k_2}{(m_0^2-s)^2+(g_1k_1+g_2k_2)^2}\,.
\end{equation}
The scattering is elastic for \(g_2=0\), and in general for \(s<16\), where \(k_2\) is
imaginary. (2) For small couplings we can evaluate \(k_1\) and \(k_2\) at \(s=m_0^2\). The
numerator and the denominator then vanish at
\begin{equation}
  s_{\rm zero}\simeq m_0^2+i(\gamma_1-\gamma_2)\,,
  \qquad
  s_{\rm pole}\simeq m_0^2-i(\gamma_1+\gamma_2)\,.
\end{equation}
For \(\gamma_1>\gamma_2\) the zero is above the cut, on the physical sheet. The pole is below it, on the sheet that we
reach by crossing the cut. The pole knows the total width, the zero the difference between the elastic and the
inelastic one. They are complex conjugates only for \(\gamma_2=0\). (3) At \(s=m_0^2\),
\(S=(\gamma_2-\gamma_1)/(\gamma_1+\gamma_2)=1-2x\), with
\(x=\gamma_1/(\gamma_1+\gamma_2)\) the elastic branching ratio. For \(\gamma_2=\gamma_1\) the zero is on the
real axis and the wave is completely absorbed. For \(\gamma_2>\gamma_1\) the zero has
crossed the cut and left the physical sheet, while the pole is still there. (4) The
resonances that decay mostly into the inelastic channel. For the others, the zero
gives the mass, but too small a width.

\paragraph{Exercise~\ref{ex:sheets_threshold_states}: near-threshold states and
the deuteron.}
(1) \(S_0=1+i\rho f_0=(a_0^{-1}+ik)/(a_0^{-1}-ik)\), a ratio of complex conjugate
numbers for real \(k\). (2) The pole is at \(k=-i/a_0\) and the zero at \(k=+i/a_0\).
For \(a_0>0\) the pole is in the lower half-plane, a virtual state. At \(1/a_0=0\)
pole and zero meet at threshold, and for \(a_0<0\) the pole is in the upper
half-plane, a bound state. In the \(s\)-plane both sit at \(s=4(1-1/a_0^2)\), on
different sheets: the pole moves up to \(s=4\) on the second sheet, goes around the
branch point, and moves back down on the first. (3) \(\gamma=1/|a_0|\) gives
\(B=1.4\)~MeV. (4) With \(k=i\gamma\) the condition is
\(\gamma=\frac{1}{|a_0|}+\frac12r_e\gamma^2\), so
\begin{equation}
  \gamma=\frac{1\mp\sqrt{1-2r_e/|a_0|}}{r_e}\,.
\end{equation}
The upper sign gives \(\gamma=0.23\)~fm\(^{-1}\) and \(B=2.2\)~MeV, the measured
value. This is a check rather than a prediction: \(r_e\) is usually extracted with the
help of the deuteron itself. The other pole has \(\gamma=0.95\)~fm\(^{-1}\), where \(\gamma r_e>1\) and the
expansion in \(k\) no longer holds. (5) The even coefficients are free. The odd ones
are fixed,
\begin{equation}
  f_1=\frac{f_0^2}{2}\,,
  \qquad
  f_3=\frac{f_0}{8}\bigl(f_0^3-2f_0+8f_2\bigr)\,.
\end{equation}

\paragraph{Exercise~\ref{ex:weinberg_pion_exercise}: Weinberg's low-energy
pion amplitude.}
(1) The terms of \eqref{eq:chiral_lagrangian} with four pions are, in units \(m_\pi=1\),
\begin{equation}
  \frac{1}{6f_\pi^2}\Bigl[(\vec\pi\cdot\partial_\mu\vec\pi)^2-\vec\pi^{\,2}\,(\partial_\mu\vec\pi)^2\Bigr]
  +\frac{1}{24f_\pi^2}\,(\vec\pi^{\,2})^2\,.
\end{equation}
The function \(A(s|t,u)\) multiplies \(\delta_{ab}\delta^{cd}\). The three terms contribute \(\frac s3\),
\(\frac23(s-2)\) and \(\frac13\), in units \(1/f_\pi^2\), and the sum is \(A=(s-1)/f_\pi^2\).
(2) The isospin decomposition gives
\begin{equation}
  T^{(0)}=\frac{2s-1}{f_\pi^2}\,,
  \qquad
  T^{(1)}=\frac{t-u}{f_\pi^2}\,,
  \qquad
  T^{(2)}=\frac{2-s}{f_\pi^2}\,,
\end{equation}
using \(s+t+u=4\). The \(S\)-wave projections are trivial since
\(T^{(0)}\) and \(T^{(2)}\) are \(z\)-independent; for the \(P\)-wave,
\(t-u=(s-4)z\) and \(\int_{-1}^{1}\dd z\,P_1(z)\,z=\frac23\) give
\eqref{eq:tree_level_pion_partial_waves}. The Adler zeros follow immediately:
\(z_0=\frac12\) from \(2s-1=0\) and \(z_2=2\) from \(2-s=0\), while the
\(P\)-wave zero at \(s=4\) is the kinematical factor \((s-4)\) from the
centrifugal barrier. Substituting \(s=4(1+k^2)\) yields the threshold
parameters \eqref{eq:weinberg_threshold_parameters}. (3) \(a+bk^2=0\) at \(s=4(1-a/b)\), which gives
\(z_0\approx0.82\) and \(z_2\approx1.79\). The fit finds \(z_0\simeq0.37\) and \(z_2\simeq2.04\), on the other side of
the tree-level values. The zeros are at \(k^2\approx-0.9\) and \(-0.5\), too far from the threshold to keep
only two terms. No symmetry fixes their position at non-zero pion mass, so a non-perturbative analysis must
leave them free.

\paragraph{Exercise~\ref{ex:black_disk}: the black disk.}
(1) Direct substitution: \(1-\operatorname{Re}S=|1-S|^2=1-|S|^2=1\) for
\(b\leq R\) and zero outside, so
\(\sigma_{\rm tot}=2\pi R^2\) and
\(\sigma_{\rm el}=\sigma_{\rm inel}=\pi R^2\). The factor of two is shadow
scattering: complete absorption removes the incident wave over an area
\(\pi R^2\), and reconstructing the sharp shadow requires an elastically
diffracted wave of equal probability, by unitarity. (2) The angular integral
gives
\(\int \dd^2b\,e^{i\vec q\cdot\vec b}\,\theta(R-b)
=2\pi\int_0^R b\,\dd b\,J_0(qb)=2\pi R\,J_1(qR)/q\), hence
\(T=4\pi is\,R\,J_1(qR)/q\) and
\(\dd\sigma_{\rm el}/\dd t\simeq\pi R^2\,J_1(qR)^2/q^2\), using
\(s(s-4)\simeq s^2\). As a check,
\(\int_{-\infty}^{0}\dd t\,\dd\sigma_{\rm el}/\dd t
=\pi R^2\) reproduces part (1). (3) Expanding
\(J_1(x)\simeq\frac x2(1-\frac{x^2}{8})\) at small \(x\), the forward cone has
\(\dd\sigma/\dd t\simeq\frac{\pi R^4}{4}(1-\frac{q^2R^2}{4}+\dots)\), of
width \(|t|\sim1/R^2\); the zeros of \(J_1\) produce diffractive minima at
\(qR=j_{1,n}\). (4) With \(R=R_0\log s\), one finds
\(\sigma_{\rm tot}=2\pi R_0^2\log^2 s\), the Froissart--Martin growth, and
the cone width shrinks as \(1/\log^2 s\). The extremal Froissart amplitude
realizes these features with a ring-shaped, rather than uniformly black,
profile.

\paragraph{Exercise~\ref{ex:froissart}: the Froissart bound.}
(1) For large \(s\), \(z+\sqrt{z^2-1}\cos\phi\simeq1+2\sqrt{t_0/s}\,\cos\phi\). Its power
\(L=b\sqrt s/2\) tends to \(e^{b\sqrt{t_0}\cos\phi}\), and the average over \(\phi\) is
\(I_0(b\sqrt{t_0})\). For \(x\gg1\) the region around \(\phi=0\) dominates, and \(I_0(x)\simeq e^x/\sqrt{2\pi x}\).
(2) With \(x=b\sqrt{t_0}\) the right-hand side is
\begin{equation}
  \frac{s\,x^2}{4t_0}+\frac{a_1s^2}{32}\sqrt{2\pi x}\,e^{-x}\,.
\end{equation}
At the minimum the derivatives of the two terms compensate,
\begin{equation}
  \frac{s\,x}{2t_0}\simeq\frac{a_1s^2}{32}\sqrt{2\pi x}\,e^{-x}
  \quad\Rightarrow\quad
  x\simeq\log(a_1t_0s)-\tfrac12\log\log s+\dots
\end{equation}
So \(s_0\sim1/(a_1t_0)\): the low-energy datum sets
the scale, but not the coefficient of \(\log^2s\). The first term is twice the
\(b^2s/8\) of the text, because with \(L\) fixed we count at low energy also the spins outside
the disk. (3) The factor \(s^2\) in the
second term becomes \(s^{2n}\), so \(x\simeq(2n-1)\log s\), and the bound is weaker by
\((2n-1)^2\). The best choice is the smallest \(n\) allowed by the growth of the
amplitude, \(n=1\). (4) Then \(t_0\to0\), and the bound disappears. The radius
\(b\simeq\log s/\sqrt{t_0}\) is proportional to the range of the force,
\(1/(2m)\), which becomes infinite.

\printbibliography

\end{document}